\documentclass[12pt]{article}
\usepackage{amsmath,bbm,amssymb}
\usepackage{amsthm}
\usepackage{graphicx, graphics}
\usepackage{textcomp}
\usepackage{amsfonts}
\usepackage[authoryear, round]{natbib}
\usepackage{amsmath}
\usepackage{amssymb}
\usepackage{psfrag,pst-node,subfigure,rotating, amsmath, bbm, amsthm, amssymb, amsthm, setspace, picture, epsfig, amsfonts, upgreek}
\usepackage{appendix}
\usepackage{booktabs}
\usepackage{float}
\usepackage{placeins}
\UseRawInputEncoding
\usepackage{multirow}
\usepackage{arydshln}
\usepackage{algorithm}
\usepackage{algorithmic}
\usepackage{hyperref}
\hypersetup{hidelinks}
\usepackage[capitalize]{cleveref}
\usepackage{arydshln}
\makeatletter
\long\def\@makecaption#1#2{%
  \vskip\abovecaptionskip
  \sbox\@tempboxa{#1. #2}%
  \ifdim \wd\@tempboxa >\hsize
    #1. #2\par
  \else
    \global \@minipagefalse
    \hb@xt@\hsize{\hfil\box\@tempboxa\hfil}%
  \fi
  \vskip\belowcaptionskip}
\makeatother
\newtheorem{assumption}{Assumption}[section]
\newtheorem{corollary}{Corollary}[section]
\newtheorem{theorem}{Theorem}
\newtheorem{lemma}{Lemma}[section]
\newtheorem{remark}{Remark}[section]
\newtheorem{proposition}{Proposition}[section]

\newtheorem{definition}{Definition}[section]

\def\m{\mathbf}\def\v{\boldsymbol}

\begin{document}
\begin{center}
       {\Large\bf   Calibration for parametric regression under model misspecification}
\\[2mm]     Xuanyi Zhu$^{1,2}$, Shifeng Xiong$^{2,1}$\footnote{Corresponding author, Email: xiong@amss.ac.cn}
		{\footnotesize\\ 1.  School of Mathematical Sciences, University of Chinese Academy of Sciences
		\\ Beijing, China
        \\[1mm] 2. SKLMS, Academy of Mathematics and Systems Science, Chinese Academy of Sciences\\ Beijing, China}
\end{center}

\vspace{1cm} \noindent{\bf Abstract}

Parametric regression is widely used in data analysis because of its good mathematical properties and interpretability. However, its assumptions can lead to model misspecification, which leaves a systematic discrepancy between the conditional mean and its best parametric approximation. To address this issue, we introduce a two-stage calibration framework. In the first stage, parametric regression is used to fit the data; in the second stage, kernel ridge regression is applied to the residuals from the first stage to construct the final prediction. Theoretical properties of the two-stage approach are established, with a specialization to the Sobolev reproducing kernel Hilbert space setting. Under certain conditions, we also prove that the proposed approach is asymptotically superior to direct nonparametric regression. Pointwise confidence intervals based on asymptotic normality and bootstrap for the conditional mean under heteroskedasticity are provided. Simulations and two real data applications assess prediction and uncertainty quantification of the proposed approach.



\vspace{1cm} \noindent{{\bf KEY WORDS:} }
calibration; kernel ridge regression; computer experiment; uncertainty quantification; Sobolev RKHS; bootstrap.



\section{Introduction}\label{sec:intro}

Under misspecification of a parametric regression model, parameter estimates may converge to a population target while the fitted function retains a systematic approximation error. The consequences extend to parameter interpretation and the sampling variability of the estimator \citep{white1982maximum,buja2019models}. In missing data problems, for example, doubly robust estimation permits consistent estimation of a population mean when either the response probability model or the outcome regression model is correctly specified, under appropriate identification and regularity conditions \citep{bang2005doubly}. For prediction, the resulting challenge is to correct the systematic discrepancy and quantify uncertainty in the estimated conditional mean.

Nonparametric regression provides the flexibility to represent departures from a parametric model, although its accuracy depends on smoothness and dimension \citep{stone1982optimal,wasserman2006all}. Parametrically guided methods retain an initial parametric fit and estimate a correction by local smoothing, with pointwise theory accounting for estimation of the guide \citep{martinsfilho2008guided,fan2009local}.
Even a misspecified parametric model can capture important features of the conditional mean, such as a nonlinear trend.

Computer model calibration provides a related framework for separating the parametric component from its discrepancy \citep{kennedy2001bayesian,sung2024review}. Within this formulation, population targets and discrepancy constraints address identification of the parametric component, while confidence statements quantify uncertainty under model inadequacy \citep{tuo2015efficient,plumlee2017bayesian,plumlee2019confidence}. Frequentist two-stage calibration combines least squares fitting with discrepancy estimation and provides convergence theory under fixed designs and a bootstrap procedure \citep{wong2017frequentist}. For prediction, \citet[Theorem~3.6]{dai2018calibration} compare upper bounds on prediction error for direct smoothing and calibration that minimizes the RKHS norm of the discrepancy. With least squares calibration, the parameter instead minimizes the mean squared discrepancy. The ordering of the prediction errors then depends on which components of the regression function the parametric fit captures.

Building on this calibration idea, we develop a two-stage framework for handling model misspecification in parametric regression, focusing on prediction and inference for the corrected conditional mean. The two-stage procedure combines least squares calibration of the parametric model with kernel ridge regression (KRR) of the fitted residuals, using the same sample in both stages. The calibration target minimizes population squared loss, and the final predictor adds the estimated discrepancy to the parametric fit.
Direct KRR smooths the observed responses with a penalty on the entire fit. Penalizing only the residual correction can reduce regularization bias by preserving features of the conditional mean that direct KRR would otherwise attenuate.

The second-stage residuals share an estimated calibration parameter, creating dependence that must be accounted for in the analysis. We compare the residual KRR fit with an infeasible estimator whose residuals are evaluated at the population calibration target. This comparison separates the KRR error for a fixed regression target \citep{caponnetto2007optimal,fischer2020sobolev,zhang2023optimality} from the effect of parameter estimation. We control the combined contribution of this estimation error to the parametric fit and residual correction, both in the population norm and at a fixed input.

This analysis yields general bounds on the squared population prediction error of the final predictor, with explicit rates under further conditions and a specialization to Sobolev RKHSs. The bounds allow KRR to be misspecified in the second stage, in the sense that the discrepancy may lie outside the chosen RKHS. For the first-stage estimator, we establish consistency and asymptotic normality.

Under stronger smoothness conditions on the conditional mean and the discrepancy, we compare the two-stage predictor with direct KRR. When both methods use the same regularization sequence of suitable order, a reduction in the leading squared bias gives the two-stage predictor a smaller prediction error with probability tending to one. Under further conditions, we derive the limiting error ratio and show that this advantage persists when the regularization parameters are chosen separately to minimize the respective leading error terms.

When the discrepancy belongs to the Sobolev RKHS, we establish pointwise asymptotic normality at a fixed interior point and consistent variance estimation under additional regularity conditions. The resulting confidence intervals allow for heteroskedastic errors. We also describe a fully refitted bootstrap procedure for uncertainty quantification.

The idea behind our method originates from calibration of computer experiments and can, of course, also be applied to computer experiment calibration. First, the comparisons between the two-stage predictor and direct KRR theoretically show that the computer simulation (the parametric regression model), even if imperfect, can usually improve the final prediction. Second, we supplement the uncertainty quantification methods and theory for least squares calibration.

Simulations and two real data applications assess prediction accuracy and uncertainty quantification. The simulations show gains over the corresponding parametric fits under misspecification and competitive performance relative to the flexible regression methods considered. The applications likewise illustrate predictive gains from residual correction. The uncertainty quantification experiments examine empirical coverage together with interval lengths and confidence ball radii, with pointwise inference assessed under both homoskedastic and heteroskedastic errors.

The rest of the paper is organized as follows. Section~\ref{sec:stage1} introduces the model and the estimation targets. Section~\ref{sec:general-rkhs} develops the convergence theory and compares the two-stage predictor with direct KRR. Section~\ref{sec:uq} addresses uncertainty quantification. Section~\ref{sec:simulation} presents the simulations and two applications, and Section~\ref{sec:discussion} concludes. Appendices~\ref{app:rkhs-operator}--\ref{app:proofs-uq} contain the operator notation, assumptions and proofs. Appendix~\ref{app:sim-numerical} gives additional numerical results.
%
%
%
\section{Model setup}\label{sec:stage1}

We now present notation and definitions used throughout the paper. Let \(\v{X}\) be an input vector taking values in \(\mathcal{X}\subset\mathbb{R}^d\), let \(Y\) be a response variable taking values in \(\mathcal{Y}\subset\mathbb{R}\), and let \(P\) be the joint distribution of \((\v{X},Y)\) on \(\mathcal{X}\times\mathcal{Y}\). Let \(P_X\) denote the marginal distribution of \(\v{X}\). The conditional mean function is
\begin{equation}\label{eq:true_mean}
\zeta(\v{x})=E(Y\mid \v{X}=\v{x}),\quad \v{x}\in\mathcal{X}.
\end{equation}The observations are generated by the regression model
\begin{equation}\label{eq:regression-model}
Y=\zeta(\v{X})+\epsilon,
\qquad
E[\epsilon\mid \v{X}]=0,
\end{equation} where the random error $\epsilon$ is allowed to be heteroscedastic.
In practice we model the regression function \(\zeta\) by the finite dimensional parametric model class
\begin{equation}\label{eq:param_model}
\mathcal M=\{m(\cdot,\v{\theta}):\v{\theta}\in\Theta\},\qquad\Theta\subset\mathbb R^p,
\end{equation}
where \(p\) is fixed.
This paper focuses on the case where the parametric model is misspecified, i.e., no member of \(\mathcal M\) equals \(\zeta\) \(P_X\)-almost surely, and proposes a calibration framework for better estimating $\zeta$ from an initial parametric regression estimator in $\mathcal M$.

For each \(\v{\theta}\in\Theta\), write
\begin{equation}\label{eq:stage1-decomposition}
\zeta(\v{x})=m(\v{x},\v{\theta})+\delta_{\v{\theta}}(\v{x}).
\end{equation}
This decomposition does not identify \(\v{\theta}\), since \(\delta_{\v{\theta}}(\v{x})=\zeta(\v{x})-m(\v{x},\v{\theta})\) can be defined for every \(\v{\theta}\in\Theta\). We define the calibration target by population squared loss \citep{tuo2015efficient,wong2017frequentist}:
\begin{equation}\label{eq:stage1-pseudotruth}
\v{\theta}^*
:=
\arg\min_{\v{\theta}\in\Theta}
E\bigl\{ \zeta(\v{X})-m(\v{X},\v{\theta}) \bigr\}^2.
\end{equation}
The associated discrepancy is
\begin{equation}\label{eq:stage1-bias-function}
\delta^*(\v{x}):=\zeta(\v{x})-m(\v{x},\v{\theta}^*).
\end{equation}
Under Assumption~\ref{a:1} in Appendix~\ref{assum}, \(\v{\theta}^*\) exists uniquely. The pair \((\v{\theta}^*,\delta^*)\) is therefore uniquely determined and separates the best parametric approximation under squared loss from the remaining discrepancy.

Let \((\v{X}_i,Y_i)\), \(i=1,\ldots,n\), be independent and identically distributed observations on a probability space \((\Omega,\mathcal{F},\mathbb{P})\), with common distribution \(P\). The training sample is
\begin{equation}\label{eq:training-sample}
D_n:=\{(\v{X}_i,Y_i)\}_{i=1}^n.
\end{equation}
The regression mechanism in \eqref{eq:regression-model} gives
\begin{equation}\label{eq:model-setup}
Y_i=\zeta(\v{X}_i)+\epsilon_i,\qquad i=1,\ldots,n.
\end{equation}
We write \(L_q(P)\) for the usual \(L_q\) space on \(\mathcal X\times\mathcal Y\) under the joint distribution \(P\).

Define the squared loss
\begin{equation}\label{eq:squared loss}
l_{\v{\theta}}(\v{x},y):=(y-m(\v{x},\v{\theta}))^2.
\end{equation}
For any measurable \(h:\mathcal X\times\mathcal Y\to\mathbb R\) with \(P|h|<\infty\), write
\begin{equation}\label{eq:stage1-empirical-operators}
Ph:=\int_{\mathcal X\times\mathcal Y} h\,dP,
\qquad
P_nh:=\frac1n\sum_{i=1}^n h(\v{X}_i,Y_i),
\qquad
\mathbb{G}_n h:=\sqrt{n}(P_n-P)h.
\end{equation}
The first-stage population risk and the empirical risk are
\begin{equation}\label{eq:stage1-risks}
\mathcal R(\v{\theta}):=Pl_{\v{\theta}}=E[(Y-m(\v{X},\v{\theta}))^2],
\qquad
\mathcal R_n(\v{\theta}):=P_nl_{\v{\theta}}=\frac1n\sum_{i=1}^nl_{\v{\theta}}(\v{X}_i,Y_i).
\end{equation}

For \(\v\theta\in\mathcal U\), where \(\mathcal U\) is the neighborhood in Assumption~\ref{a:2}, write
\begin{equation}\label{eq:model-derivatives}
\dot m_{\v{\theta}}(\v{x}):=\nabla_{\v{\theta}} m(\v{x},\v{\theta})\in\mathbb{R}^p,
\qquad
\ddot m_{\v{\theta}}(\v{x}):=\nabla_{\v{\theta}\v{\theta}}^2m(\v{x},\v{\theta})\in\mathbb{R}^{p\times p}.
\end{equation}
Define the first derivative of the loss by
\begin{equation}\label{eq:f-m}
\v{\psi}_{\v{\theta}}(\v{x},y):=\nabla_{\v{\theta}} l_{\v{\theta}}(\v{x},y)
=-2\bigl(y-m(\v{x},\v{\theta})\bigr)\dot m_{\v{\theta}}(\v{x})\in\mathbb{R}^p,
\end{equation}
and the population score map by
\begin{equation}\label{eq:s-h}
\v{\Psi}(\v{\theta}):=P\v{\psi}_{\v{\theta}}=E[\v{\psi}_{\v{\theta}}(\v{X},Y)]\in\mathbb{R}^p.
\end{equation}
For any real-valued function \(g\) on \(\mathcal X\), we define the empirical design norm by
\begin{equation}\label{eq:empirical-design-norm}
\lVert g\rVert_n^2:=\frac1n\sum_{i=1}^ng(\v{X}_i)^2.
\end{equation}

\section{Two-stage calibration}\label{sec:general-rkhs}

We present the two-stage estimator and establish the asymptotic properties of the first-stage fit. We then derive prediction error bounds for the corrected fit, specialize them to Sobolev RKHSs and compare the final predictor with direct KRR.

\subsection{Overview of the proposed method}\label{sec:method-overview}

The two-stage estimator first minimizes the empirical squared loss over the parametric model and then applies kernel ridge regression to the fitted residuals to estimate the remaining discrepancy. Fix a continuous, symmetric, and positive semidefinite kernel \(K:\mathcal X\times\mathcal X\to\mathbb R\), and let \(\mathcal H_K\) be its associated separable RKHS. For a regularization parameter \(\lambda>0\), the procedure is as follows.

\begin{enumerate}
\item First-stage estimation of the parameter: fit the parametric regression model, i.e., compute
\begin{equation}\label{eq:stage1-theta-hat}
\hat{\v{\theta}}_n\in\arg\min_{\v{\theta}\in\Theta}\mathcal R_n(\v{\theta}).
\end{equation}
\noindent Here \(\hat{\v{\theta}}_n\) denotes any measurable minimizer, and \(\mathcal R_n\) is the empirical risk defined in \eqref{eq:stage1-risks}.
\item Second stage KRR correction based on plug-in residuals:
\[
\hat R_i=Y_i-m(\v{X}_i,\hat{\v{\theta}}_n),
\qquad
\hat\delta_{n,\lambda}\in
\arg\min_{h\in\mathcal H_{K}}
\left\{
\frac1n\sum_{i=1}^n\bigl(\hat R_i-h(\v{X}_i)\bigr)^2
+\lambda\lVert h\rVert_{\mathcal H_{K}}^2
\right\}.
\]
\end{enumerate}

Consequently, the final predictor in our method is
\begin{equation}\label{eq:final-predictor}
\hat\zeta_n(\v{x})=m(\v{x},\hat{\v{\theta}}_n)+\hat\delta_{n,\lambda}(\v{x}).
\end{equation}
In the following we establish convergence rates of its squared population prediction error relative to the true regression function \(\zeta\) in \eqref{eq:true_mean},
\begin{equation}\label{eq:population-prediction-error}
\lVert\hat\zeta_n-\zeta\rVert_{L_2(P_X)}^2
:=
\int_{\mathcal X}\{\hat\zeta_n(\v{x})-\zeta(\v{x})\}^2\,dP_X(\v{x}).
\end{equation}
Throughout, we use the same symbol for a square-integrable function and its equivalence class in \(L_2(P_X)\).

\subsection{First-stage asymptotics}


We establish consistency and asymptotic normality of the calibration estimator at the population risk minimizer under misspecification, together with function error bounds needed for the second-stage analysis. The proofs use nonlinear least squares and \(M\)-estimation arguments \citep{jennrich1969asymptotic,malinvaud1970consistency,wu1981asymptotic,newey1994large,vandervaart1998asymptotic}. The complete proof is given in Appendix~\ref{th1:proof}.

\begin{theorem}[First-stage asymptotics]\label{thm:stage1-main}
Under Assumptions~\ref{a:1}--\ref{a:3} in Appendix~\ref{assum}, let \(\hat{\v{\theta}}_n\) be defined by \eqref{eq:stage1-theta-hat}. Then
\begin{equation}\label{eq:stage1-clt}
\sqrt{n}(\hat{\v{\theta}}_n-\v{\theta}^*)
\xrightarrow{d}
N(0,\m{\Xi}_{\v{\theta}^*}),
\quad\text{where}\quad
\m{\Xi}_{\v{\theta}^*}:=\m{V}_{\v{\theta}^*}^{-1}\m{\Sigma}_{\v{\theta}^*}\m{V}_{\v{\theta}^*}^{-1}.
\end{equation}
The matrix \(\m{V}_{\v{\theta}^*}=E[\nabla_{\v{\theta}}\v{\psi}_{\v{\theta}^*}(\v{X},Y)]\) is defined in \eqref{eq:stage1-v-def}, and
\begin{equation}\label{eq:stage1-sigma-def}
\m{\Sigma}_{\v{\theta}^*}
:=
P[\v{\psi}_{\v{\theta}^*}\v{\psi}_{\v{\theta}^*}^\top]
=
4E\Bigl[
\bigl(\delta^*(\v{X})^2+\sigma^2(\v{X})\bigr)
\dot m_{\v{\theta}^*}(\v{X})\dot m_{\v{\theta}^*}(\v{X})^\top
\Bigr].
\end{equation}

Moreover, the plug-in error in the parametric component satisfies
\begin{equation}\label{eq:stage1-fn-error-pop}
\lVert m(\cdot,\hat{\v{\theta}}_n)-m(\cdot,\v{\theta}^*)\rVert_{L_2(P_X)}=O_p(n^{-1/2})
\end{equation}
and
\begin{equation}\label{eq:stage1-fn-error-emp}
\lVert m(\cdot,\hat{\v{\theta}}_n)-m(\cdot,\v{\theta}^*)\rVert_n=O_p(n^{-1/2}).
\end{equation}
\end{theorem}
\begin{proof}[Proof sketch]
The proof combines Lemmas~\ref{lem:gc-consistency}--\ref{lem:stochastic-equicont} in Appendix~\ref{th1:proof}, which provide first-stage consistency and the empirical process control required for the score expansion.
 The asymptotic normality in \eqref{eq:stage1-clt} then follows from a first-order expansion of the population score map \(\v{\Psi}\) defined in \eqref{eq:s-h} at \(\v{\theta}^*\), the invertibility of \(\m{V}_{\v{\theta}^*}\) in Assumption~\ref{a:3}, and the finite dimensional central limit theorem. The rate statements in \eqref{eq:stage1-fn-error-pop}--\eqref{eq:stage1-fn-error-emp} then follow from the Lipschitz bound in \eqref{eq:lip} and the preceding asymptotic normality result. Full details are given in Appendix~\ref{th1:proof}.
\end{proof}

\subsection{Effect of first-stage estimation on residual KRR}\label{sec:general-transfer}

Recall the target discrepancy \(\delta^*\) in \eqref{eq:stage1-bias-function} and define the first-stage plug-in error by
\begin{equation}\label{eq:stage1-plugin-bias}
b_n(\v{x}):=m(\v{x},\v{\theta}^*)-m(\v{x},\hat{\v{\theta}}_n).
\end{equation}
The second-stage responses satisfy
\begin{align}
R&:=Y-m(\v{X},\v{\theta}^*)=\delta^*(\v{X})+\epsilon,\qquad
\hat R:=Y-m(\v{X},\hat{\v{\theta}}_n)=\delta^*(\v{X})+b_n(\v{X})+\epsilon.\label{eq:stage2-residuals}
\end{align}Note that \(R\) is unobservable. We refer to the KRR estimator based on $R$ as the infeasible estimator and, correspondingly, to the KRR estimator based on $\hat R$ as the feasible estimator. We compare them to quantify how estimation of the first-stage parameter affects residual correction in \(\mathcal H_K\). Section~\ref{sec:sobolev-specialization} specializes this analysis to Sobolev RKHSs.

For the kernel \(K\) introduced in Section~\ref{sec:method-overview}, assume the boundedness condition in Assumption~\ref{a:5}. Define the sample residuals by
\[
R_i:=Y_i-m(\v{X}_i,\v{\theta}^*),
\qquad
\hat R_i:=Y_i-m(\v{X}_i,\hat{\v{\theta}}_n).
\]
For a pre-specified tuning parameter \(\lambda>0\), the infeasible and feasible second-stage estimators are
\begin{equation}\label{eq:stage2-krr-defs}
\begin{aligned}
\bar\delta_{n,\lambda}
&:=
\arg\min_{h\in\mathcal H_K}
\left\{
\frac1n\sum_{i=1}^n\bigl(R_i-h(\v{X}_i)\bigr)^2+\lambda\lVert h\rVert_{\mathcal H_K}^2
\right\},\\
\hat\delta_{n,\lambda}
&:=
\arg\min_{h\in\mathcal H_K}
\left\{
\frac1n\sum_{i=1}^n\bigl(\hat R_i-h(\v{X}_i)\bigr)^2+\lambda\lVert h\rVert_{\mathcal H_K}^2
\right\}.
\end{aligned}
\end{equation}
The estimation error decomposes as
\begin{equation}\label{eq:stage2-error-decomp}
\hat\delta_{n,\lambda}-\delta^*
=
(\hat\delta_{n,\lambda}-\bar\delta_{n,\lambda})
+
(\bar\delta_{n,\lambda}-\delta^*).
\end{equation}

We control the effect of parameter estimation by comparing the two KRR objectives in Proposition~\ref{prop:rough-gap}, which bounds \(\hat\delta_{n,\lambda}-\bar\delta_{n,\lambda}\) in terms of \(b_n\) in \eqref{eq:stage1-plugin-bias}. The remaining error in \eqref{eq:stage2-error-decomp} is controlled by Proposition~\ref{prop:oracle-krr-general}. Combining these bounds yields the population \(L_2(P_X)\) error bounds below.

The KRR rate depends on the spectrum of the integral operator \(T\) defined by
\begin{equation}\label{eq:integral-operator}
 T:L_2(P_X)\to L_2(P_X),\qquad (Tf)(\v{x})=\int_{\mathcal X}K(\v{x},\v{x}')f(\v{x}')\,dP_X(\v{x}').
\end{equation}
Under Assumption~\ref{a:5}, \(T\) is positive, self-adjoint and of trace class, hence compact \citep{steinwart2012mercers}. List the positive eigenvalues \(\mu_j\) in nonincreasing order with multiplicity, and choose the corresponding eigenfunctions \(e_j\) as an orthonormal basis of \((\ker T)^\perp\).

\begin{proposition}[KRR rate for the infeasible estimator]\label{prop:oracle-krr-general}
Under Assumptions~\ref{a:4}--\ref{a:8} in Appendix~\ref{assum}, consider the infeasible KRR estimator in \eqref{eq:stage2-krr-defs}. Suppose the deterministic regularization sequence \(\lambda_n=\lambda\) satisfies
\begin{equation}\label{RKHS-inf-seq}
\lambda\asymp n^{-\beta/(s\beta+1)},
\end{equation}
where \(s\) is the source smoothness index and \(\beta>1\) is the decay exponent in \(\mu_j\asymp j^{-\beta}\) from Assumption~\ref{a:6}.
Then
\[
\lVert\bar\delta_{n,\lambda}-\delta^*\rVert_{L_2(P_X)}^2
=
O_p\bigl(n^{-s\beta/(s\beta+1)}\bigr).
\]
\end{proposition}
\begin{proof}[Proof sketch]
The result follows by applying \citet[Theorem~3.1]{zhang2023optimality} to the
infeasible second-stage regression problem with response
\(R=Y-m(\v{X},\v{\theta}^*)=\delta^*(\v{X})+\epsilon\). Assumptions~\ref{a:4}--\ref{a:8}
supply the required response moment and RKHS regularity conditions. The
verification is given in Appendix~\ref{app:proof-prop-oracle-krr-general}.
\end{proof}

\begin{proposition}[Comparison with the infeasible estimator]\label{prop:rough-gap}
For \(\bar\delta_{n,\lambda}\) and \(\hat\delta_{n,\lambda}\) defined in \eqref{eq:stage2-krr-defs}, let
\begin{equation}\label{eq:rough-gap-hn}
h_n:=\hat\delta_{n,\lambda}-\bar\delta_{n,\lambda}.
\end{equation}
Then the respective optimality conditions yield the comparison inequality
\begin{equation}\label{eq:rough-gap-energy}
\frac12\lVert h_n\rVert_n^2+\lambda\lVert h_n\rVert_{\mathcal H_{K}}^2
\le
\frac12\lVert b_n\rVert_n^2.
\end{equation}
Here \(b_n\) is defined in \eqref{eq:stage1-plugin-bias}, and the empirical norm is given in \eqref{eq:empirical-design-norm}. Under Assumptions~\ref{a:1}--\ref{a:3} and \ref{a:5} in Appendix~\ref{assum}, together with the first-stage rate \(\lVert b_n\rVert_n^2=O_p(n^{-1})\) from Theorem~\ref{thm:stage1-main}, \eqref{eq:rough-gap-energy} further implies
\[
\lVert h_n\rVert_n^2+\lambda\lVert h_n\rVert_{\mathcal H_{K}}^2=O_p(n^{-1}).
\]
Consequently, we obtain the preliminary population \(L_2(P_X)\) rate
\begin{equation}\label{eq:rough-gap-crude}
\lVert\hat\delta_{n,\lambda}-\bar\delta_{n,\lambda}\rVert_{L_2(P_X)}^2
=
O_p((n\lambda)^{-1}).
\end{equation}
\end{proposition}

\begin{proof}[Proof sketch]
Subtracting the variational optimality conditions for \(\hat\delta_{n,\lambda}\) and \(\bar\delta_{n,\lambda}\), testing their difference with \(h_n\), and applying Young's inequality, we obtain \eqref{eq:rough-gap-energy}. The preliminary population \(L_2(P_X)\) rate in \eqref{eq:rough-gap-crude} then follows from the first-stage rate \(\lVert b_n\rVert_n^2=O_p(n^{-1})\) in Theorem~\ref{thm:stage1-main}, together with the bounded kernel reproducing property from Assumption~\ref{a:5}. The full derivation is given in Appendix~\ref{app:proof-prop-rough-gap}.
\end{proof}

\begin{remark}[Preliminary comparison bound]\label{rem:general-oracle-sharp}\label{rem:oracle-vs-feasible}\label{rem:rough-gap-limitation}
Under Assumptions~\ref{a:1}--\ref{a:8}, Propositions \ref{prop:oracle-krr-general} and~\ref{prop:rough-gap}, with \(\lambda_n\) as in \eqref{RKHS-inf-seq}, give
\[
\lVert\hat\delta_{n,\lambda_n}-\delta^*\rVert_{L_2(P_X)}^2
=O_p\!\left(n^{-s\beta/(s\beta+1)}\vee n^{-1+\beta/(s\beta+1)}\right)
=O_p\!\left(n^{-1+\beta/(s\beta+1)}\right).
\]
The preliminary upper bound is asymptotically larger than the bound for the infeasible estimator. This preliminary bound establishes consistency when \(s>1-1/\beta\), but does not establish consistency at or below this threshold.
\end{remark}


Motivated by Remark~\ref{rem:rough-gap-limitation}, we next derive a population \(L_2(P_X)\) error bound for \(h_n\), defined in \eqref{eq:rough-gap-hn}, by invoking the norm comparison condition in Assumption~\ref{a:9} in Appendix~\ref{assum}. Related norm comparison mechanisms appear in the RKHS learning literature. For instance, \citet{fischer2020sobolev} combine integral operator techniques with embedding assumptions to obtain finite sample bounds in norms stronger than \(L_2\), whereas \citet{tuo2024asymptotic} impose Sobolev design regularity conditions that compare empirical and population norms. In the spirit of the norm comparison arguments \citep{fischer2020sobolev,tuo2024asymptotic}, and tailored to the comparison inequality developed here for \(h_n\), Assumption~\ref{a:9} formulates the population norm comparison required in the second stage analysis. Appendix~\ref{attain} provides a sufficient condition for Assumption~\ref{a:9}.

Fix \(\varepsilon\in(0,1)\). For \(n\ge n_{0,\varepsilon}\), on the event \(\Omega_{n,\varepsilon}\) in Assumption~\ref{a:9}, applying the norm comparison to the random element \(h_n\in\mathcal H_{K}\) yields
\[\lVert h_n\rVert_{L_2(P_X)}^2\le C_\varepsilon\Bigl(\lVert h_n\rVert_n^2+a_{n,\lambda}\lVert h_n\rVert_{\mathcal H_{K}}^2\Bigr).\]
Together with \eqref{eq:rough-gap-energy}, this yields the following population \(L_2(P_X)\) error bound.

\begin{theorem}[Rate for the final predictor]\label{prop:transfer-mid-gap}\label{thm:transfer-max}
Under Assumptions~\ref{a:1}--\ref{a:3}, \ref{a:5} and~\ref{a:9} in Appendix~\ref{assum}, with \(h_n\) defined by \eqref{eq:rough-gap-hn}, we have
\[
\lVert h_n\rVert_{L_2(P_X)}^2
=
O_p\left(
n^{-1}\Bigl(1+\frac{a_{n,\lambda}}{\lambda}\Bigr)
\right).
\]
If, in addition, the infeasible estimator satisfies
\[
\lVert\bar\delta_{n,\lambda}-\delta^*\rVert_{L_2(P_X)}^2
=
O_p\bigl(\mathfrak r_{n,\lambda}\bigr)
\]
for some deterministic positive sequence \(\mathfrak r_{n,\lambda}\), then
\[
\lVert\hat\delta_{n,\lambda}-\delta^*\rVert_{L_2(P_X)}^2
=
O_p\left(
\mathfrak r_{n,\lambda}
\vee
n^{-1}\Bigl(1+\frac{a_{n,\lambda}}{\lambda}\Bigr)
\right).
\]
Here \(\vee\) denotes the maximum. Moreover, we have
\[\lVert\hat\zeta_n-\zeta\rVert_{L_2(P_X)}^2
=
O_p\left(
\mathfrak r_{n,\lambda}
\vee
n^{-1}\Bigl(1+\frac{a_{n,\lambda}}{\lambda}\Bigr)
\right),
\]
where \(\hat\zeta_n\) is the final predictor in \eqref{eq:final-predictor}.
\end{theorem}

\begin{proof}[Proof sketch]
Assumption~\ref{a:9} and \eqref{eq:rough-gap-energy} bound \(\lVert h_n\rVert_{L_2(P_X)}^2\) in terms of \(\lVert b_n\rVert_n^2\), which is \(O_p(n^{-1})\) by \eqref{eq:stage1-fn-error-emp}. Combining this bound with the error of the infeasible estimator in \eqref{eq:stage2-error-decomp} gives the rate bound for the feasible estimator. The triangle inequality and \eqref{eq:stage1-fn-error-pop} give the same rate bound for the final predictor. See Appendix~\ref{app:proof-thm-transfer-max}.
\end{proof}

\begin{remark}[Rate transfer]
Theorem~\ref{thm:transfer-max} shows that the plug-in term does not alter the infeasible rate whenever
\[
n^{-1}\Bigl(1+\frac{a_{n,\lambda}}{\lambda}\Bigr)
=
O\bigl(\mathfrak r_{n,\lambda}\bigr).
\]
Assumption~\ref{a:9} only gives \(a_{n,\lambda}=o(n\lambda)\), which does not imply this comparison. Under the regularization scale \(\lambda\asymp n^{-\beta/(s\beta+1)}\) and the infeasible rate \(\mathfrak r_{n,\lambda}=n^{-s\beta/(s\beta+1)}\) from Proposition~\ref{prop:oracle-krr-general}, the comparison reduces to
\[
\frac{a_{n,\lambda}}{\lambda}
=
O\bigl(n^{1/(s\beta+1)}\bigr),
\]
equivalently,
\[
a_{n,\lambda}
=
O\bigl(n^{(1-\beta)/(s\beta+1)}\bigr).
\]
In particular, this comparison is satisfied in Corollary~\ref{cor:transfer-predictor}, where \(a_{n,\lambda}=\lambda\), and in the Sobolev specialization below.
\end{remark}

\begin{corollary}[Rates for residual KRR and the final predictor]\label{cor:transfer-predictor}
	Under Assumptions~\ref{a:1}--\ref{a:8} in Appendix~\ref{assum}, choose the regularization scale \(\lambda\) as in \eqref{RKHS-inf-seq}.
	Then Proposition~\ref{prop:bridge-implies-transfer} in Appendix~\ref{attain} implies that Assumption~\ref{a:9} in Appendix~\ref{assum} holds with
	\[
	\Omega_{n,\varepsilon}=\Omega_n^{\mathrm{br}},
	\qquad
	C_\varepsilon=2,
	\qquad
	a_{n,\lambda}=\lambda.
	\]
	Consequently,
	\[
	\lVert\hat\delta_{n,\lambda}-\delta^*\rVert_{L_2(P_X)}^2
	=
	O_p\left(n^{-s\beta/(s\beta+1)}\right).
	\]
	Moreover, for the final predictor \(\hat\zeta_n\) defined in \eqref{eq:final-predictor},
	\[
	\lVert\hat\zeta_n-\zeta\rVert_{L_2(P_X)}^2
	=
	O_p\left(n^{-s\beta/(s\beta+1)}\right).
	\]
	
\end{corollary}
This is an immediate consequence of Theorem~\ref{thm:transfer-max}, with
\(\mathfrak r_{n,\lambda}=n^{-s\beta/(s\beta+1)}\) from Proposition~\ref{prop:oracle-krr-general} and \(a_{n,\lambda}=\lambda\) from Proposition~\ref{prop:bridge-implies-transfer}.

\subsection{Sobolev specialization}\label{sec:sobolev-specialization}

We specialize the preceding analysis to the Sobolev setting with smoothness parameter \(r>d/2\). Under Assumptions~\ref{a:11} and~\ref{a:13}, the eigenvalue decay rate is \(\beta=2r/d\). By Proposition~\ref{prop:bridge-implies-transfer}, Assumption~\ref{a:9} holds with \(a_{n,\lambda_n}=\lambda_n\) at the regularization scale specified below.

We use the Sobolev norm in \citet[Appendix~C]{tuo2024asymptotic} at integer orders and the real interpolation definition in \citet[Section~3.1]{zhang2023optimality} at fractional orders.

\begin{definition}[Sobolev space of integer order]\label{def:sobolev-integer}
    Let \(\mathcal X\subset\mathbb R^d\) be a bounded domain, and let \(d\v{x}\) denote \(d\)-dimensional Lebesgue measure. For a positive integer \(a\), define
    \[
    H^a(\mathcal X)
    :=
    \left\{
    f\in L_2(\mathcal X,d\v{x}):
    D^\alpha f\in L_2(\mathcal X,d\v{x}),\ \lvert\alpha\rvert\le a
    \right\},
    \]
    where \(\alpha\) ranges over multi-indices and \(D^\alpha f\) denotes the corresponding weak derivative. The norm is
    \[
    \lVert f\rVert_{H^a(\mathcal X)}^2
    :=
    \sum_{\lvert\alpha\rvert\le a}
    \lVert D^\alpha f\rVert_{L_2(\mathcal X,d\v{x})}^2.
    \]
\end{definition}

\begin{definition}[Fractional Sobolev space]\label{def:sobolev-fractional}
    For \(a>0\) with \(a\notin\mathbb N\), let \(a_0:=\min\{k\in\mathbb N:k>a\}\). Define
    \[
    H^a(\mathcal X)
    :=
    \bigl(L_2(\mathcal X,d\v{x}),H^{a_0}(\mathcal X)\bigr)_{a/a_0,2},
    \]
    where \((\cdot,\cdot)_{\cdot,2}\) denotes real interpolation.
\end{definition}

Under Assumption~\ref{a:11} in Appendix~\ref{assum}, \(\mathcal H_{K}\) is identified with the Sobolev space \(H^r(\mathcal X)\), with equivalent norms, for some \(r>d/2\).

\begin{remark}[Mat\'ern verification of Assumption~\ref{a:11}]
Assumption~\ref{a:11} is satisfied by standard Mat\'ern-type Sobolev kernels. Specifically, if \(K(\v{x},\v{x}')=\Phi(\v{x}-\v{x}')\) is a stationary positive definite kernel on \(\mathbb R^d\) whose Fourier transform satisfies, for some \(r>d/2\),
	\[
	c_1(1+\lVert\omega\rVert_2^2)^{-r}
	\le
	\widehat\Phi(\omega)
	\le
	c_2(1+\lVert\omega\rVert_2^2)^{-r},
	\qquad
	\omega\in\mathbb R^d,
	\]
	with \(0<c_1\le c_2<\infty\), then the corresponding restricted native space is norm-equivalent to \(H^r(\mathcal X)\) under the domain regularity imposed in Assumption~\ref{a:11}; see \citet[Chapter~10]{wendland2004scattered} and \citet[Appendix~C]{tuo2024asymptotic}. In particular, the isotropic Mat\'ern family with smoothness parameter \(\nu_{\mathrm{Mat}}=r-d/2\) provides a standard sufficient specification for the Sobolev--RKHS equivalence required in Assumption~\ref{a:11}.
\end{remark}

Under Assumption~\ref{a:11} and the density condition in Assumption~\ref{a:13}, the eigenvalues of \(T\) in \eqref{eq:integral-operator} and the embedding index satisfy
\begin{equation}\label{eq:sobolev-beta}
\mu_j\asymp j^{-2r/d},\qquad
\beta=\frac{2r}{d},\qquad \alpha_0=\frac{d}{2r}.
\end{equation}
In particular, \([\mathcal H_{K}]^\alpha\hookrightarrow L_\infty(P_X)\) for \(d/(2r)<\alpha<1\); see \citet[Section~4]{fischer2020sobolev}. For a fixed \(s\in(0,2]\), the prediction regularization scale is
\begin{equation}\label{eq:sobolev-lambda}
\lambda_n\asymp n^{-\beta/(s\beta+1)}
=n^{-2r/(2rs+d)}.
\end{equation}

\begin{proposition}[Sobolev random-design comparison]\label{prop:sobolev-design-implies-a9}
Suppose Assumptions~\ref{a:5} and~\ref{a:11} and the density condition in Assumption~\ref{a:13} hold. For a fixed \(s\in(0,2]\), let \(\lambda_n\) satisfy \eqref{eq:sobolev-lambda}. With probability tending to one, the following inequality holds simultaneously for all \(v\in\mathcal H_{K}\):
\begin{equation}\label{eq:sobolev-regularized-comparison}
\lVert v\rVert_{L_2(P_X)}^2
\le 2\lVert v\rVert_n^2+\lambda_n\lVert v\rVert_{\mathcal H_{K}}^2.
\end{equation}
Thus Assumption~\ref{a:9} holds with \(a_{n,\lambda_n}=\lambda_n\). If Assumptions~\ref{a:1}--\ref{a:3} also hold, then
\begin{equation}\label{eq:sobolev-gap}
\lVert\hat\delta_{n,\lambda_n}-\bar\delta_{n,\lambda_n}\rVert_{L_2(P_X)}^2=O_p(n^{-1}).
\end{equation}
\end{proposition}

The comparison holds on a common event for all RKHS functions and hence applies to the random difference between the two estimators. Its proof is in Appendix~\ref{app:proofs-sobolev-specialization}.

\begin{theorem}[Sobolev prediction rate]\label{thm:sobolev-final-rate}
Suppose Assumptions~\ref{a:1}--\ref{a:5}, \ref{a:11}, and~\ref{a:13} hold. For a fixed source index \(s\in(0,2]\), choose \(\lambda_n\asymp n^{-2r/(2rs+d)}\) as in \eqref{eq:sobolev-lambda}. Then
\begin{equation}\label{eq:sobolev-delta-final-rate}
\lVert\hat\delta_{n,\lambda_n}-\delta^*\rVert_{L_2(P_X)}^2
=O_p\left(n^{-2rs/(2rs+d)}\right),
\end{equation}
and the final predictor in \eqref{eq:final-predictor} satisfies
\begin{equation}\label{eq:sobolev-zeta-final-rate}
\lVert\hat\zeta_n-\zeta\rVert_{L_2(P_X)}^2
=O_p\left(n^{-2rs/(2rs+d)}\right).
\end{equation}
\end{theorem}

\begin{proof}[Proof sketch]
Proposition~\ref{prop:sobolev-design-implies-a9} and Theorem~\ref{thm:transfer-max} transfer the rate bound in \citet[Theorem~3.6]{zhang2023optimality} from the infeasible estimator to both conclusions. The full proof is given in Appendix~\ref{theo:sobolev-final-rate}.
\end{proof}

The theorem establishes consistency of the corrected predictor even when the calibrated parametric model leaves a nonzero discrepancy from the conditional mean. The rate bound for its squared population prediction error is determined by the Sobolev order \(r\) of the RKHS, the source index \(s\) in \eqref{eq:a13-source}, and the input dimension \(d\). When \(0<s<1\), the required Sobolev order \(rs\) is below \(r\), so \(\delta^*\) need not belong to \(\mathcal H_{K}\). Estimating the first-stage parameter from the same sample does not worsen this bound.

\subsection{Comparison with direct kernel ridge regression}\label{sec:direct-krr}

The preceding bounds leave open whether the two-stage predictor improves on KRR applied directly to the responses. We compare the two procedures on the same sample, using the same fixed kernel \(K\). The comparison turns on how much the first-stage fit changes the bias due to regularization.

For an arbitrary response vector \(\v v=(v_1,\ldots,v_n)^\top\) and \(\lambda>0\), the KRR criterion in \eqref{eq:stage2-krr-defs} defines the linear map \(S_{n,\lambda}:\mathbb R^n\to\mathcal H_K\) by
\begin{equation}\label{eq:comparison-smoother}
 S_{n,\lambda}\v v
 =\arg\min_{h\in\mathcal H_K}
 \left\{\frac1n\sum_{i=1}^n\{v_i-h(\v X_i)\}^2+
           \lambda\lVert h\rVert_{\mathcal H_K}^2\right\}.
\end{equation}
For the parameters in \eqref{eq:stage1-pseudotruth} and \eqref{eq:stage1-theta-hat}, write \(m^*=m(\cdot,\v\theta^*)\) and \(\hat m_n=m(\cdot,\hat{\v\theta}_n)\). Let \(\v Y=(Y_1,\ldots,Y_n)^\top\) and \(\hat{\v R}_n=(\hat R_1,\ldots,\hat R_n)^\top\), where \(\hat R_i=Y_i-\hat m_n(\v X_i)\). Direct KRR and the two-stage predictor in \eqref{eq:final-predictor} are then
\begin{equation}\label{eq:comparison-predictors}
 D_\lambda=S_{n,\lambda}\v Y,\qquad
 F_\lambda=\hat m_n+S_{n,\lambda}\hat{\v R}_n.
\end{equation}
In this subsection and its proofs, we write \(\lVert\cdot\rVert_2\) for the \(L_2(P_X)\) norm. By \eqref{eq:population-prediction-error}, the squared population prediction errors are
\begin{equation}\label{eq:comparison-errors}
 R_D(\lambda)=\lVert D_\lambda-\zeta\rVert_2^2,\qquad
 R_F(\lambda)=\lVert F_\lambda-\zeta\rVert_2^2.
\end{equation}
Both errors integrate over a new input and remain random through the training sample \(D_n\) in \eqref{eq:training-sample}.

At the population level, direct KRR smooths the regression function \(\zeta\), whereas the two-stage procedure smooths only the discrepancy \(\delta^*\). The source condition with \(s=2\) (Assumption~\ref{a:comparison-source}) requires both functions to lie in the range of the integral operator \(T\) in \eqref{eq:integral-operator}. This ensures that their squared regularization biases, divided by \(\lambda^2\), have finite limits as \(\lambda\downarrow0\). For \(f\in\operatorname{Ran}(T)\), let \(T^{-1}f\) denote its unique preimage in \((\ker T)^\perp\). For such \(f\), the population KRR fit \(f_\lambda\) and its leading squared bias coefficient \(C_f\) are given by
\begin{equation}\label{eq:comparison-bias}
 \begin{aligned}
 f_\lambda&=\arg\min_{h\in\mathcal H_K}
 \{\lVert f-h\rVert_2^2+\lambda\lVert h\rVert_{\mathcal H_K}^2\},\\
 C_f&:=\lim_{\lambda\downarrow0}\frac{\lVert f_\lambda-f\rVert_2^2}{\lambda^2}
 =\lVert T^{-1}f\rVert_2^2
 =\sum_{j\ge1}\frac{\langle f,e_j\rangle_{L_2(P_X)}^2}{\mu_j^2}.
 \end{aligned}
\end{equation}
Appendix~\ref{app:comparison-tools} establishes this limit. Since \(m^*+(\delta^*)_\lambda-\zeta=(\delta^*)_\lambda-\delta^*\), the coefficients for direct KRR and the two-stage predictor are \(C_\zeta\) and \(C_{\delta^*}\), respectively.

\begin{theorem}[Common regularization]\label{thm:comparison-common}%
Suppose Assumptions~\ref{a:1}--\ref{a:3}, \ref{a:5}, \ref{a:6} and~\ref{a:comparison-source} hold. Let \(q_\beta=\beta/(2\beta+1)\). If both procedures use the same deterministic sequence \(\lambda_n\asymp n^{-q_\beta}\), as in \eqref{RKHS-inf-seq} with \(s=2\), then the errors in \eqref{eq:comparison-errors} satisfy
\begin{equation}\label{eq:comparison-difference}
 \frac{R_D(\lambda_n)-R_F(\lambda_n)}{\lambda_n^2}
 \xrightarrow{p} C_\zeta-C_{\delta^*} .
\end{equation}
In particular, if \(C_{\delta^*}<C_\zeta\), then
\(\mathbb P\{R_F(\lambda_n)<R_D(\lambda_n)\}\to1\).
\end{theorem}

\begin{proof}[Proof sketch]
Replacing \(\hat m_n\) by \(m^*\) in \eqref{eq:comparison-predictors} changes the two-stage predictor by \(O_p(n^{-1/2})\) in \(L_2(P_X)\), by Theorem~\ref{thm:stage1-main} and the comparison inequality \eqref{eq:rough-gap-energy} together with \eqref{eq:bridge-sharp-comparison}. The resulting predictor and direct KRR have the same smoothed noise, whose squared norm cancels in the difference. The cross terms are \(o_p(\lambda_n^2)\), leaving the difference in squared biases. Appendix~\ref{app:comparison-common} gives the proof.
\end{proof}

If \(C_{\delta^*}>C_\zeta\), \eqref{eq:comparison-difference} favors direct KRR. Equality leaves the ordering undetermined at this scale. The factors \(\mu_j^{-2}\) in \eqref{eq:comparison-bias} emphasize components that KRR shrinks more heavily.

For example, suppose that for some finite \(\mathcal I\subset\{1,2,\ldots\}\),
\[
 0\ne m^*\in\operatorname{span}\{e_j:j\in\mathcal I\},
 \qquad
 \langle\delta^*,e_j\rangle_{L_2(P_X)}=0
 \quad(j\in\mathcal I).
\]
Then \(C_\zeta-C_{\delta^*}=\lVert T^{-1}m^*\rVert_2^2>0\). For regression functions in the span of the leading kernel eigenfunctions, \citet[Theorem~3.2 and Section~5.1]{takhanov2026conditional} study the potential gain from leaving these components unpenalized in conditional KRR. Their residual fit uses a projected kernel, whereas the two-stage predictor in \eqref{eq:comparison-predictors} uses the original kernel \(K\).

Least squares, however, minimizes the unweighted squared distance in \eqref{eq:stage1-pseudotruth}, so a small value of that distance alone need not ensure a gain. To see this, take \(\zeta=e_1\) and \(m(\cdot,\theta)=\theta(e_1+t e_j)\), with \(j>1\), \(t>0\) and \(|\theta|\le2\). Then \(\theta^*=1/(1+t^2)\) and \(\lVert\delta^*\rVert_2^2=t^2/(1+t^2)\). For any fixed \(t\), however small,
\[
 C_{\delta^*}=\frac{t^4/\mu_1^2+t^2/\mu_j^2}{(1+t^2)^2}
 >\frac{1}{\mu_1^2}=C_\zeta
\]
for all sufficiently large \(j\).

We now allow direct KRR and the two-stage predictor to use different regularization parameters. The two smoothed noise terms then need not cancel, so we evaluate the contribution of the noise to each error. For a single kernel estimator, \citet{li2027generalization} derive an asymptotic expression for the squared error averaged over the noise conditional on the design. Here we retain the randomness of both the inputs and the errors in \eqref{eq:comparison-errors}.

\begin{theorem}[Separate regularization]\label{thm:comparison-separate}%
Suppose Assumptions~\ref{a:1}--\ref{a:3}, \ref{a:5}, \ref{a:6} and~\ref{a:comparison-source}--\ref{a:comparison-spectrum} hold. Let \(c_\mu\) and \(\sigma^2\) be the constants in \eqref{eq:comparison-spectrum}. For \(a>0\), define
\begin{equation}\label{eq:comparison-leading}
 V_\beta=c_\mu^{1/\beta}\int_0^\infty\frac{dt}{(1+t^\beta)^2},
 \qquad G_f(a)=C_fa^2+\sigma^2V_\beta a^{-1/\beta}.
\end{equation}
Let \(q_\beta\) be as in Theorem~\ref{thm:comparison-common}. For any fixed \(a_D,a_F>0\), the rescaled errors in \eqref{eq:comparison-errors} satisfy
\begin{equation}\label{eq:comparison-expansions}
 \begin{aligned}
 n^{2q_\beta}R_D(a_D n^{-q_\beta})&\xrightarrow{p}G_\zeta(a_D),\\
 n^{2q_\beta}R_F(a_F n^{-q_\beta})&\xrightarrow{p}G_{\delta^*}(a_F).
 \end{aligned}
\end{equation}
If \(C_\zeta,C_{\delta^*}>0\), the choices minimizing the respective leading terms are
\begin{equation}\label{eq:comparison-tuning}
 \lambda_{f,n}=\left(\frac{\sigma^2V_\beta}{2\beta C_f}\right)^{q_\beta}n^{-q_\beta},
 \qquad f\in\{\zeta,\delta^*\}.
\end{equation}
At these choices,
\begin{equation}\label{eq:comparison-ratio}
 \frac{R_F(\lambda_{\delta^*,n})}{R_D(\lambda_{\zeta,n})}
 \xrightarrow{p}
 \left(\frac{C_{\delta^*}}{C_\zeta}\right)^{1/(2\beta+1)} .
\end{equation}
\end{theorem}

\begin{proof}[Proof sketch]
At each fixed multiple of \(n^{-q_\beta}\), the squared bias contributes the first term in \(G_f\). The conditional mean of the squared norm of the smoothed noise gives the second, and its conditional variance is of smaller order than the square of this mean. Minimizing the two limiting expressions gives \eqref{eq:comparison-tuning} and \eqref{eq:comparison-ratio}. Details are in Appendix~\ref{app:comparison-separate}.
\end{proof}

When \(0<C_{\delta^*}<C_\zeta\), the residual fit can use stronger regularization and the limiting ratio is less than one. If the parametric model is correctly specified, \(C_{\delta^*}=0\) and \(G_{\delta^*}\) has no finite minimizer. The difference in \eqref{eq:comparison-difference} still applies in this case.

The preceding results concern a fixed regression function. If the discrepancy shrinks with \(n\), a bound on its size can guide the choice of a larger penalty. In the following result the errors in \eqref{eq:comparison-errors} are measured relative to the mean \(\zeta_n\) in row \(n\).

\begin{corollary}[Shrinking discrepancy]\label{cor:comparison-local}%
Under Assumptions~\ref{a:5}, \ref{a:6} and~\ref{a:comparison-local}, let \(\rho_n\) be the bound in \eqref{eq:comparison-local-source}. With \(q_\beta\) as in Theorem~\ref{thm:comparison-common} and fixed \(a>0\), take
\[
 \lambda_{D,n}=a n^{-q_\beta},\qquad
 \lambda_{F,n}=\{\max(1,n\rho_n^2)\}^{-q_\beta}.
\]
Then \(R_F(\lambda_{F,n})/R_D(\lambda_{D,n})\xrightarrow{p}0\).
\end{corollary}

The nonzero parametric component contributes a squared bias of order \(n^{-2q_\beta}\) to direct KRR. With stronger regularization of the residual fit, the squared prediction error of the two-stage predictor decreases faster than that of direct KRR. Appendix~\ref{app:comparison-local} gives the proof.

\section{Uncertainty quantification}\label{sec:uq}

This section establishes pointwise asymptotic normality of the final predictor and presents a fully refitted bootstrap for pointwise, simultaneous, and global uncertainty summaries.

\subsection{Pointwise asymptotic normality}\label{sec:pointwise-uq}

This section establishes pointwise asymptotic normality and consistent variance estimation for the two-stage predictor. At any fixed interior point \(\v x_0\in\mathcal X\), evaluation is a bounded linear functional on \(\mathcal H_K\), with the reproducing representation
\[
h(\v x_0)=\langle h,K(\cdot,\v x_0)\rangle_{\mathcal H_K},
\qquad h\in\mathcal H_K.
\]
Point evaluation is a special case of the KRR linear functionals studied by \citet[Sections~3.5 and~4.1]{tuo2024asymptotic}.

Both second-stage estimators admit weighted representations at \(\v x_0\). Let
\[
\m K_n=\{K(\v X_i,\v X_j)\}_{i,j=1}^n,\qquad
\v k_{0,n}=(K(\v X_1,\v x_0),\ldots,K(\v X_n,\v x_0))^\top
\]
be the kernel matrix and the kernel vector at \(\v x_0\), respectively. The common weight vector is
\begin{equation}\label{eq:pointwise-weights}
\v u_n=(u_{n,1},\ldots,u_{n,n})^\top
=(\m K_n+n\lambda_n \m{I}_n)^{-1}\v k_{0,n},
\end{equation}
where \(\m{I}_n\) is the \(n\times n\) identity matrix. For the residuals in \eqref{eq:stage2-residuals},
\[
R_i=\delta^*(\v X_i)+\epsilon_i,
\qquad
\hat R_i=R_i+b_n(\v X_i),
\]
write \(\v R_n=(R_1,\ldots,R_n)^\top\) and \(\hat{\v R}_n=(\hat R_1,\ldots,\hat R_n)^\top\). The second-stage estimators satisfy
\[
\begin{aligned}
\bar\delta_{n,\lambda_n}(\v x_0)
&=\v u_n^\top\v R_n=\sum_{i=1}^n u_{n,i}R_i,\\
\hat\delta_{n,\lambda_n}(\v x_0)
&=\v u_n^\top\hat{\v R}_n=\sum_{i=1}^n u_{n,i}\hat R_i.
\end{aligned}
\]
The difference between the KRR weighted sum of a function \(h\) and its value at \(\v x_0\) is defined as
\begin{equation}\label{eq:pointwise-functional}
\mathcal A_n(h):=\v u_n^\top\v h_n-h(\v x_0)
=\sum_{i=1}^n u_{n,i}h(\v X_i)-h(\v x_0).
\end{equation}
Here \(\v h_n=(h(\v X_1),\ldots,h(\v X_n))^\top\) for \(h:\mathcal X\to\mathbb R\).
With \(b_n\) defined in \eqref{eq:stage1-plugin-bias}, the final prediction error has the exact decomposition
\begin{equation}\label{eq:pointwise-stage-decomposition}
\begin{aligned}
\hat\zeta_n(\v x_0)-\zeta(\v x_0)
&=\bar\delta_{n,\lambda_n}(\v x_0)-\delta^*(\v x_0)+\mathcal A_n(b_n)\\
&=\sum_{i=1}^n u_{n,i}\epsilon_i+\mathcal A_n(\delta^*)+\mathcal A_n(b_n).
\end{aligned}
\end{equation}
The three terms are the noise contribution, the regularization bias, and the effect of estimating the first stage, respectively.

Let \(\sigma^2(\v x)=\operatorname{Var}(\epsilon\mid\v X=\v x)\) denote the conditional error variance. Assumptions~\ref{a:2} and~\ref{a:14} allow heteroskedastic and non-Gaussian errors.

For a fixed kernel and a deterministic regularization parameter \(\lambda_n\), the weights in \eqref{eq:pointwise-weights} depend only on the design points. The conditional variance of the noise term in \eqref{eq:pointwise-stage-decomposition} is therefore
\begin{equation}\label{eq:pointwise-variance}
V_n(\v x_0)
=\operatorname{Var}\!\left(\sum_{i=1}^n u_{n,i}\epsilon_i\,\middle|\,\v X_1,\ldots,\v X_n\right)
=\sum_{i=1}^n u_{n,i}^2\sigma^2(\v X_i).
\end{equation}
We estimate this variance from the fitted residuals:
\begin{equation}\label{eq:pointwise-variance-estimator}
\hat V_n(\v x_0):=\sum_{i=1}^n u_{n,i}^2\hat e_i^2,
\qquad
\hat e_i:=Y_i-\hat\zeta_n(\v X_i).
\end{equation}

\begin{theorem}[Pointwise asymptotic normality]\label{thm:pointwise-normality}
Suppose Assumptions~\ref{a:1}--\ref{a:3}, \ref{a:5}, \ref{a:11}, and~\ref{a:14}--\ref{a:15}, together with the density condition \eqref{eq:a13-density}, hold. Put \(\beta=2r/d>1\). For the fixed interior point \(\v x_0\),
\[
V_n(\v x_0)\asymp_p n^{-1}\lambda_n^{-1/\beta},
\qquad
\frac{\hat V_n(\v x_0)}{V_n(\v x_0)}\to_p1,
\]
and
\begin{equation}\label{eq:pointwise-studentized-clt}
\frac{\hat\zeta_n(\v x_0)-\zeta(\v x_0)}
{\sqrt{\hat V_n(\v x_0)}}\ \Rightarrow\ N(0,1).
\end{equation}
\end{theorem}

\begin{proof}[Proof sketch]
Bounds on the KRR weights give the variance order and a conditional central limit theorem for the noise term in \eqref{eq:pointwise-stage-decomposition}. The regularization bias and the contribution from the first stage are negligible relative to \(V_n(\v x_0)^{1/2}\). Ratio consistency of \(\hat V_n(\v x_0)\) then gives \eqref{eq:pointwise-studentized-clt} by Slutsky's theorem. The full proof is given in Appendix~\ref{app:proof-pointwise-main}.
\end{proof}

The theorem gives inference for the conditional mean at a fixed interior point, with both stages fitted to the same sample.

For a fixed \(\alpha\in(0,1)\), an asymptotic \(100(1-\alpha)\%\) confidence interval for \(\zeta(\v x_0)\) is
\begin{equation}\label{eq:pointwise-confidence-interval}
\left[\hat\zeta_n(\v x_0)-z_{1-\alpha/2}\sqrt{\hat V_n(\v x_0)},\
\hat\zeta_n(\v x_0)+z_{1-\alpha/2}\sqrt{\hat V_n(\v x_0)}\right],
\end{equation}
where \(z_{1-\alpha/2}\) is the \((1-\alpha/2)\) quantile of the standard normal distribution. Its coverage probability tends to \(1-\alpha\).

The regularization conditions in Assumption~\ref{a:15} are satisfied by \(\lambda_n\asymp n^{-\gamma}\) with \(1<\gamma<2r/d\) and \(d/(2r)<a<1/\gamma\).

\begin{corollary}[Homoskedastic variance estimate]\label{cor:pointwise-homoskedastic}
Under the assumptions of Theorem~\ref{thm:pointwise-normality}, suppose
\[
\operatorname{Var}(\epsilon\mid\v X)=\sigma^2>0
\quad\text{almost surely},
\]
where \(\sigma^2\) is the common conditional error variance. Then
\[
\hat\sigma_n^2:=\frac1n\sum_{i=1}^n\hat e_i^2\to_p\sigma^2.
\]
The studentized limit in \eqref{eq:pointwise-studentized-clt} and the confidence interval in \eqref{eq:pointwise-confidence-interval} remain valid with \(\hat V_n(\v x_0)\) replaced by
\[
\hat\sigma_n^2\,\v k_{0,n}^{\top}
(\m K_n+n\lambda_n\m I_n)^{-2}\v k_{0,n}
=\hat\sigma_n^2\sum_{i=1}^n u_{n,i}^2.
\]
\end{corollary}

The proof is given in Appendix~\ref{app:proof-pointwise-main}.

\subsection{Fully refitted bootstrap}\label{sec:bootstrap-uq}

For functional uncertainty summaries, we use a nonparametric pairs bootstrap \citep{efron1979bootstrap,freedman1981bootstrapping,wu1986jackknife}. As in \citet[Section~3]{wong2017frequentist}, we refit both stages in each bootstrap sample.
\begin{algorithm}[H]
\caption{Fully refitted pairs bootstrap for the calibrated predictor}
\label{alg:bootstrap-final-predictor}
\begin{algorithmic}[1]
\STATE Fit the two-stage estimator on \(D_n\) and form \(\hat\zeta_n(\v{x})=m(\v{x},\hat{\v{\theta}}_n)+\hat\delta_{n,\lambda}(\v{x})\).
\FOR{\(b=1,\ldots,B\)}
\STATE Draw \(D_n^{*(b)}=\{(\v{X}_i^{*(b)},Y_i^{*(b)})\}_{i=1}^n\) by resampling \(n\) pairs with replacement from \(D_n\).
\STATE Refit the first stage on \(D_n^{*(b)}\) to obtain \(\hat{\v{\theta}}_n^{*(b)}\).
\STATE Set \(\hat R_i^{*(b)}=Y_i^{*(b)}-m(\v X_i^{*(b)},\hat{\v\theta}_n^{*(b)})\), \(i=1,\ldots,n\).
\STATE Refit KRR to \(\{(\v X_i^{*(b)},\hat R_i^{*(b)})\}_{i=1}^n\) with the same rule for selecting tuning parameters, obtaining \(\hat\delta_{n,\lambda}^{*(b)}\).
\STATE Form \(\hat\zeta_n^{*(b)}(\v{x})=m(\v{x},\hat{\v{\theta}}_n^{*(b)})+\hat\delta_{n,\lambda}^{*(b)}(\v{x})\).
\ENDFOR
\STATE Return \(\{\hat\zeta_n^{*(b)}:b=1,\ldots,B\}\).
\end{algorithmic}
\end{algorithm}

Any tuning rule used on the original sample is repeated within each bootstrap resample. Under a fixed-design model with homoskedastic additive errors, a residual bootstrap keeps the design points \(\{\v x_i\}_{i=1}^n\) fixed and regenerates the responses. Define
\begin{equation}\label{eq:fixed-design-bootstrap-residuals}
\hat e_i
=
Y_i-\hat\zeta_n(\v x_i),
\qquad
\tilde e_i
=
\hat e_i-\frac1n\sum_{j=1}^n\hat e_j,
\qquad i=1,\ldots,n.
\end{equation}
For each replicate, draw \(e_1^{*(b)},\ldots,e_n^{*(b)}\) with replacement from \(\{\tilde e_1,\ldots,\tilde e_n\}\), set
\[
Y_i^{*(b)}=\hat\zeta_n(\v x_i)+e_i^{*(b)},
\qquad
D_n^{*(b)}=\{(\v x_i,Y_i^{*(b)})\}_{i=1}^n,
\]
and then rerun the same fully refitted two-stage procedure.

At each evaluation point, a pointwise percentile interval is obtained from the empirical \(\alpha/2\) and \(1-\alpha/2\) quantiles of the refitted predictions.

The same bootstrap replicates can be used to assess uncertainty jointly over a fixed grid \(G_J=\{\v x_1,\ldots,\v x_J\}\subset\mathcal X\). For each replicate, the largest absolute deviation over \(G_J\) is
\[
T_b
:=
\max_{1\le g\le J}
\left|
\hat\zeta_n^{*(b)}(\v x_g)-\hat\zeta_n(\v x_g)
\right|,
\qquad b=1,\ldots,B.
\]
The empirical \((1-\alpha)\)-quantile of these maxima, denoted by \(q_{1-\alpha}^{\mathrm{sup}}\), gives the common half-width of the simultaneous bootstrap intervals
\[
\left[
\hat\zeta_n(\v{x}_g)-q_{1-\alpha}^{\mathrm{sup}},
\,
\hat\zeta_n(\v{x}_g)+q_{1-\alpha}^{\mathrm{sup}}
\right],
\qquad g=1,\ldots,J.
\]

Global uncertainty is described by an \(L_2(\tilde P)\) confidence ball centered at \(\hat\zeta_n\), where \(\tilde P\) is a reference measure. Its radius is obtained from the bootstrap distances
\[
R_{n,b}^{*,L_2}(\tilde P)
:=
\left\|
\hat\zeta_n^{*(b)}-\hat\zeta_n
\right\|_{L_2(\tilde P)},
\qquad b=1,\ldots,B.
\]
Taking their empirical \((1-\alpha)\)-quantile \(q_{1-\alpha}^{L_2}(\tilde P)\) as the radius gives
\[
\mathcal B_{1-\alpha}^{L_2}(\tilde P)
:=
\left\{
g:
\|g-\hat\zeta_n\|_{L_2(\tilde P)}
\le
q_{1-\alpha}^{L_2}(\tilde P)
\right\}.
\]
When \(P_X\) is known, \(\tilde P\) may be represented by a fixed external Monte Carlo or quadrature grid; otherwise one may use the empirical design measure.

\begin{remark}[Bootstrap coverage]\label{rem:bootstrap-bias-caveat}
Smoothing bias can affect the coverage of bootstrap confidence intervals in nonparametric regression \citep{hardle1988bootstrapping,hall2013simple,wong2017frequentist}. Section~\ref{sec:simulation} examines empirical coverage for the simultaneous intervals and global \(L_2\) regions under the tuning procedures used in the simulations.
\end{remark}

Proposition~\ref{prop:uq-theta-wald} gives conditions for constructing a Wald confidence region for \(\v{\theta}^*\) and intervals for linear contrasts and the parametric fit. The construction combines the asymptotic normality in Theorem~\ref{thm:stage1-main} with the consistency of the covariance estimator \eqref{eq:uq-sandwich-estimator} established in Lemma~\ref{lem:uq-theta-plug-in}.

\section{Numerical experiments}\label{sec:simulation}

This section examines the practical performance of the proposed Two-stage predictor through several numerical experiments, including Monte Carlo simulations and two real applications. Throughout this section, the kernel methods use Mat\'ern kernels with smoothness parameter \(\nu=5/2\).

 The common competitors comprise the parametric regression model (Parametric), direct kernel ridge regression (KRR), a KRR model with an unpenalized linear term (Partially-linear-KRR), penalized spline regression (P-spline; \citealt{eilers1996flexible}), gradient boosting machines (GBM; \citealt{friedman2001greedy}), and the proposed Two-stage procedure. Partially-linear-KRR takes the form
\[
m(\v{x})=h(\v{x})^\top\beta+g(\v{x}),\qquad h(\v{x})=(1,x_1,\ldots,x_d)^\top,
\]
and estimates \((\beta,g)\) by
\[
\min_{\beta
\in\mathbb{R}^{d+1},g\in\mathcal{H}_K} \left\{
n^{-1}\sum_{i=1}^n\{y_i-h(\v{x}_i)^\top\beta-g(\v{x}_i)\}^2+\lambda\|g\|_{\mathcal{H}_K}^2\right\},
\]
whose solution is characterized by the generalized representer theorem and by regularized kernel methods with offset terms \citep{scholkopf2001generalized,devito2004regularized}.

We select the regularization parameter $\lambda$ and other smoothing parameters by cross validation. Integrated prediction errors are approximated on a fixed external scrambled Sobol point set \citep{joe2008constructing}. To assess uncertainty, we report bootstrap summaries only for the final Two-stage predictor, using a fixed grid on the input domain for simultaneous confidence intervals and the same integration scheme for global $L_2(P_X)$ summaries.

For the prediction comparisons in Configurations A--C and Friedman \#3, each setting uses 200 independent Monte Carlo replications. We report Monte Carlo means of the numerically approximated $L_2(P_X)$ prediction errors.

For Configurations A--C, we use the shifted Legendre basis
\begin{equation}
\label{eq:sim-legendre-basis}
L_1(t)=2t-1,
\qquad
L_2(t)=6t^2-6t+1.
\end{equation}

\subsection{Configuration A: correctly specified parametric model}\label{sec:sim-a}

For each $n\in\{10,50,100\}$, we draw $\boldsymbol{X}=(X_1,X_2)^\top\sim\mathrm{Unif}([0,1]^2)$ and generate $Y=\zeta_{\mathrm A}(\boldsymbol{X})+0.1\varepsilon$ with $\varepsilon\sim N(0,1)$. The first-stage parametric model is
\[
\begin{gathered}
m_{\mathrm A}(\v{x},\v{\theta})
=
1+\v{\theta}_{\mathrm A,1}L_1(x_1)+\v{\theta}_{\mathrm A,2}L_2(x_2)+\v{\theta}_{\mathrm A,3}L_1(x_1)L_1(x_2),
\\
\v{\theta}^\ast_{\mathrm A}=(0.50,\ 0.25,\ 0.30)^\top,
\end{gathered}
\]
where $L_1$ and $L_2$ are defined in \eqref{eq:sim-legendre-basis}. The discrepancy is $\delta^{*}_{\mathrm A}\equiv0$, so that $\zeta_{\mathrm A}(\boldsymbol{x})=m_{\mathrm A}(\boldsymbol{x},\boldsymbol{\theta}^{*}_{\mathrm A})$. Table~\ref{tab:sim-a-main} shows that Parametric attains the smallest prediction error at all three sample sizes, while Two-stage is uniformly second. The second-stage correction increases the reported mean prediction error relative to the correctly specified parametric fit at each sample size, but Two-stage remains more accurate than the other competitors.

\begin{table}[H]
\centering
\caption{Prediction error in Configuration A. Monte Carlo standard errors are in parentheses.}
\label{tab:sim-a-main}
\small
\begin{tabular}{lccc}
\toprule
Method & \(n=10\) & \(n=50\) & \(n=100\) \\
\midrule
Parametric & 0.0620 (0.0021) & 0.0219 (0.0007) & 0.0167 (0.0005) \\
KRR        & 0.2013 (0.0039) & 0.1133 (0.0017) & 0.0994 (0.0011) \\
Partially-linear-KRR & 0.1502 (0.0038) & 0.0624 (0.0010) & 0.0519 (0.0006) \\
P-spline   & 0.2325 (0.0048) & 0.0432 (0.0009) & 0.0314 (0.0005) \\
GBM        & 0.2001 (0.0029) & 0.0952 (0.0009) & 0.0741 (0.0005) \\
Two-stage  & 0.0705 (0.0022) & 0.0258 (0.0008) & 0.0195 (0.0006) \\
\bottomrule
\end{tabular}
\end{table}

The corresponding first-stage parameter summaries are reported in Appendix~\ref{app:sim-first-stage}. The Monte Carlo means remain close to the target values, which is consistent with the correct specification of the parametric model.

\subsection{Configuration B: a smooth additive discrepancy}

We use a different \((\zeta,m)\) pairing, again in the sense of \citet{wong2016supplemental}. We again take \(\v{X}=(X_1,X_2)^\top\sim \mathrm{Unif}([0,1]^2)\), generate \(Y=\zeta_{\mathrm B}(\v{X})+0.1\varepsilon\) with \(\varepsilon\sim N(0,1)\), and consider \(n\in\{10,50,100\}\). The parametric model is
\[
m_{\mathrm B}(\v{x},\v{\theta})
=
1+\v{\theta}_{\mathrm B,1}L_1(x_1)+\v{\theta}_{\mathrm B,2}L_1(x_2)L_2(x_1),
\qquad
\v{\theta}^\ast_{\mathrm B}=(0.50,\ 0.35)^\top,
\]
and the discrepancy is
\[
\delta^\ast_{\mathrm B}(\v{x})=0.24L_2(x_2)+0.21\cos(2\pi x_1).
\]
Here \(L_1\) and \(L_2\) are defined in \eqref{eq:sim-legendre-basis}, and the true regression surface is \(\zeta_{\mathrm B}(\v{x})=m_{\mathrm B}(\v{x},\v{\theta}^\ast_{\mathrm B})+\delta^\ast_{\mathrm B}(\v{x})\). Table~\ref{tab:sim-b-main} shows that Two-stage attains the smallest mean prediction error at all three sample sizes. The improvement over Parametric is substantial throughout, and Parametric remains clearly behind KRR, Partially-linear-KRR, and Two-stage. This pattern reflects the contribution of the second stage correction beyond the parametric model.

\begin{table}[H]
\centering
\caption{Prediction error in Configuration B. Monte Carlo standard errors are in parentheses.}
\label{tab:sim-b-main}
\small
\begin{tabular}{lccc}
\toprule
Method & \(n=10\) & \(n=50\) & \(n=100\) \\
\midrule
Parametric & 0.2096 (0.0017) & 0.1893 (0.0004) & 0.1864 (0.0002) \\
KRR        & 0.2020 (0.0049) & 0.0702 (0.0015) & 0.0470 (0.0007) \\
Partially-linear-KRR & 0.1860 (0.0041) & 0.0716 (0.0014) & 0.0472 (0.0007) \\
P-spline   & 0.2682 (0.0054) & 0.0996 (0.0011) & 0.0758 (0.0006) \\
GBM        & 0.2064 (0.0031) & 0.1211 (0.0009) & 0.0938 (0.0006) \\
Two-stage  & 0.1764 (0.0034) & 0.0654 (0.0011) & 0.0450 (0.0006) \\
\bottomrule
\end{tabular}
\end{table}

The corresponding first-stage parameter summaries are reported in Appendix~\ref{app:sim-first-stage}. The means remain close to the induced projection target, which is consistent with the role of the first-stage fit in the overall decomposition.

We evaluate the fully refitted pairs bootstrap using nominal $95\%$ simultaneous confidence intervals and $L_2(P_X)$ confidence balls. At $n=50$, we use $R=200$ independent Monte Carlo replications. Table~\ref{tab:sim-b-bootstrap} shows that both empirical coverages are slightly above the nominal level.

\begin{table}[H]
\centering
\caption{Bootstrap uncertainty summaries for Configuration B. Monte Carlo standard errors are in parentheses.}
\label{tab:sim-b-bootstrap}
\small
\begin{tabular}{lc}
\toprule
Metric & Estimate \\
\midrule
Simultaneous coverage & 98.00\% (0.99\%) \\
Average simultaneous interval length & 0.5708 (0.0086) \\
\(L_2(P_X)\) ball coverage & 98.50\% (0.86\%) \\
Average \(L_2(P_X)\) ball radius & 0.1245 (0.0014) \\
\bottomrule
\end{tabular}
\end{table}

\subsection{Configuration C: Box--Cox power link misspecification}

\begin{figure}[H]
\centering
\includegraphics[width=0.92\textwidth]{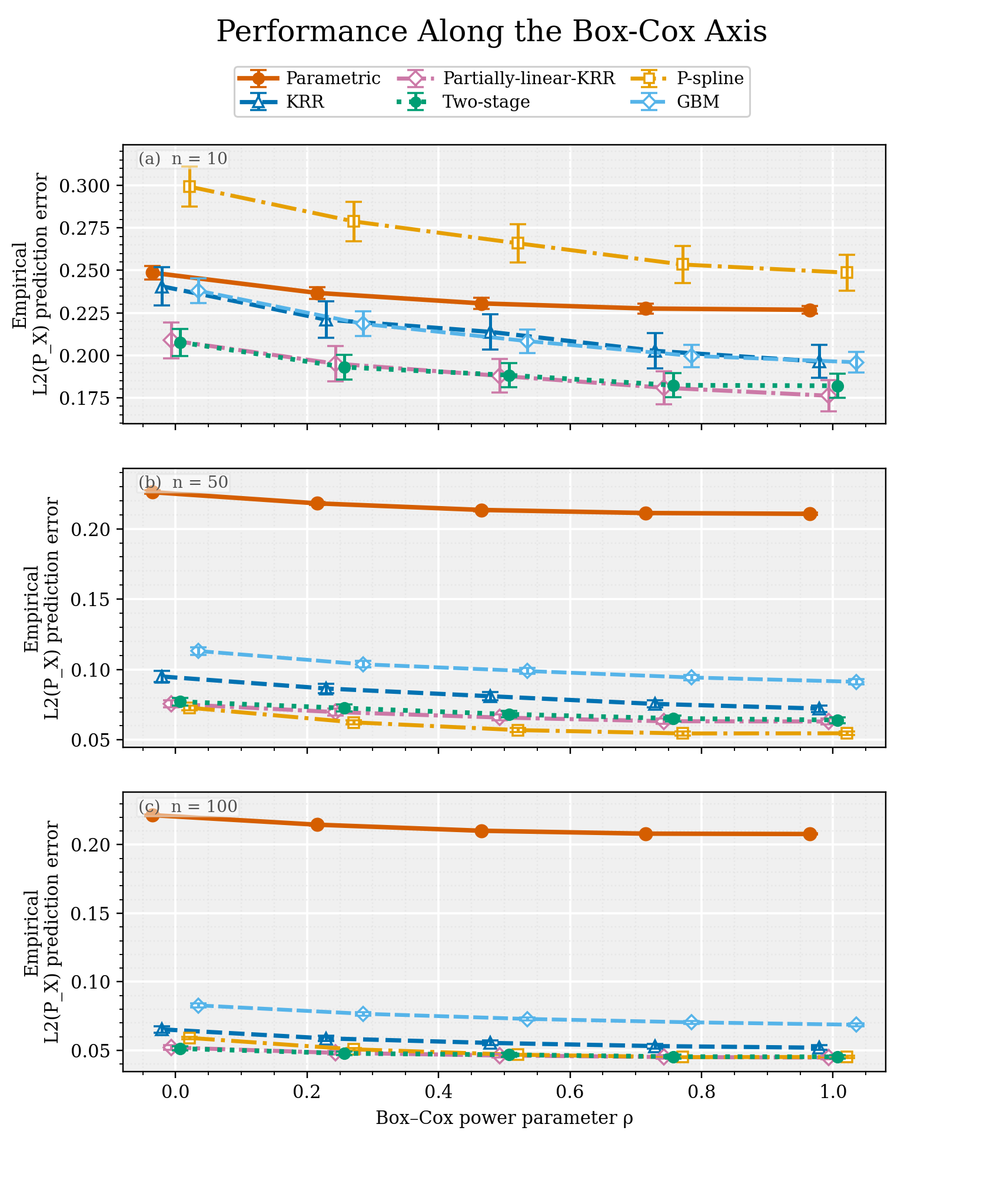}
\caption{Prediction error in Configuration C across the Box--Cox power parameter $\rho$, with 95\% Monte Carlo error bars.}
\label{fig:sim-c-boxcox}
\end{figure}

We consider a Box--Cox type parametric mean link \citep{box1964analysis,mccullagh1989generalized,basu2005estimating} on the same design domain \(\v{X}=(X_1,X_2)^\top\sim \mathrm{Unif}([0,1]^2)\), with \(Y=\zeta_\rho(\v{X})+0.1\varepsilon\), \(\varepsilon\sim N(0,1)\), and \(n\in\{10,50,100\}\). The parametric model is
\begin{equation}\label{eq:sim-boxcox-link}
m_{\rho}(\v{x};\v{\theta})=
\begin{cases}
\{1+\rho\eta(\v{x};\v{\theta})\}^{1/\rho}, & \rho\neq 0,\\
\exp\{\eta(\v{x};\v{\theta})\}, & \rho=0,
\end{cases}
\end{equation}
where \(\eta(\v{x};\v{\theta})=\theta_1L_1(x_1)+\theta_2L_1(x_2)\) and \(L_1\) and \(L_2\) are defined in \eqref{eq:sim-legendre-basis}, with parameter constraints ensuring \(1+\rho\eta(\v{x};\v{\theta})>0\) throughout \([0,1]^2\). With \(\eta^\circ(\v{x})=0.30L_1(x_1)+0.22L_1(x_2)\) and
\[
q(\v{x})=0.10L_2(x_1)+0.05L_2(x_1)L_2(x_2)+0.18\cos(2\pi x_1)+0.16\cos(2\pi x_2),
\]
the true regression model is
\[
\zeta_\rho(\v{x})=
\begin{cases}
\{1+\rho[\eta^\circ(\v{x})+q(\v{x})]\}^{1/\rho}, & \rho>0,\\
\exp\{\eta^\circ(\v{x})+q(\v{x})\}, & \rho=0,
\end{cases}
\]
and we vary the power link parameter over \(\rho\in\{0,0.25,0.5,0.75,1\}\). Figure~\ref{fig:sim-c-boxcox} shows that no single method dominates uniformly over the entire Box--Cox axis. At \(n=10\), Two-stage and Partially-linear-KRR attain the smallest errors over most values of \(\rho\), without uniform dominance between them. At \(n=50\), P-spline has the lowest mean error at all five values of \(\rho\). At \(n=100\), the ordering of P-spline, Two-stage, and Partially-linear-KRR varies with \(\rho\). Parametric remains clearly inferior along the power link parameter grid. These results show that Two-stage remains competitive throughout the power link parameter grid. Full numerical results by sample size are reported in Appendix~\ref{app:sim-config-c}.

Bootstrap performance is assessed across the full Box--Cox axis at \(n=100\), using nominal \(95\%\) simultaneous confidence intervals and \(L_2(P_X)\) confidence balls. For each value of \(\rho\), we use \(R=200\) independent Monte Carlo replications. Table~\ref{tab:sim-c-bootstrap} shows that simultaneous coverage increases mildly with \(\rho\), moving from slight undercoverage to coverage near the nominal level. The \(L_2(P_X)\) ball coverage follows a similar direction and is somewhat conservative for larger \(\rho\).

\begin{table}[H]
\centering
\caption{Bootstrap uncertainty summaries for Configuration C. Monte Carlo standard errors are in parentheses.}
\label{tab:sim-c-bootstrap}
\small
\resizebox{\linewidth}{!}{%
\begin{tabular}{lcccc}
\toprule
\(\rho\) & Simultaneous coverage & Average simultaneous interval length & \(L_2(P_X)\) ball coverage & Average \(L_2(P_X)\) ball radius \\
\midrule
\(0.00\) & 93.50\% (1.75\%) & 0.3557 (0.0062) & 93.50\% (1.75\%) & 0.0743 (0.0007) \\
\(0.25\) & 93.50\% (1.75\%) & 0.3402 (0.0055) & 97.00\% (1.21\%) & 0.0721 (0.0006) \\
\(0.50\) & 94.50\% (1.62\%) & 0.3304 (0.0050) & 98.00\% (0.99\%) & 0.0708 (0.0006) \\
\(0.75\) & 95.50\% (1.47\%) & 0.3255 (0.0047) & 98.50\% (0.86\%) & 0.0701 (0.0006) \\
\(1.00\) & 95.50\% (1.47\%) & 0.3214 (0.0046) & 99.00\% (0.71\%) & 0.0696 (0.0006) \\
\bottomrule
\end{tabular}
}
\end{table}

\subsection{Friedman \#3 phase angle mechanism}

We adopt the Friedman \#3 mechanism of \citet{friedman1991mars}, which describes the phase angle in an alternating current series circuit. Its regression surface combines multiplicative interactions, reciprocal terms, and a nonlinear angular link. Here \(\v{X}=(X_1,X_2,X_3,X_4)^\top\) has independent coordinates with \(X_1\sim \mathrm{Unif}(0,100)\), \(X_2\sim \mathrm{Unif}(40\pi,560\pi)\), \(X_3\sim \mathrm{Unif}(0,1)\), and \(X_4\sim \mathrm{Unif}(1,11)\), and the response is
\[
Y=\zeta_{\mathrm F}(\v{X})+\sigma_{\mathrm F}\varepsilon,\qquad \varepsilon\sim N(0,1),
\]
with
\[
\zeta_{\mathrm F}(\v{x})=\arctan\!\left(\frac{x_2x_3-(x_2x_4)^{-1}}{x_1}\right),
\]
sample sizes \(n\in\{50,100,200\}\), and Gaussian noise calibrated to yield a \(3{:}1\) signal-to-noise ratio, equivalently \(\sigma_{\mathrm F}=\operatorname{sd}\{\zeta_{\mathrm F}(\v{X})\}/3\). The first-stage parametric model is
\[
m_{\mathrm F}(\v{x};\v{\theta})
=
\theta_1+\theta_2\arctan\!\left(
\frac{\theta_3x_3}{x_1/100+\theta_4}
\right),
\]
where \(\theta_3>0\) and \(\theta_4\ge 0\). This parametric model preserves the main nonlinear structure of Friedman \#3 but remains deliberately misspecified. In this experiment we additionally compare with multivariate adaptive regression splines (MARS; \citealt{friedman1991mars}).

Table~\ref{tab:sim-d-main} shows that Two-stage attains the smallest prediction error at all three sample sizes. The gain over Parametric remains substantial throughout, and MARS consistently ranks second. The results show that the decomposition remains effective under substantial misspecification of the parametric component.

\begin{table}[H]
\centering
\caption{Prediction error for Friedman \#3. Monte Carlo standard errors are in parentheses.}
\label{tab:sim-d-main}
\small
\begin{tabular}{lccc}
\toprule
Method & \(n=50\) & \(n=100\) & \(n=200\) \\
\midrule
Parametric & 0.1744 (0.0019) & 0.1621 (0.0007) & 0.1579 (0.0002) \\
KRR & 0.1738 (0.0016) & 0.1422 (0.0010) & 0.1188 (0.0006) \\
Partially-linear-KRR & 0.1697 (0.0015) & 0.1385 (0.0009) & 0.1167 (0.0006) \\
P-spline & 0.1904 (0.0009) & 0.1331 (0.0007) & 0.1152 (0.0003) \\
GBM & 0.1681 (0.0019) & 0.1308 (0.0012) & 0.1023 (0.0007) \\
MARS & 0.1641 (0.0021) & 0.1159 (0.0013) & 0.0905 (0.0011) \\
Two-stage & 0.1208 (0.0025) & 0.0883 (0.0012) & 0.0717 (0.0005) \\
\bottomrule
\end{tabular}
\end{table}

At $n=100$, we assess the fully refitted pairs bootstrap using $R=200$ independent Monte Carlo replications. Both the simultaneous coverage and the \(L_2(P_X)\) ball coverage are close to the nominal \(95\%\) level (Table~\ref{tab:sim-d-bootstrap}).

\begin{table}[H]
\centering
\caption{Bootstrap uncertainty summaries for Friedman \#3. Monte Carlo standard errors are in parentheses.}
\label{tab:sim-d-bootstrap}
\small
\begin{tabular}{lc}
\toprule
Metric & Estimate \\
\midrule
Simultaneous coverage & 97.00\% (1.21\%) \\
Average simultaneous interval length & 0.4470 (0.0064) \\
\(L_2(P_X)\) ball coverage & 96.50\% (1.30\%) \\
Average \(L_2(P_X)\) ball radius & 0.1268 (0.0018) \\
\bottomrule
\end{tabular}
\end{table}

\subsection{Pointwise confidence intervals}\label{sec:sim-pointwise}

We use the data-generating mechanisms of Configurations B and C and Friedman \#3 to assess the empirical performance of the pointwise confidence intervals in \eqref{eq:pointwise-confidence-interval}. The second stage uses the Mat\'ern kernel family specified above. The regularization parameter $\lambda$ is selected by cross validation from a candidate grid scaled with sample size at a rate compatible with Assumption~\ref{a:15}. For each scenario, a set of interior evaluation points is fixed across sample sizes and Monte Carlo replications.

Tables~\ref{tab:sim-pointwise-coverage} and~\ref{tab:sim-pointwise-length} report coverage of nominal $95\%$ pointwise confidence intervals and interval lengths, respectively, averaged first over the evaluation points and then over independent Monte Carlo replications. Both tables use the same replications: $1{,}000$ for Configurations B and C at $n=3{,}000$ and for Friedman \#3 at $n=3{,}000$ and $12{,}000$, and $200$ for all other reported settings.

\begin{table}[H]
\centering
\caption{Average pointwise coverage of nominal $95\%$ confidence intervals. Monte Carlo standard errors are in parentheses.}
\label{tab:sim-pointwise-coverage}
\footnotesize
\setlength{\tabcolsep}{2pt}
\renewcommand{\arraystretch}{0.85}
\begin{tabular*}{\linewidth}{@{\extracolsep{\fill}}rccccccc@{}}
\toprule
\(n\) & B & C, \(\rho=0\) & C, \(\rho=0.25\) & C, \(\rho=0.5\) & C, \(\rho=0.75\) & C, \(\rho=1\) & Friedman \\
\midrule
100 & 82.83\% & 81.00\% & 81.78\% & 82.33\% & 81.94\% & 81.94\% & 39.81\% \\
 & (0.89\%) & (0.95\%) & (0.92\%) & (0.91\%) & (0.93\%) & (0.93\%) & (1.28\%) \\[2pt]
200 & 90.50\% & 88.67\% & 89.39\% & 89.61\% & 89.61\% & 89.94\% & 56.06\% \\
 & (0.71\%) & (0.73\%) & (0.72\%) & (0.70\%) & (0.68\%) & (0.68\%) & (1.19\%) \\[2pt]
500 & 92.61\% & 93.28\% & 93.28\% & 93.44\% & 93.33\% & 93.17\% & 76.06\% \\
 & (0.63\%) & (0.61\%) & (0.59\%) & (0.58\%) & (0.58\%) & (0.60\%) & (1.00\%) \\[2pt]
1,500 & 93.33\% & 93.61\% & 93.72\% & 93.72\% & 93.94\% & 94.00\% & 91.13\% \\
 & (0.58\%) & (0.58\%) & (0.57\%) & (0.57\%) & (0.57\%) & (0.57\%) & (0.75\%) \\[2pt]
3,000 & 94.09\% & 94.31\% & 94.28\% & 94.27\% & 94.26\% & 94.28\% & 93.06\% \\
 & (0.25\%) & (0.25\%) & (0.25\%) & (0.25\%) & (0.25\%) & (0.25\%) & (0.31\%) \\[2pt]
12,000 & --- & --- & --- & --- & --- & --- & 94.26\% \\
 &  &  &  &  &  &  & (0.27\%) \\[2pt]
\bottomrule
\end{tabular*}
\par\smallskip{\footnotesize Dashes indicate settings not reported.\par}
\end{table}

\begin{table}[H]
\centering
\caption{Average lengths of nominal $95\%$ pointwise confidence intervals. Monte Carlo standard errors are in parentheses.}
\label{tab:sim-pointwise-length}
\footnotesize
\setlength{\tabcolsep}{2pt}
\renewcommand{\arraystretch}{0.85}
\begin{tabular*}{\linewidth}{@{\extracolsep{\fill}}rccccccc@{}}
\toprule
\(n\) & B & C, \(\rho=0\) & C, \(\rho=0.25\) & C, \(\rho=0.5\) & C, \(\rho=0.75\) & C, \(\rho=1\) & Friedman \\
\midrule
100 & 0.11724 & 0.12561 & 0.12267 & 0.12119 & 0.11983 & 0.11901 & 0.05638 \\
 & (0.00086) & (0.00102) & (0.00095) & (0.00093) & (0.00091) & (0.00091) & (0.00058) \\[2pt]
200 & 0.09858 & 0.10061 & 0.09943 & 0.09868 & 0.09835 & 0.09823 & 0.06646 \\
 & (0.00057) & (0.00064) & (0.00057) & (0.00052) & (0.00050) & (0.00050) & (0.00051) \\[2pt]
500 & 0.07749 & 0.07745 & 0.07741 & 0.07738 & 0.07737 & 0.07736 & 0.07292 \\
 & (0.00028) & (0.00028) & (0.00028) & (0.00028) & (0.00028) & (0.00028) & (0.00049) \\[2pt]
1,500 & 0.05894 & 0.05865 & 0.05865 & 0.05865 & 0.05864 & 0.05864 & 0.06998 \\
 & (0.00016) & (0.00017) & (0.00017) & (0.00017) & (0.00017) & (0.00017) & (0.00033) \\[2pt]
3,000 & 0.04876 & 0.04882 & 0.04882 & 0.04882 & 0.04882 & 0.04882 & 0.06522 \\
 & (0.00005) & (0.00005) & (0.00005) & (0.00005) & (0.00005) & (0.00005) & (0.00011) \\[2pt]
12,000 & --- & --- & --- & --- & --- & --- & 0.05167 \\
 &  &  &  &  &  &  & (0.00006) \\[2pt]
\bottomrule
\end{tabular*}
\par\smallskip{\footnotesize Dashes indicate settings not reported.\par}
\end{table}

As the sample size increases, average pointwise coverage approaches the nominal \(95\%\) level, with shorter intervals at the larger sample sizes (Tables~\ref{tab:sim-pointwise-coverage} and~\ref{tab:sim-pointwise-length}). These findings provide empirical support for the normal approximation in the larger samples considered.

To examine the effect of heteroskedasticity, we retain the regression function and parametric model of Configuration B and generate
\[
Y=\zeta_{\mathrm B}(\v X)+0.1\sqrt{0.2+1.6X_1}\,\varepsilon,
\qquad \varepsilon\sim N(0,1),\quad \varepsilon\perp\v X,
\]
where $X_1$ is the first component of $\v X$. The conditional noise variance ranges from $0.002$ to $0.018$, with the same average variance $0.01$ as in the original setting. We consider $n\in\{500,1{,}500,3{,}000\}$ and use $1{,}000$ replications for each sample size and noise setting, pairing the covariates, standard normal draws and cross validation folds between the two settings. The kernel and regularization choices follow the preceding experiment. We evaluate the intervals at the nine fixed points $\v x_0=(x_1,x_2)^\top\in\{1/8,1/2,7/8\}^2$, where $x_1$ and $x_2$ denote the first and second coordinates. Table~\ref{tab:sim-heteroskedastic-b} reports results by $x_1$, averaging first over the three $x_2$ values within each replication and then over replications. These values of $x_1$ correspond to conditional noise variances $0.004$, $0.010$ and $0.016$ in the heteroskedastic setting.

\begin{table}[H]
\centering
\caption{Pointwise inference in Configuration B with constant and varying noise variance. Monte Carlo standard errors are in parentheses.}
\label{tab:sim-heteroskedastic-b}
\small
\begin{tabular}{llccc}
\toprule
Noise & $n$ & $x_1=1/8$ & $x_1=1/2$ & $x_1=7/8$ \\
\midrule
\multicolumn{5}{l}{Average coverage of nominal $95\%$ intervals} \\
Constant variance & 500 & 92.43\% (0.49\%) & 92.37\% (0.48\%) & 92.00\% (0.50\%) \\
 & 1,500 & 93.13\% (0.46\%) & 93.80\% (0.45\%) & 93.67\% (0.45\%) \\
 & 3,000 & 94.83\% (0.41\%) & 94.50\% (0.42\%) & 94.77\% (0.40\%) \\
Varying variance & 500 & 92.07\% (0.51\%) & 92.33\% (0.48\%) & 91.83\% (0.50\%) \\
 & 1,500 & 92.93\% (0.47\%) & 93.73\% (0.45\%) & 93.63\% (0.45\%) \\
 & 3,000 & 94.93\% (0.41\%) & 94.47\% (0.41\%) & 94.77\% (0.40\%) \\
\midrule
\multicolumn{5}{l}{Average interval length} \\
Constant variance & 500 & 0.07816 (0.00024) & 0.07610 (0.00022) & 0.07822 (0.00024) \\
 & 1,500 & 0.05932 (0.00013) & 0.05777 (0.00012) & 0.05964 (0.00013) \\
 & 3,000 & 0.04917 (0.00008) & 0.04789 (0.00008) & 0.04917 (0.00009) \\
Varying variance & 500 & 0.05034 (0.00016) & 0.07619 (0.00023) & 0.09863 (0.00032) \\
 & 1,500 & 0.03771 (0.00008) & 0.05777 (0.00012) & 0.07535 (0.00017) \\
 & 3,000 & 0.03108 (0.00005) & 0.04789 (0.00008) & 0.06220 (0.00011) \\
\bottomrule
\end{tabular}
\end{table}

In the heteroskedastic setting, coverage increases from $91.83\%$--$92.33\%$ at $n=500$ to $94.47\%$--$94.93\%$ at $n=3{,}000$ across the three groups. Average interval lengths decrease with sample size in all three groups. The empirical coverage pattern is consistent with the normal approximation for pointwise inference under heteroskedasticity. Results for each of the nine evaluation points are reported in Appendix~\ref{app:sim-heteroskedastic}.

\subsection{EUVL high temperature extrapolation}

We first consider a multilayer mirror application arising in extreme ultraviolet lithography (EUVL). The response of interest is the reflectance peak near \(13.5\) nm under annealing temperature \(T\) and annealing time \(t\), and extrapolation into the higher temperature regime is practically important because additional measurements there are costly and may degrade the specimens. Because the raw data are not publicly released, we report only the overall response pattern and the resulting predictive comparisons.

The input region is \([250,500]\times[0.5,3.0]\), and the analysis uses \(n=100\) observations. We use a temperature block extrapolation split, with \((T\le 400)\) for training and \((T>400)\) for testing. The first stage uses an idealized mechanistic computer simulator motivated by interlayer diffusion and thermal degradation,
\[
y^{S}((T,t),\theta)=R_{0}\exp\!\left\{-c\sqrt{t}\exp\!\left(\frac{T-350}{120}-\theta_{1}-\theta_{2}\frac{T-350}{150}\right)\right\},
\]
where \(\v \theta=(\theta_{1},\theta_{2})^{\top}\in[0.4,1.2]\times[0.3,0.9]\), \(R_{0}\) is a fixed initial reflectance constant, and \(c>0\) is a fixed constant controlling the baseline degradation rate. The calibration parameters \(\theta_{1}\) and \(\theta_{2}\) correspond to the effective BN barrier layer diffusion resistance and the thermal sensitivity of diffusion, respectively. This application also includes direct Gaussian process regression (GPR) as a kriging baseline. We use \(\mathrm{RMSE}_{\mathrm{te}}\) as the primary point prediction criterion and \(\mathrm{MAE}_{\mathrm{te}}\) as a secondary diagnostic.

Table~\ref{tab:euvl-main} shows that Two-stage attains the smallest \(\mathrm{RMSE}_{\mathrm{te}}\) and \(\mathrm{MAE}_{\mathrm{te}}\). P-spline is the closest competitor, and Partially-linear-KRR improves on direct KRR but remains less accurate than the two leading fits. The corresponding squared-loss calibration estimates are \(\hat\theta_1=0.40\) and \(\hat\theta_2=0.7767\).

\begin{table}[H]
\centering
\caption{Predictive performance on the EUVL high temperature test block.}
\label{tab:euvl-main}
\small
\begin{tabular}{lcc}
\toprule
Method & \(\mathrm{RMSE}_{\mathrm{te}}\) & \(\mathrm{MAE}_{\mathrm{te}}\) \\
\midrule
Parametric & 0.0276 & 0.0255 \\
KRR        & 0.0149 & 0.0102 \\
Partially-linear-KRR & 0.0107 & 0.0081 \\
P-spline   & 0.0078 & 0.0054 \\
GBM        & 0.0289 & 0.0236 \\
GPR        & 0.0110 & 0.0078 \\
Two-stage  & 0.0062 & 0.0050 \\
\bottomrule
\end{tabular}
\end{table}

\begin{figure}[H]
\centering
\begin{minipage}{0.48\textwidth}
\centering
\includegraphics[width=\textwidth]{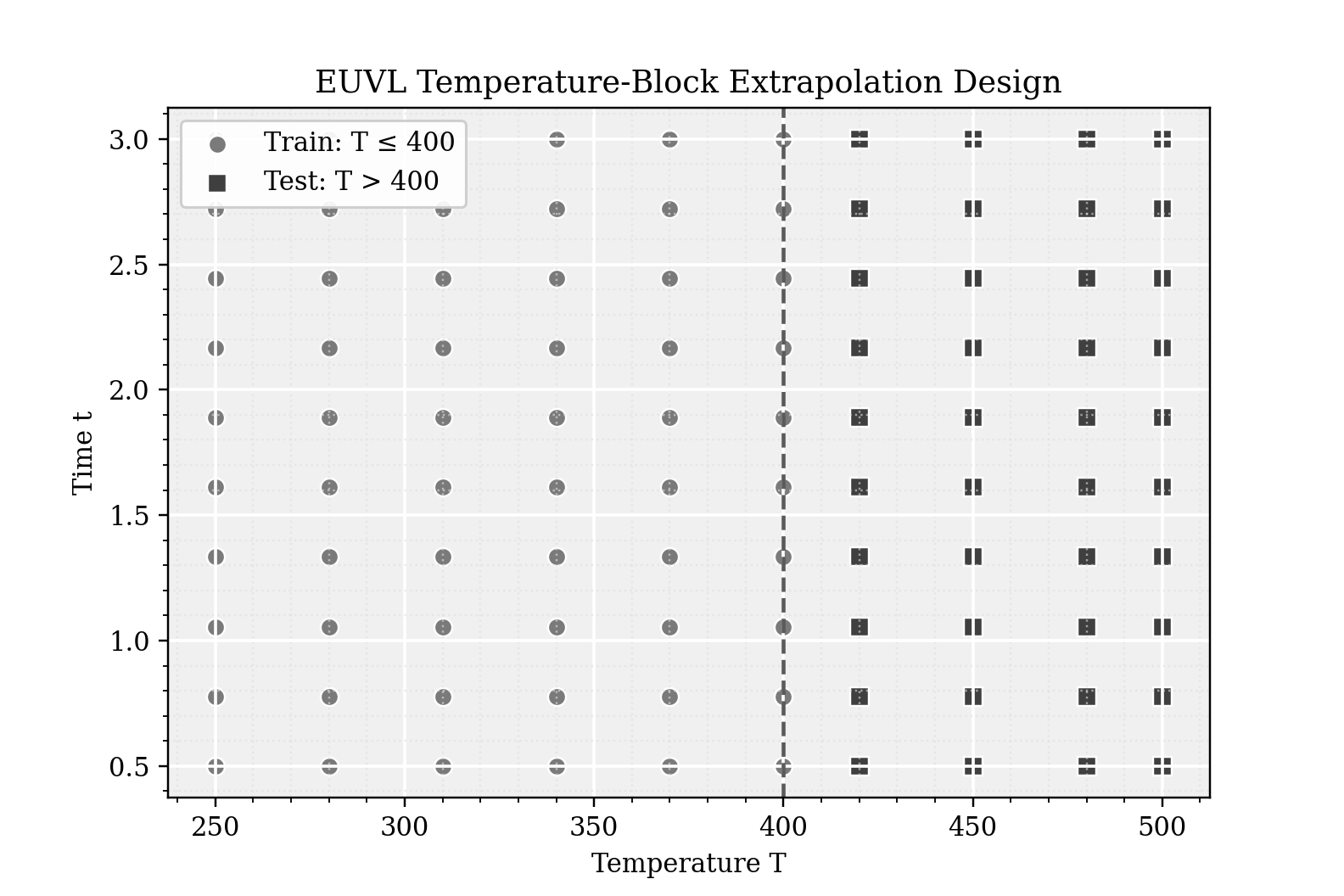}
\par\vspace{0.2em}{\small\textbf{(a)}}
\end{minipage}\hfill
\begin{minipage}{0.48\textwidth}
\centering
\includegraphics[width=\textwidth]{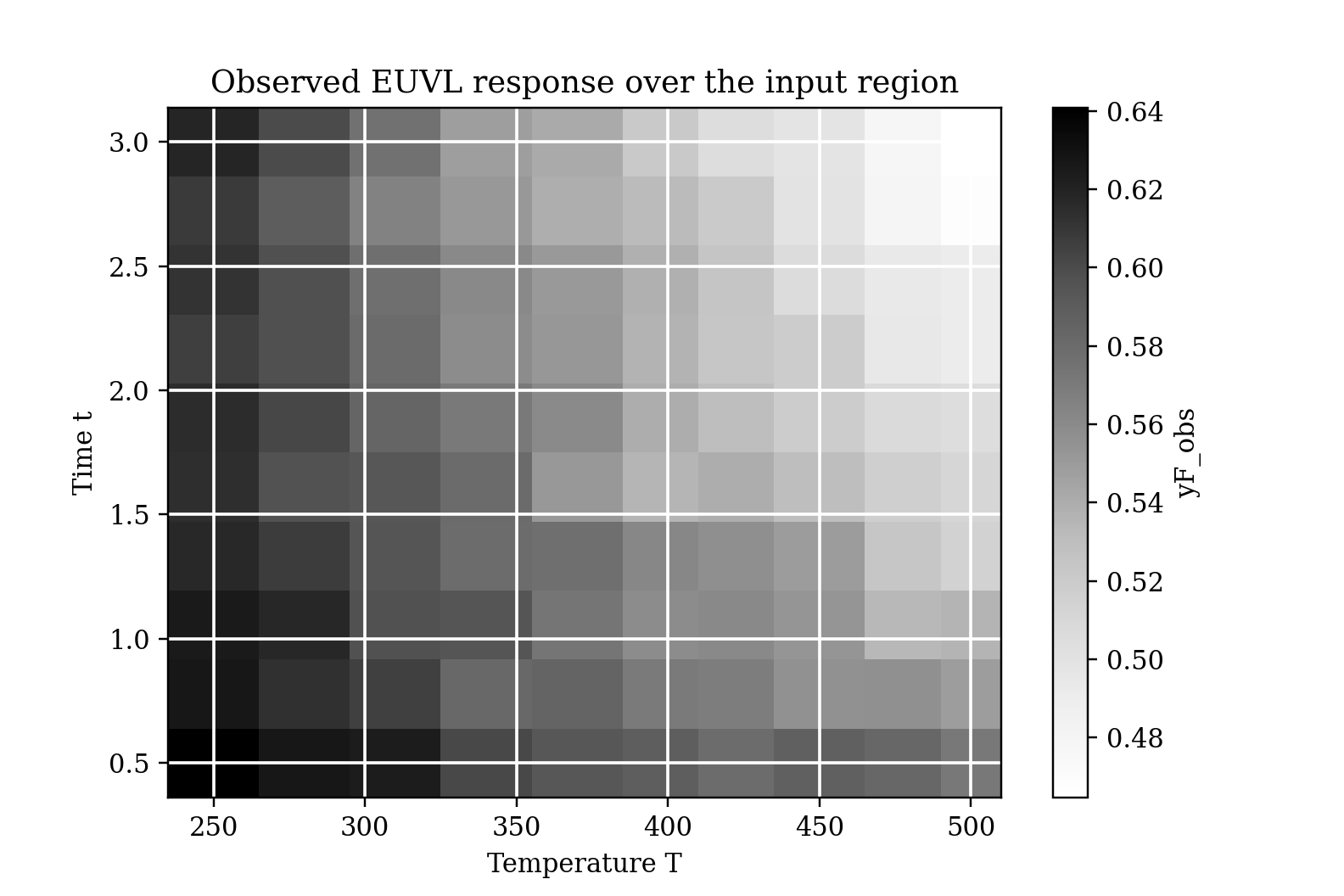}
\par\vspace{0.2em}{\small\textbf{(b)}}
\end{minipage}
\caption{EUVL train/test split by temperature in panel (a) and observed responses in panel (b).}
\label{fig:euvl-design-observed}
\end{figure}

Panels (a) and (b) of Figure~\ref{fig:euvl-design-observed} place this application in a genuine high temperature extrapolation regime: the test sample lies entirely in the previously unseen region \(T>400\), and this region is associated with a lower response level over much of the design space.

\begin{figure}[H]
\centering
\includegraphics[width=\textwidth]{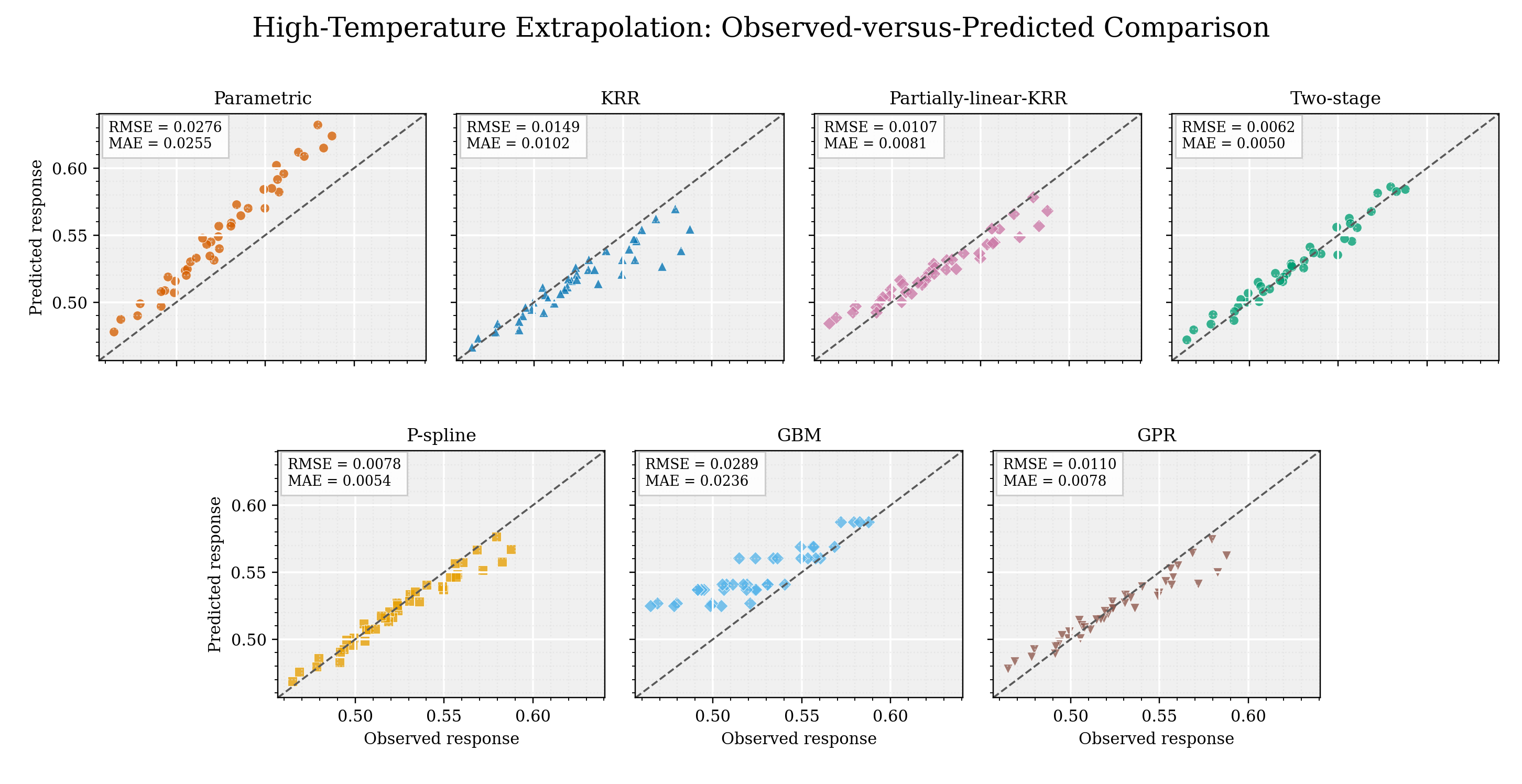}
\caption{Observed versus predicted comparisons on the high temperature test block.}
\label{fig:euvl-pred-main}
\end{figure}

The prediction panels in Figure~\ref{fig:euvl-pred-main} identify Two-stage and P-spline as the two most accurate fits on the high temperature block, with the smallest distortion on the response scale.

\begin{figure}[H]
\centering
\includegraphics[width=0.72\textwidth]{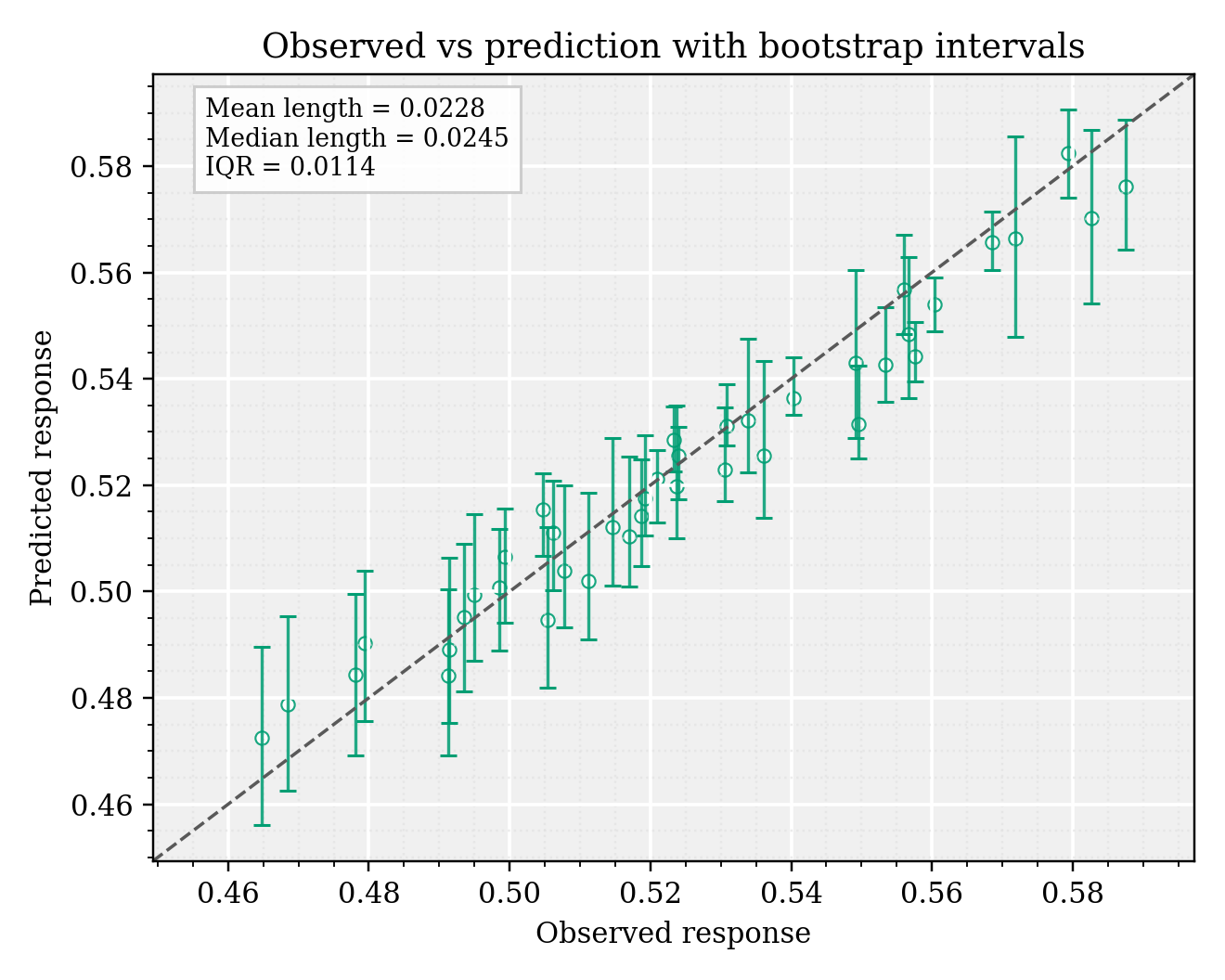}
\caption{Predicted mean responses with pointwise bootstrap intervals versus observed responses for Two-stage on the EUVL high temperature test block.}
\label{fig:euvl-pred-uq}
\end{figure}

For the final Two-stage predictor, we use 200 residual bootstrap resamples with the design held fixed.
Figure~\ref{fig:euvl-pred-uq} and Table~\ref{tab:euvl-bootstrap} describe its pointwise and global bootstrap variability over the high temperature test block.

\begin{table}[H]
\centering
\caption{Descriptive bootstrap uncertainty summaries for EUVL.}
\label{tab:euvl-bootstrap}
\small
\begin{tabular}{lc}
\toprule
Metric & Estimate \\
\midrule
Average pointwise standard deviation & 0.0060 \\
Average pointwise interval length & 0.0228 \\
\(L_2\) radius \(q_{0.95}\) & 0.0110 \\
Sup radius \(q_{0.95}\) & 0.0202 \\
\bottomrule
\end{tabular}
\end{table}

\subsection{Concrete compressive strength benchmark}

For the second application, we consider the concrete compressive strength data of \citet{yeh1998modeling}. The response is compressive strength in MPa, and the input variables are cement, slag, fly ash, water, superplasticizer, coarse aggregate, fine aggregate, and age. The benchmark uses all \(n=1030\) observations under a random \(70/30\) train/test split, with the eight inputs standardized within the training sample. For the parametric models, we follow \citet[Table~3]{wan2021concrete}: LR8 is the linear regression on the eight original predictors, while Poly3 is the cubic polynomial expansion on the same inputs. They found that test \(R^2\) increased from degree \(1\) to degree \(3\) and fell sharply at degree \(4\). The corresponding Two-stage fits apply the RKHS correction to the residuals from LR8 and Poly3.

Table~\ref{tab:concrete-main} reports the train/test \(R^2\) and MSE values. GBM gives the smallest test MSE among the reported competitors. Among the methods based on explicit parametric models, Two-stage-Poly3 and Two-stage-LR8 deliver the strongest test results, and both improve on the corresponding parametric models. Partially-linear-KRR remains close to direct KRR.

\begin{table}[H]
\centering
\caption{Train/test \(R^2\) and MSE for the concrete compressive strength benchmark.}
\label{tab:concrete-main}
\scriptsize
\setlength{\tabcolsep}{4pt}
\begin{tabular}{lcccc}
\toprule
\multirow{2}{*}{Method} & \multicolumn{2}{c}{\(R^2\)} & \multicolumn{2}{c}{MSE (\(\mathrm{MPa}^2\))} \\
\cmidrule(lr){2-3}\cmidrule(lr){4-5}
& Training & Test & Training & Test \\
\midrule
Parametric-LR8 & 0.6310 & 0.5692 & 105.19 & 113.31 \\
Parametric-Poly3 & 0.9381 & 0.8290 & 17.65 & 44.97 \\
Two-stage-LR8 & 0.9286 & 0.8367 & 20.36 & 42.94 \\
Two-stage-Poly3 & 0.9508 & 0.8412 & 14.04 & 41.78 \\
KRR & 0.9289 & 0.8323 & 20.27 & 44.11 \\
Partially-linear-KRR & 0.9300 & 0.8332 & 19.95 & 43.87 \\
P-spline & 0.8686 & 0.7679 & 37.45 & 61.05 \\
GBM & 0.9178 & 0.8451 & 23.43 & 40.74 \\
\bottomrule
\end{tabular}
\end{table}

For the test sample, let \(AE_i=|\hat y_i-y_i|\) denote the absolute error, and let
\[
\hat F_{AE}(a)=n_{\mathrm{te}}^{-1}\sum_{i=1}^{n_{\mathrm{te}}}1\{AE_i\le a\}
\]
be its empirical cumulative distribution function. For the prediction ratio panels we use the ratio \(r_i=\hat y_i/y_i\) and report
\[
\mathrm{MAPE}=100\times n_{\mathrm{te}}^{-1}\sum_{i=1}^{n_{\mathrm{te}}}\frac{|\hat y_i-y_i|}{|y_i|}.
\]

\begin{figure}[H]
\centering
\includegraphics[width=0.86\textwidth]{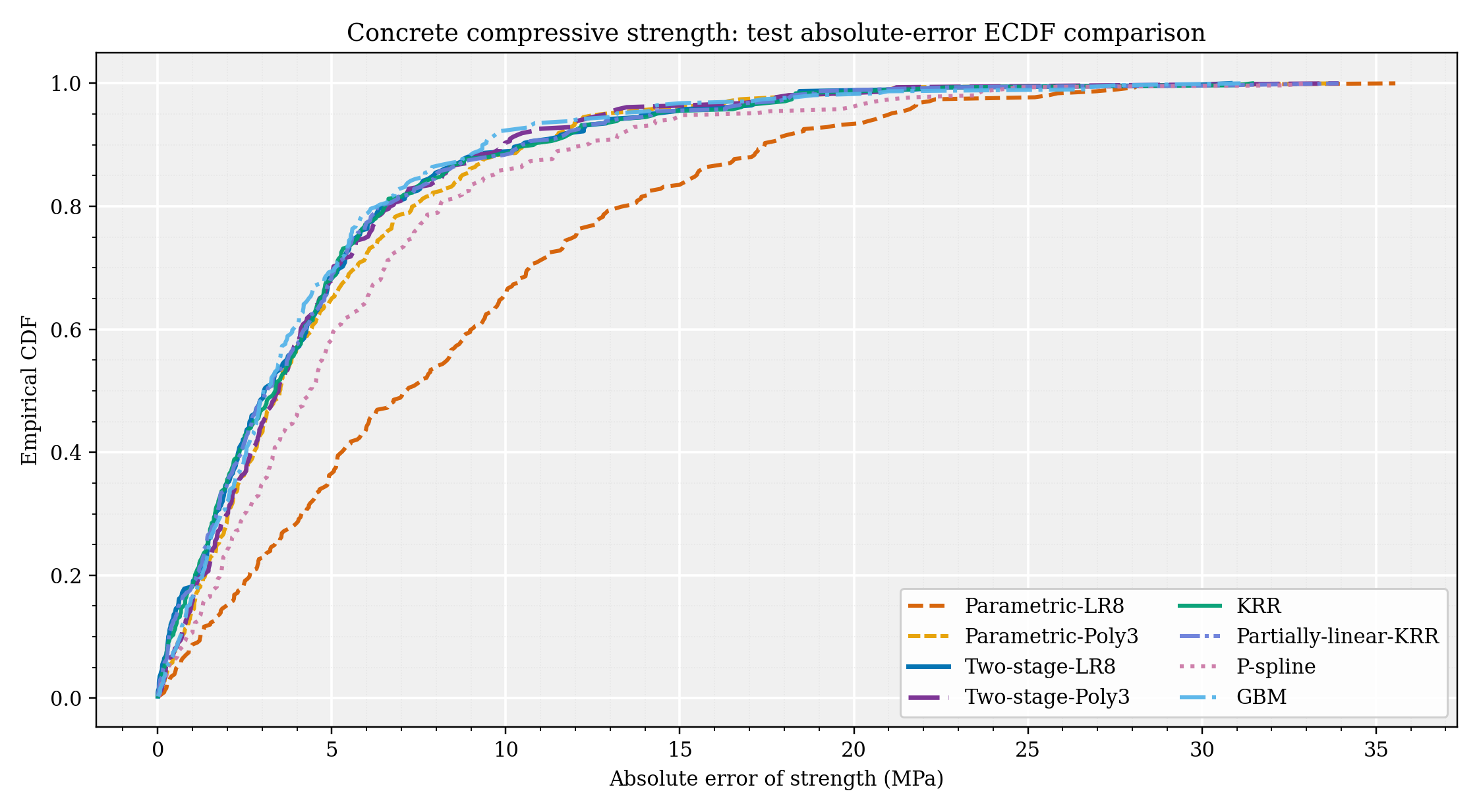}
\caption{Test absolute error ECDF for the concrete compressive strength benchmark.}
\label{fig:concrete-ecdf}
\end{figure}

The ECDF curves in Figure~\ref{fig:concrete-ecdf} show that GBM and the two-stage fits are among the most favorable methods in the distribution of test absolute errors. The two-stage corrections shift both LR8 and Poly3 toward smaller test errors over most of the displayed range.

\begin{figure}[H]
\centering
\includegraphics[width=\textwidth]{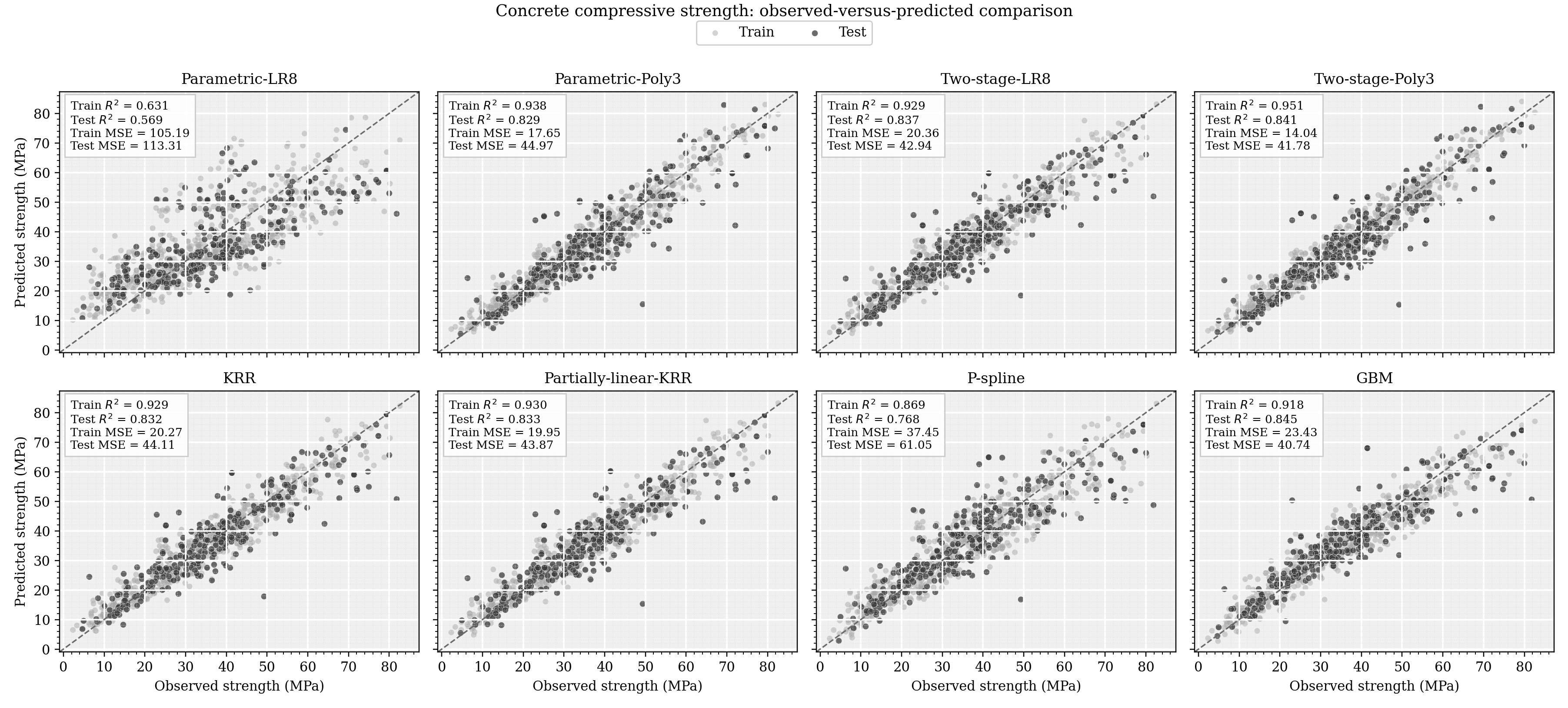}
\caption{Observed versus predicted comparisons by method for the concrete compressive strength benchmark.}
\label{fig:concrete-parity}
\end{figure}

Figure~\ref{fig:concrete-parity} compares the predicted and observed responses on the test sample across methods. Among the methods based on explicit parametric models, Two-stage-Poly3 and Two-stage-LR8 provide the closest agreement.

\begin{figure}[H]
\centering
\includegraphics[width=\textwidth]{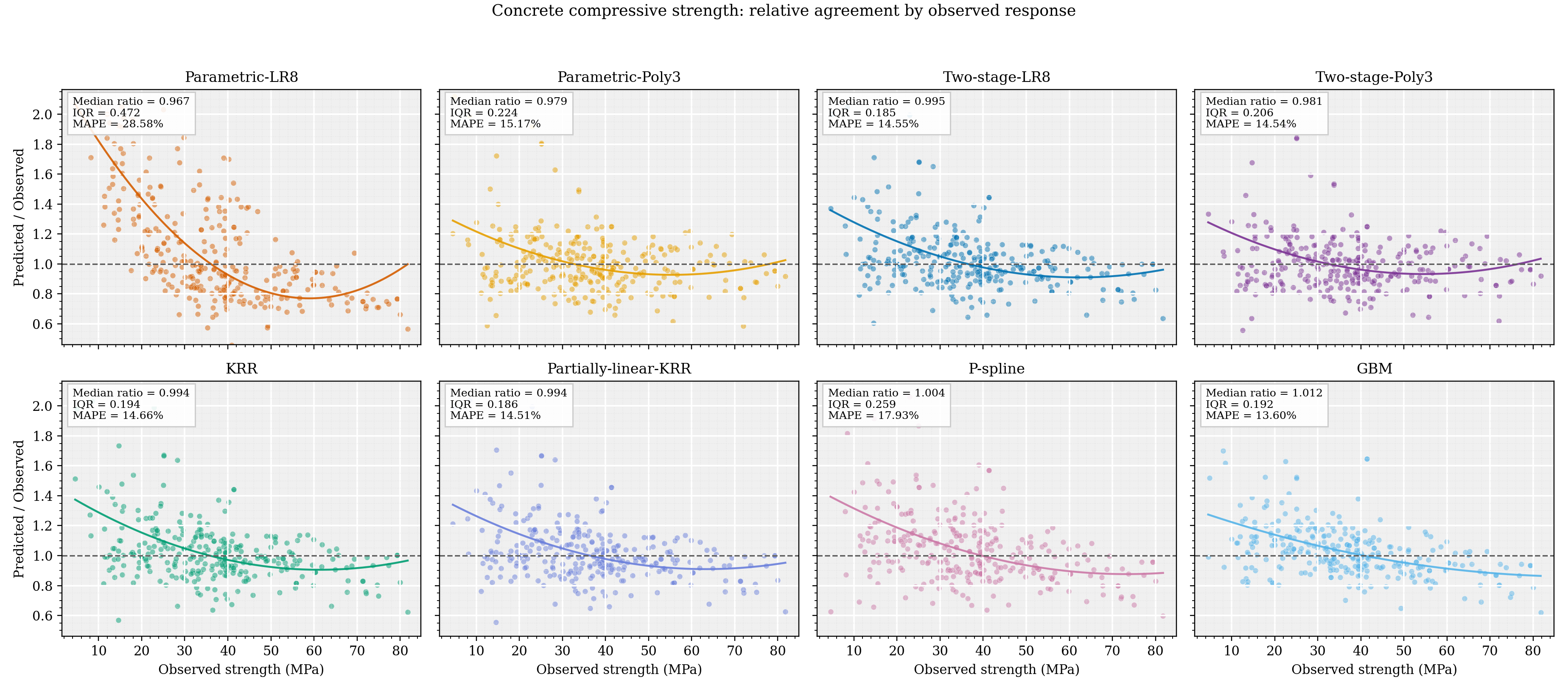}
\caption{Prediction ratios against observed response for the concrete compressive strength benchmark.}
\label{fig:concrete-ratio}
\end{figure}

The panels in Figure~\ref{fig:concrete-ratio} display prediction ratios \(r_i=\hat y_i/y_i\) against the observed responses. On this test split, the two-stage fits show less pronounced dependence of the ratios on the responses than the corresponding parametric models, especially LR8. These ratios describe relative prediction errors on the test sample.

\begin{figure}[H]
\centering
\includegraphics[width=0.92\textwidth]{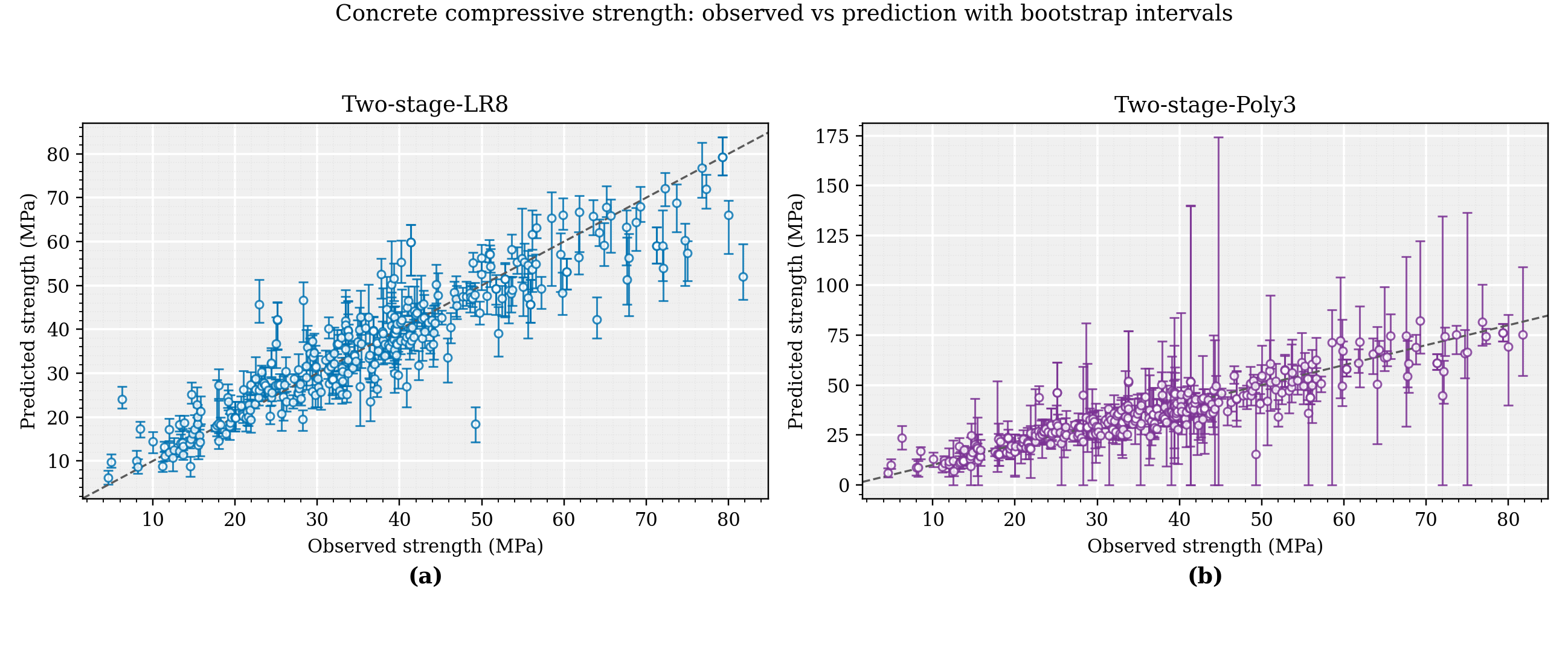}
\caption{Predicted mean responses with pointwise bootstrap intervals versus observed responses for (a) Two-stage-LR8 and (b) Two-stage-Poly3.}
\label{fig:concrete-bootstrap}
\end{figure}

For each two-stage method, the intervals in Figure~\ref{fig:concrete-bootstrap} are based on 200 resamples of the training pairs.
Panels (a) and (b) of Figure~\ref{fig:concrete-bootstrap} suggest an empirical tradeoff within the two-stage class between test-sample point prediction and variability under bootstrap refitting. Although Two-stage-Poly3 is slightly more accurate on the test sample, Two-stage-LR8 yields narrower and more homogeneous bootstrap intervals across observations. This contrast is consistent with a modest gain in point prediction from the cubic polynomial component and greater variability under bootstrap refitting. The bootstrap summaries support this interpretation: the average pointwise standard deviation is 1.83~MPa for Two-stage-LR8 and 5.02~MPa for Two-stage-Poly3, while the average interval lengths are 6.93 and 19.00~MPa, respectively.

\FloatBarrier

\section{Discussion}\label{sec:discussion}
This paper develops a framework for correcting systematic prediction error in misspecified parametric regression models and quantifying uncertainty in the conditional mean. The correction takes the form of a single regularized residual update, closely related to least squares boosting \citep{friedman2001greedy}. By accounting for first-stage estimation when both stages use the same sample, our analysis provides prediction error bounds for the final predictor and, under further regularity conditions in the Sobolev setting, pointwise inference for the conditional mean.

By penalizing only the residual correction, the two-stage predictor can incur less regularization bias than direct KRR. We establish conditions under which this reduction translates into lower prediction error with probability tending to one. In the simulations, the two-stage predictor had a smaller mean \(L_2(P_X)\) error than direct KRR in all four prediction experiments. These findings motivate a theoretical analysis of prediction error when each method is tuned by cross validation.

Further work concerns the validity of the fully refitted bootstrap and pointwise inference with data-driven regularization. A robust extension could draw on adaptive Huber regression \citep{sun2020adaptive} to accommodate heavy-tailed errors while retaining the conditional mean as the target. Other extensions include quantile and logistic regression, and residual correction of shallow neural networks \citep{qiu2020quantifying}. In material strength assessment, quantile and logistic regression could estimate a lower conditional quantile or the probability of falling below a prescribed strength threshold, respectively.

In applications such as optical reflectance modelling, calibration may aim to estimate physically meaningful parameters as well as improve prediction. Physically justified discrepancy constraints offer a route to identifying such parameters \citep{li2026discrepancy}. A further direction is to extend our analysis of prediction error and pointwise inference to calibration under such constraints, accounting for the joint estimation of parameters and model discrepancy.

\section*{Acknowledgments}
This work is partially supported by the National Natural Science Foundation of China (grant number 12571276).

\bibliographystyle{apalike}
\bibliography{reference}

@book{vandervaart1998asymptotic,
  title={Asymptotic statistics},
  author={van der Vaart, Aad W.},
  year={1998},
  publisher={Cambridge University Press},
  address={Cambridge}
}

@article{wu1981asymptotic,
  title={Asymptotic theory of nonlinear least squares estimation},
  author={Wu, Chien-Fu},
  journal={The Annals of Statistics},
  volume={9},
  number={3},
  pages={501--513},
  year={1981},
  publisher={Institute of Mathematical Statistics}
}

@article{jennrich1969asymptotic,
  title={Asymptotic properties of non-linear least squares estimators},
  author={Jennrich, Robert I.},
  journal={The Annals of Mathematical Statistics},
  volume={40},
  number={2},
  pages={633--643},
  year={1969},
  publisher={Institute of Mathematical Statistics}
}

@article{malinvaud1970consistency,
  title={The consistency of nonlinear regressions},
  author={Malinvaud, Edmond},
  journal={The Annals of Mathematical Statistics},
  volume={41},
  number={3},
  pages={956--969},
  year={1970},
  publisher={Institute of Mathematical Statistics}
}

@article{stone1982optimal,
  title={Optimal global rates of convergence for nonparametric regression},
  author={Stone, Charles J.},
  journal={The Annals of Statistics},
  volume={10},
  number={4},
  pages={1040--1053},
  year={1982},
  publisher={Institute of Mathematical Statistics}
}

@article{tuo2015efficient,
  title={Efficient calibration for imperfect computer models},
  author={Tuo, Rui and Wu, C. F. Jeff},
  journal={The Annals of Statistics},
  volume={43},
  number={6},
  pages={2331--2352},
  year={2015},
  publisher={Institute of Mathematical Statistics}
}

@book{wasserman2006all,
  title={All of nonparametric statistics},
  author={Wasserman, Larry},
  year={2006},
  publisher={Springer},
  address={New York}
}

@incollection{newey1994large,
  editor={Engle, Robert F. and McFadden, Daniel L.},
  address={Amsterdam},
  title={Large sample estimation and hypothesis testing},
  author={Newey, Whitney K. and McFadden, Daniel},
  booktitle={Handbook of econometrics},
  volume={4},
  pages={2111--2245},
  year={1994},
  publisher={Elsevier}
}

@inproceedings{zhang2023optimality,
  editor={Krause, Andreas and Brunskill, Emma and Cho, Kyunghyun and Engelhardt, Barbara and Sabato, Sivan and Scarlett, Jonathan},
  title={On the optimality of misspecified kernel ridge regression},
  author={Zhang, Haobo and Li, Yicheng and Lu, Weihao and Lin, Qian},
  booktitle={Proceedings of the 40th International Conference on Machine Learning},
  pages={41331--41353},
  year={2023},
  volume={202},
  series={Proceedings of Machine Learning Research},
  publisher={PMLR}
}

@article{fischer2020sobolev,
  eid={205},
  title={Sobolev norm learning rates for regularized least-squares algorithms},
  author={Fischer, Simon and Steinwart, Ingo},
  journal={Journal of Machine Learning Research},
  volume={21},
  number={205},
  pages={1--38},
  year={2020}
}

@article{steinwart2012mercers,
  title={Mercer's theorem on general domains: On the interaction between measures, kernels, and {RKHSs}},
  author={Steinwart, Ingo and Scovel, Clint},
  journal={Constructive Approximation},
  volume={35},
  number={3},
  pages={363--417},
  year={2012},
  publisher={Springer}
}

@article{tuo2024asymptotic,
  title={Asymptotic theory for linear functionals of kernel ridge regression},
  author={Tuo, Rui and Zou, Lu},
  journal={arXiv preprint arXiv:2403.04248},
  year={2024},
  note={Version 3, revised 22 August 2025},
  url={https://arxiv.org/abs/2403.04248v3}
}

@article{caponnetto2007optimal,
  title={Optimal rates for the regularized least-squares algorithm},
  author={Caponnetto, Andrea and De Vito, Ernesto},
  journal={Foundations of Computational Mathematics},
  volume={7},
  number={3},
  pages={331--368},
  year={2007},
  publisher={Springer}
}

@article{devito2004regularized,
  title={Some Properties of Regularized Kernel Methods},
  author={De Vito, Ernesto and Rosasco, Lorenzo and Caponnetto, Andrea and Piana, Michele and Verri, Alessandro},
  journal={Journal of Machine Learning Research},
  volume={5},
  pages={1363--1390},
  year={2004}
}

@inproceedings{scholkopf2001generalized,
  editor={Helmbold, David and Williamson, Bob},
  series={Lecture Notes in Computer Science},
  volume={2111},
  address={Berlin, Heidelberg},
  title={A generalized representer theorem},
  author={Sch{\"o}lkopf, Bernhard and Herbrich, Ralf and Smola, Alex J.},
  booktitle={Computational learning theory},
  pages={416--426},
  year={2001},
  publisher={Springer}
}

@article{wong2017frequentist,
  title={A frequentist approach to computer model calibration},
  author={Wong, Raymond K. W. and Storlie, Curtis B. and Lee, Thomas C. M.},
  journal={Journal of the Royal Statistical Society: Series B (Statistical Methodology)},
  volume={79},
  number={2},
  pages={635--648},
  year={2017},
  publisher={Wiley}
}

@article{plumlee2017bayesian,
  title={Bayesian Calibration of Inexact Computer Models},
  author={Plumlee, Matthew},
  journal={Journal of the American Statistical Association},
  volume={112},
  number={519},
  pages={1274--1285},
  year={2017},
  publisher={Taylor \& Francis},
  doi={10.1080/01621459.2016.1211016}
}

@article{plumlee2019confidence,
  title={Computer Model Calibration with Confidence and Consistency},
  author={Plumlee, Matthew},
  journal={Journal of the Royal Statistical Society: Series B (Statistical Methodology)},
  volume={81},
  number={3},
  pages={519--545},
  year={2019},
  publisher={Wiley},
  doi={10.1111/rssb.12314}
}

@article{sung2024review,
  title={A review on computer model calibration},
  author={Sung, Chih-Li and Tuo, Rui},
  journal={WIREs Computational Statistics},
  volume={16},
  number={1},
  pages={e1645},
  year={2024},
  publisher={Wiley},
  doi={10.1002/wics.1645}
}

@misc{wong2016supplemental,
	title={{Supplemental Document for ``A Frequentist Approach to Computer Model Calibration''}},
	author={Wong, Raymond K. W. and Storlie, Curtis B. and Lee, Thomas C. M.},
	year={2016}
}

@article{efron1979bootstrap,
  title={Bootstrap methods: Another look at the jackknife},
  author={Efron, Bradley},
  journal={The Annals of Statistics},
  volume={7},
  number={1},
  pages={1--26},
  year={1979},
  publisher={Institute of Mathematical Statistics}
}

@article{freedman1981bootstrapping,
  title={Bootstrapping regression models},
  author={Freedman, David A.},
  journal={The Annals of Statistics},
  volume={9},
  number={6},
  pages={1218--1228},
  year={1981},
  publisher={Institute of Mathematical Statistics}
}

@article{wu1986jackknife,
  title={Jackknife, bootstrap and other resampling methods in regression analysis},
  author={Wu, C. F. Jeff},
  journal={The Annals of Statistics},
  volume={14},
  number={4},
  pages={1261--1295},
  year={1986},
  publisher={Institute of Mathematical Statistics}
}

@article{hardle1988bootstrapping,
  title={Bootstrapping in nonparametric regression: Local adaptive smoothing and confidence bands},
  author={H{\"a}rdle, Wolfgang and Bowman, Adrian W.},
  journal={Journal of the American Statistical Association},
  volume={83},
  number={401},
  pages={102--110},
  year={1988},
  publisher={Taylor \& Francis}
}

@article{hall2013simple,
  title={A simple bootstrap method for constructing nonparametric confidence bands for functions},
  author={Hall, Peter and Horowitz, Joel},
  journal={The Annals of Statistics},
  volume={41},
  number={4},
  pages={1892--1921},
  year={2013},
  publisher={Institute of Mathematical Statistics},
  doi={10.1214/13-AOS1137}
}

@article{kennedy2001bayesian,
  title={Bayesian calibration of computer models},
  author={Kennedy, Marc C. and O'Hagan, Anthony},
  journal={Journal of the Royal Statistical Society: Series B (Statistical Methodology)},
  volume={63},
  number={3},
  pages={425--464},
  year={2001},
  publisher={Royal Statistical Society}
}

@article{box1964analysis,
  title={An analysis of transformations},
  author={Box, George E. P. and Cox, David R.},
  journal={Journal of the Royal Statistical Society: Series B (Methodological)},
  volume={26},
  number={2},
  pages={211--252},
  year={1964},
  publisher={Royal Statistical Society}
}

@article{basu2005estimating,
  title={Estimating marginal and incremental effects on health outcomes using flexible link and variance function models},
  author={Basu, Anirban and Rathouz, Paul J.},
  journal={Biostatistics},
  volume={6},
  number={1},
  pages={93--109},
  year={2005},
  publisher={Oxford University Press}
}

@book{mccullagh1989generalized,
  title={Generalized linear models},
  author={McCullagh, Peter and Nelder, John A.},
  edition={Second},
  year={1989},
  publisher={Chapman and Hall},
  address={London}
}

@book{wendland2004scattered,
  series={Cambridge Monographs on Applied and Computational Mathematics},
  address={Cambridge},
	title={Scattered data approximation},
	author={Wendland, Holger},
	volume={17},
	year={2004},
	publisher={Cambridge University Press}
}

@article{friedman1991mars,
  title={Multivariate adaptive regression splines},
  author={Friedman, Jerome H.},
  journal={The Annals of Statistics},
  volume={19},
  number={1},
  pages={1--67},
  year={1991},
  publisher={Institute of Mathematical Statistics}
}

@article{eilers1996flexible,
  title={Flexible smoothing with {B}-splines and penalties},
  author={Eilers, Paul H. C. and Marx, Brian D.},
  journal={Statistical Science},
  volume={11},
  number={2},
  pages={89--121},
  year={1996},
  publisher={Institute of Mathematical Statistics}
}

@article{friedman2001greedy,
  title={Greedy function approximation: A gradient boosting machine},
  author={Friedman, Jerome H.},
  journal={The Annals of Statistics},
  volume={29},
  number={5},
  pages={1189--1232},
  year={2001},
  publisher={Institute of Mathematical Statistics}
}

@article{yeh1998modeling,
  title={Modeling of strength of high-performance concrete using artificial neural networks},
  author={Yeh, I-Cheng},
  journal={Cement and Concrete Research},
  volume={28},
  number={12},
  pages={1797--1808},
  year={1998},
  publisher={Elsevier}
}

@article{wan2021concrete,
  title={On the Use of Machine Learning Models for Prediction of Compressive Strength of Concrete: Influence of Dimensionality Reduction on the Model Performance},
  author={Wan, Zhi and Xu, Yading and Šavija, Branko},
  journal={Materials},
  volume={14},
  number={4},
  pages={713},
  year={2021},
  doi={10.3390/ma14040713}
}

@article{white1982maximum,
  title={Maximum likelihood estimation of misspecified models},
  author={White, Halbert},
  journal={Econometrica},
  volume={50},
  number={1},
  pages={1--25},
  year={1982},
  doi={10.2307/1912526}
}

@article{buja2019models,
  title={Models as approximations {I}: Consequences illustrated with linear regression},
  author={Buja, Andreas and Brown, Lawrence and Berk, Richard and George, Edward and Pitkin, Emil and Traskin, Mikhail and Zhang, Kai and Zhao, Linda},
  journal={Statistical Science},
  volume={34},
  number={4},
  pages={523--544},
  year={2019},
  doi={10.1214/18-STS693}
}

@article{bang2005doubly,
  title={Doubly robust estimation in missing data and causal inference models},
  author={Bang, Heejung and Robins, James M.},
  journal={Biometrics},
  volume={61},
  number={4},
  pages={962--973},
  year={2005},
  doi={10.1111/j.1541-0420.2005.00377.x}
}

@article{martinsfilho2008guided,
  title={A class of improved parametrically guided nonparametric regression estimators},
  author={Martins-Filho, Carlos and Mishra, Santosh and Ullah, Aman},
  journal={Econometric Reviews},
  volume={27},
  number={4--6},
  pages={542--573},
  year={2008},
  doi={10.1080/07474930801960444}
}

@article{fan2009local,
  title={Local quasi-likelihood with a parametric guide},
  author={Fan, Jianqing and Wu, Yichao and Feng, Yang},
  journal={The Annals of Statistics},
  volume={37},
  number={6B},
  pages={4153--4183},
  year={2009},
  doi={10.1214/09-AOS713}
}

@misc{dai2018calibration,
  title={Another look at statistical calibration: A non-asymptotic theory and prediction-oriented optimality},
  author={Dai, Xiaowu and Chien, Peter},
  year={2018},
  howpublished={arXiv:1802.00021v2},
  url={https://arxiv.org/abs/1802.00021v2}
}

@article{sun2020adaptive,
  title={Adaptive {Huber} regression},
  author={Sun, Qiang and Zhou, Wen-Xin and Fan, Jianqing},
  journal={Journal of the American Statistical Association},
  volume={115},
  number={529},
  pages={254--265},
  year={2020},
  doi={10.1080/01621459.2018.1543124}
}

@inproceedings{qiu2020quantifying,
  title={Quantifying point-prediction uncertainty in neural networks via residual estimation with an {I/O} kernel},
  author={Qiu, Xin and Meyerson, Elliot and Miikkulainen, Risto},
  booktitle={International Conference on Learning Representations},
  year={2020},
  url={https://arxiv.org/abs/1906.00588v5}
}

@article{li2026discrepancy,
  title={On the use of a discrepancy decomposition model for calibration experiments},
  author={Li, Yang and Wu, C. F. Jeff and Xiong, Shifeng},
  journal={IISE Transactions},
  year={2026},
  note={Advance online publication},
  doi={10.1080/24725854.2026.2728122}
}

@article{joe2008constructing,
  author={Joe, Stephen and Kuo, Frances Y.},
  title={Constructing {Sobol'} sequences with better two-dimensional projections},
  journal={SIAM Journal on Scientific Computing},
  volume={30},
  number={5},
  pages={2635--2654},
  year={2008},
  doi={10.1137/070709359}
}

@article{li2027generalization,
  title={Generalization error curves for analytic spectral algorithms under power-law decay},
  author={Li, Yicheng and Gan, Weiye and Shi, Zuoqiang and Lin, Qian},
  journal={Applied and Computational Harmonic Analysis},
  volume={87},
  pages={101920},
  year={2027},
  doi={10.1016/j.acha.2026.101920}
}

@inproceedings{takhanov2026conditional,
  title={Conditional {KRR}: Injecting unpenalized features into kernel methods with applications to kernel thresholding},
  author={Takhanov, Rustem and Assylbekov, Zhenisbek},
  editor={Zhang, Tong and Dudik, Miroslav and Jaggi, Martin and Agarwal, Alekh and Li, Sharon and Schuurmans, Dale and Zhu, Jerry and Berkenkamp, Felix and Dong, Hanze and Bietti, Alberto},
  booktitle={Proceedings of the 43rd International Conference on Machine Learning},
  volume={306},
  series={Proceedings of Machine Learning Research},
  pages={118421--118453},
  year={2026},
  publisher={PMLR}
}

\appendix

\section{RKHS operator theory}\label{app:rkhs-operator}
This section introduces some concepts for RKHS operator theory.
For RKHS and the second stage operator notation, including the covariance operators, the integral operator, the interpolation spaces, and the embedding index, we follow the KRR framework in \citet{steinwart2012mercers} and \citet{zhang2023optimality}. Define the population and empirical covariance operators on \(\mathcal H_{K}\) by
\begin{equation}\label{eq:covariance-operators}
	\mathcal C f
	:=
	\int_{\mathcal X}\langle f,K_{\v{x}}\rangle_{\mathcal H_{K}}K_{\v{x}}dP_X(\v{x}),
	\qquad
	\mathcal C_n f
	:=
	\frac1n\sum_{i=1}^n\langle f,K_{\v{X}_i}\rangle_{\mathcal H_{K}}K_{\v{X}_i},
\end{equation}
where \(K_{\v{x}}=K(\cdot,\v{x})\). Then
\[
\langle f,\mathcal C f\rangle_{\mathcal H_{K}}=\lVert f\rVert_{L_2(P_X)}^2,
\qquad
\langle f,\mathcal C_n f\rangle_{\mathcal H_{K}}=\lVert f\rVert_n^2.
\]
Recall the positive eigenpairs \((\mu_j,e_j)\) of the integral operator \(T\) in \eqref{eq:integral-operator}.
For \(s>0\), define
\[
T^{s/2}f
:=
\sum_{j\ge1}\mu_j^{s/2}\langle f,e_j\rangle_{L_2(P_X)}e_j,
\]
and the interpolation space
\begin{equation}\label{eq:interpolation-space}
	[\mathcal H_{K}]^s
	:=
	\operatorname{Ran}(T^{s/2})
	=
	\left\{
	\sum_{j\ge1}\mu_j^{s/2}a_je_j:
	\sum_{j\ge1}a_j^2<\infty
	\right\},
\end{equation}
equipped with the inner product
\[
\langle f,g\rangle_{[\mathcal H_{K}]^s}
:=
\left\langle
T^{-s/2}f,\,
T^{-s/2}g
\right\rangle_{L_2(P_X)}.
\]
Here \(T^{-s/2}f\) denotes the unique preimage of \(f\) in \((\ker T)^\perp\). Let \(J:\mathcal H_K\to L_2(P_X)\) map each function to its \(P_X\)-equivalence class. Then \([\mathcal H_K]^1=\operatorname{Ran}(J)\). Since \(T\) and \(\mathcal C\) share the same nonzero eigenvalues \citep{fischer2020sobolev}, we use \((\mu_j)_{j\ge1}\) for their common nonzero spectrum throughout the paper.

\section{Regularity assumptions}\label{assum}

This appendix collects the regularity conditions. Assumptions~\ref{a:1}--\ref{a:3} support the first-stage analysis, and Assumptions~\ref{a:4}--\ref{a:8} supply the inputs for misspecified KRR theory. Assumption~\ref{a:9} is the general norm comparison condition. Assumptions~\ref{a:11} and~\ref{a:13} specialize the population prediction error analysis to a Sobolev RKHS; a sufficient condition for Assumption~\ref{a:9} is given in Appendix~\ref{attain}. The additional conditions in Assumptions~\ref{a:14}--\ref{a:15} are used only for the pointwise inference results in Section~\ref{sec:pointwise-uq}.

\begin{assumption}[Calibration target parameter]\label{a:1}
	The parameter space \(\Theta\subset\mathbb{R}^p\) is compact. The target calibration parameter \(\v{\theta}^*\) defined by \eqref{eq:stage1-pseudotruth}  exists uniquely and satisfies \(\v{\theta}^*\in\Theta^\circ\).
\end{assumption}

\begin{assumption}[First-stage regularity]\label{a:2}
	The parametric regression map \((\v{x},\v{\theta})\mapsto m(\v{x},\v{\theta})\) in \eqref{eq:param_model} is jointly measurable. There exist a measurable set \(\Omega_m\subset\mathcal X\) with \(P_X(\Omega_m)=1\), a point \(\v{\theta}_0\in\Theta\), and a function \(L_m\in L_4(P_X)\) such that, for every \(\v{x}\in\Omega_m\) and all \(\v{\theta}_1,\v{\theta}_2\in\Theta\),
	\begin{equation}\label{eq:lip}
		|m(\v{x},\v{\theta}_1)-m(\v{x},\v{\theta}_2)|\le L_m(\v{x})\lVert\v{\theta}_1-\v{\theta}_2\rVert_2
	\end{equation}
	and \(m(\cdot,\v{\theta}_0)\in L_4(P_X)\).
	
	Moreover, there exist a convex open neighborhood \(\mathcal U\subset\Theta^\circ\) of \(\v{\theta}^*\) and functions \(F_1,F_2\in L_4(P_X)\) such that, for every \(\v{x}\in\Omega_m\), the map \(\v{\theta}\mapsto m(\v{x},\v{\theta})\) is twice continuously differentiable on \(\mathcal U\), with \(\dot m_{\v{\theta}}(\v{x})\) and \(\ddot m_{\v{\theta}}(\v{x})\) defined in \eqref{eq:model-derivatives} and satisfying
	\begin{equation}\label{eq:derivative-bounds}
		\sup_{\v{\theta}\in\mathcal{U}}\lVert\dot m_{\v{\theta}}(\v{x})\rVert_2\le F_1(\v{x}),
		\qquad
		\sup_{\v{\theta}\in\mathcal{U}}\lVert\ddot m_{\v{\theta}}(\v{x})\rVert_{op}\le F_2(\v{x}).
	\end{equation}
	
	In addition, the true regression function and the sample noise satisfy
	\[
	\zeta\in L_4(P_X),
	\qquad
	E(\epsilon_i\mid \v{X}_i)=0,
	\qquad
	E(\epsilon_i^4\mid \v{X}_i)\le \bar m_4<\infty
	\qquad \text{a.s.}
	\]
	and we write
	\[
	\sigma^2(\v{x}):=E(\epsilon_i^2\mid \v{X}_i=\v{x}).
	\]
\end{assumption}

\begin{assumption}[Positive definiteness of the expected Hessian]\label{a:3}
	The matrix
	\begin{equation}\label{eq:stage1-v-def}
		\m{V}_{\v{\theta}^*}:=E[\nabla_{\v{\theta}}\v{\psi}_{\v{\theta}^*}(\v{X},Y)]
	\end{equation}
	exists and is strictly positive definite.
\end{assumption}

\begin{assumption}[Bernstein moment condition]\label{a:4}
	Let the generic second stage reference response be
	\begin{equation}\label{eq:a4-oracle-response}
		R:=Y-m(\v{X},\v{\theta}^*)=\delta^*(\v{X})+\epsilon.
	\end{equation}
	We assume that \(\epsilon_i\) in \eqref{eq:model-setup} satisfies a uniform conditional Bernstein moment condition: there exist \(\sigma_\epsilon>0\) and \(L_\epsilon>0\) such that, for every integer \(m\ge2\) and every \(i\),
	\begin{equation}\label{eq:a4-bernstein}
		E\bigl(|\epsilon_i|^m\mid \v{X}_i\bigr)\le \frac12 m!\sigma_\epsilon^2L_\epsilon^{m-2}
		\qquad \text{a.s.}
	\end{equation}
	This is a standard assumption used to control the noise \citep{fischer2020sobolev,zhang2023optimality}.
\end{assumption}

\begin{assumption}[Mercer kernel with bounded diagonal]\label{a:5}
	The second stage kernel \(K\) is assumed to be a continuous, symmetric, and positive semidefinite Mercer kernel satisfying
	\[
	\sup_{\v{x}\in \mathcal{X}}K\left( \v{x},\v{x} \right) \le \kappa ^2.
	\]
	This kernel condition guarantees the compact operator framework stated after \eqref{eq:integral-operator}; see \citet{steinwart2012mercers}.
\end{assumption}

\begin{assumption}[Eigenvalue decay]\label{a:6}
	The nonzero eigenvalues \((\mu_j)_{j\ge1}\) of the integral operator \(T\) in \eqref{eq:integral-operator}, equivalently of the population covariance operator \(\mathcal C\) in \eqref{eq:covariance-operators}, satisfy
	\begin{equation}\label{eq:a6-spectrum}
		\mu_j\asymp j^{-\beta},\qquad \beta>1.
	\end{equation}
\end{assumption}

\begin{assumption}[Embedding property]\label{a:7}
For every \(\alpha>0\), define
\begin{equation}\label{eq:a7-M-alpha}
M_\alpha:=\left\lVert[\mathcal H_{K}]^\alpha\hookrightarrow L_\infty(P_X)\right\rVert,
\end{equation}
with \(M_\alpha=\infty\) when the embedding is not continuous. Under the eigenvalue decay in Assumption~\ref{a:6}, define the embedding index by
\begin{equation}\label{eq:a7-embedding index}
\alpha_0:=\inf\left\{\alpha\in[1/\beta,1]:M_\alpha<\infty\right\}.
\end{equation}
We assume \(1/\beta\le\alpha_0<1\). Boundedness of the kernel gives \(M_\alpha<\infty\) for \(\alpha\ge1\), whereas the eigenvalue decay excludes a continuous embedding for \(\alpha<1/\beta\). The inclusions between source spaces imply \(M_\alpha<\infty\) for every \(\alpha>\alpha_0\); the endpoint need not be attained. See \citet[Assumption~2.2]{zhang2023optimality} and \citet[Lemma~10]{fischer2020sobolev}.
\end{assumption}

\begin{assumption}[Source and integrability]\label{a:8}
	Let \(s\in(0,2]\). There exists
	\(q>2(s\beta+1)/(2+(s-\alpha_0)\beta)\) such that
	\begin{equation}\label{eq:a8-source}
		\delta^*\in[\mathcal H_{K}]^s \cap  L_q(P_X) ,
		\qquad
		\lVert\delta^*\rVert_{L_q(P_X)}\le C_q<\infty.
	\end{equation}
	We also assume the admissibility condition
	\begin{equation}\label{eq:a8-admissibility}
		s+\frac1\beta>\alpha_0.
	\end{equation}
	Here \(\alpha_0\) is the embedding index. If a stronger embedding property yields \([\mathcal H_{K}]^s\hookrightarrow L_\infty(P_X)\), then the \(L_q(P_X)\) condition above follows automatically.
	Under Assumptions~\ref{a:4}--\ref{a:8}, the moment, source, integrability, and admissibility conditions match those in \citet[Theorem~3.1]{zhang2023optimality}.
\end{assumption}

\begin{assumption}[General norm comparison condition]\label{a:9}
	Throughout, \(\lambda=\lambda_n\) denotes a deterministic regularization sequence, and the empirical norm is defined in \eqref{eq:empirical-design-norm}.
	
	There exists a deterministic nonnegative sequence \(a_{n,\lambda}\) such that
	\[
		a_{n,\lambda}=o(n\lambda)
		\qquad\text{as }n\to\infty.
	\]
	For every \(\varepsilon\in(0,1)\), there exist \(C_{\varepsilon}>0\), a positive integer \(n_{0,\varepsilon}\), and an event family \(\{\Omega_{n,\varepsilon}:n\ge n_{0,\varepsilon}\}\subset\mathcal F\) satisfying, for \(n\ge n_{0,\varepsilon}\),
	\[
	\mathbb P(\Omega_{n,\varepsilon})\ge 1-\varepsilon,
	\]
	and, on \(\Omega_{n,\varepsilon}\), for every \(v\in\mathcal H_{K}\),
	\begin{equation}\label{eq:a9-transfer}
		\lVert v\rVert_{L_2(P_X)}^2
		\le
		C_{\varepsilon}
		\Bigl(
		\lVert v\rVert_n^2+a_{n,\lambda}\lVert v\rVert_{\mathcal H_{K}}^2
		\Bigr).
	\end{equation}
\end{assumption}


\begin{assumption}[Sobolev RKHS setting]\label{a:11}
	Following the Sobolev RKHS setting considered in \citet[Section~3.1, Theorem~3.6]{zhang2023optimality}, fix
	\begin{equation}\label{eq:a11-sobolev-order}
		r>\frac d2.
	\end{equation}
	Let \(\mathcal X\subset\mathbb R^d\) be a bounded domain with a smooth boundary. The RKHS \(\mathcal H_{K}\) consists of the continuous representatives of \(H^r(\mathcal X)\), with equivalent norms. Fractional Sobolev spaces are defined by real interpolation. More precisely, there exist constants \(0<c_- ,c_+<\infty\) such that, for every \(f\in\mathcal H_{K}\),
	\begin{equation}\label{eq:a11-sobolev-equivalence}
		c_-\lVert f\rVert_{H^r(\mathcal{X})}
		\le
		\lVert f\rVert_{\mathcal H_{K}}
		\le
		c_+\lVert f\rVert_{H^r(\mathcal{X})}.
	\end{equation}
\end{assumption}


\begin{assumption}[Design density and source conditions]\label{a:13}
    In the Sobolev RKHS setting of Assumption~\ref{a:11}, suppose that \(P_X\) has a density \(p_X\) with respect to Lebesgue measure \(d\v{x}\) on \(\mathcal X\). Assume that there are constants \(0<c\le C<\infty\) such that
    \begin{equation}\label{eq:a13-density}
        c\le p_X(\v{x})\le C
    \end{equation}
    for almost every \(\v{x}\in\mathcal X\) with respect to Lebesgue measure. In addition,
    \begin{equation}\label{eq:a13-source}
        0<s\le2,
        \qquad
        \delta^*\in[\mathcal H_K]^s.
    \end{equation}
\end{assumption}

\begin{assumption}[Pointwise regularity]\label{a:14}
In addition to Assumption~\ref{a:2}, suppose that, for every \(\v x\in\mathcal X\), the map \(\v\theta\mapsto m(\v x,\v\theta)\) is twice continuously differentiable on the neighborhood \(\mathcal U\) in that assumption. We also assume the following:
\begin{enumerate}
\item The discrepancy function \(\delta^*\) defined in \eqref{eq:stage1-bias-function} belongs to \(\mathcal H_{K}\).
\item
\[
g_j:=\frac{\partial m(\cdot,\v\theta^*)}{\partial\theta_j}\in\mathcal H_{K},\qquad j=1,\ldots,p.
\]
\item There is a constant \(\sigma_-^2>0\) such that \(\sigma^2(\v X)\ge\sigma_-^2\) almost surely. The upper bound \(\sigma^2(\v X)\le\bar m_4^{1/2}\) follows from Assumption~\ref{a:2}.
\end{enumerate}
\end{assumption}

\begin{assumption}[Pointwise regularization]\label{a:15}
Put \(\beta=2r/d>1\). The sequence \(\lambda_n>0\) is deterministic, \(n\lambda_n\to0\), and for some fixed \(a\in(1/\beta,1)\),
\begin{equation}\label{eq:pointwise-regularization}
\frac{n\lambda_n^a}{\log(1/\lambda_n)}\longrightarrow\infty.
\end{equation}
The expression is considered for sufficiently large \(n\), when \(\lambda_n<1\).
\end{assumption}

Assumptions~\ref{a:comparison-source}--\ref{a:comparison-local} concern the comparisons with direct KRR in Section~\ref{sec:direct-krr}. The first two address a fixed regression function. The last specifies a sequence of regression functions approaching the parametric family.

\begin{assumption}[Source condition for comparing predictors]\label{a:comparison-source}%
For the integral operator \(T\) in \eqref{eq:integral-operator}, both the conditional mean in \eqref{eq:true_mean} and the discrepancy in \eqref{eq:stage1-bias-function} belong to \([\mathcal H_K]^2=\operatorname{Ran}(T)\) in \eqref{eq:interpolation-space}. Equivalently,
\begin{equation}\label{eq:comparison-source}
 \zeta=Tg_\zeta,\qquad \delta^*=Tg_\delta,\qquad
 g_\zeta,g_\delta\in(\ker T)^\perp\subset L_2(P_X).
\end{equation}
\end{assumption}

\begin{assumption}[Spectrum and noise for separate regularization]\label{a:comparison-spectrum}%
There exist constants \(c_\mu>0\) and \(\sigma^2>0\) such that the eigenvalues in \eqref{eq:a6-spectrum} and the conditional variance in Assumption~\ref{a:2} satisfy
\begin{equation}\label{eq:comparison-spectrum}
 j^\beta\mu_j\longrightarrow c_\mu\quad(j\to\infty),\qquad
 \sigma^2(\v X)=\sigma^2\quad\text{almost surely}.
\end{equation}
\end{assumption}

\begin{assumption}[Shrinking discrepancy]\label{a:comparison-local}%
In row \(n\), the \(n\) observations are independent and identically distributed according to \eqref{eq:regression-model} with conditional mean \(\zeta_n\). The input distribution \(P_X\), the parametric family and the kernel are fixed across rows. The conditional error variances are uniformly bounded. The population least squares fit in \eqref{eq:stage1-pseudotruth} is the same nonzero function \(m_0\) in every row, and
\begin{equation}\label{eq:comparison-local-source}
 m_0=Tg_0,\qquad \zeta_n=m_0+Tg_n,\qquad
 g_0,g_n\in(\ker T)^\perp,\qquad
 \lVert g_n\rVert_{L_2(P_X)}\le \rho_n\longrightarrow0,
\end{equation}
where \(g_n\) and \(\rho_n\) are deterministic. The fit \(\hat m_n=m(\cdot,\hat{\v\theta}_n)\) from \eqref{eq:stage1-theta-hat} satisfies
\begin{equation}\label{eq:comparison-local-fit}
 \lVert\hat m_n-m_0\rVert_{L_2(P_X)}+\lVert\hat m_n-m_0\rVert_n
 =O_p(n^{-1/2})
\end{equation}
under the sequence of row distributions.
\end{assumption}

\section{A sufficient condition for Assumption~\ref{a:9}}\label{attain}

Write
\begin{equation}\label{eq:bridge-normalized-operator}
A_{n,\lambda}:=(\mathcal C+\lambda I)^{-1/2}
(\mathcal C-\mathcal C_n)(\mathcal C+\lambda I)^{-1/2},
\end{equation}
where the covariance operators are defined in \eqref{eq:covariance-operators}. For \(\lVert\mathcal C\rVert_{op}>0\), set
\begin{equation}\label{eq:bridge-N-g}
\mathcal N(\lambda):=\operatorname{Tr}\{(\mathcal C+\lambda I)^{-1}\mathcal C\},
\qquad
g_\lambda:=\log\left\{\frac{2e\mathcal N(\lambda)(\lVert\mathcal C\rVert_{op}+\lambda)}
{\lVert\mathcal C\rVert_{op}}\right\},
\end{equation}
where \(g_\lambda\) is as in \citet[Equation~(34)]{fischer2020sobolev}. Let
\begin{equation}\label{eq:bridge-event}
\Omega_n^{\mathrm{br}}:=\{\lVert A_{n,\lambda_n}\rVert_{op}\le1/2\}.
\end{equation}

\begin{proposition}[Sufficient condition for Assumption~\ref{a:9}]\label{prop:bridge-implies-transfer}\label{prop:bridge-sufficient}
Under Assumption~\ref{a:5}, suppose \(\lVert\mathcal C\rVert_{op}>0\) and \(M_\alpha<\infty\) in \eqref{eq:a7-M-alpha} for some \(\alpha\in(0,1]\). Let \(\lambda_n\to0\) be deterministic and satisfy \(n\lambda_n^\alpha/g_{\lambda_n}\to\infty\). Then
\(\lVert A_{n,\lambda_n}\rVert_{op}=o_p(1)\). In particular, for every \(\varepsilon\in(0,1)\), the event \(\Omega_n^{\mathrm{br}}\) defined in \eqref{eq:bridge-event} satisfies \(\mathbb P(\Omega_n^{\mathrm{br}})\ge1-\varepsilon\) for all sufficiently large \(n\). On \(\Omega_n^{\mathrm{br}}\),
\begin{equation}\label{eq:bridge-sharp-comparison}
\lVert v\rVert_{L_2(P_X)}^2
\le2\lVert v\rVert_n^2+\lambda_n\lVert v\rVert_{\mathcal H_{K}}^2,
\qquad v\in\mathcal H_{K}.
\end{equation}
Consequently, Assumption~\ref{a:9} holds with \(a_{n,\lambda_n}=\lambda_n\) and \(C_\varepsilon=2\).
If Assumptions~\ref{a:6}--\ref{a:8} also hold and
\(\lambda_n\asymp n^{-\beta/(s\beta+1)}\) as in \eqref{RKHS-inf-seq}, then \(n\lambda_n^\alpha/g_{\lambda_n}\to\infty\) for every
\(\alpha\in(\alpha_0,\min\{1,s+1/\beta\})\).
\end{proposition}

\begin{proof}
Repeating the argument in the proof of \citet[Lemma~17]{fischer2020sobolev}, which uses only the input distribution, the kernel, and the embedding bound, yields, with probability at least \(1-2e^{-\tau}\),
\begin{equation}\label{eq:bridge-concentration}
\lVert A_{n,\lambda}\rVert_{op}
\le\frac{4M_\alpha^2\tau g_\lambda}{3n\lambda^\alpha}
+\left(\frac{2M_\alpha^2\tau g_\lambda}{n\lambda^\alpha}\right)^{1/2},
\qquad \tau\ge1.
\end{equation}
Here \(M_\alpha\) in \eqref{eq:a7-M-alpha} equals the embedding constant in \citet[Theorem~9]{fischer2020sobolev}. Since \(g_{\lambda_n}/(n\lambda_n^\alpha)\to0\), the bound in \eqref{eq:bridge-concentration} implies
\[
\lVert A_{n,\lambda_n}\rVert_{op}=o_p(1).
\]
For each \(\varepsilon\in(0,1)\), take \(\tau_\varepsilon=\max\{1,\log(2/\varepsilon)\}\). Then, for all sufficiently large \(n\),
\[
\mathbb P(\Omega_n^{\mathrm{br}})
=\mathbb P\!\left(\lVert A_{n,\lambda_n}\rVert_{op}\le\tfrac12\right)
\ge1-2e^{-\tau_\varepsilon}\ge1-\varepsilon.
\]

On \(\Omega_n^{\mathrm{br}}\), put \(u=(\mathcal C+\lambda_n I)^{1/2}v\) for \(v\in\mathcal H_{K}\). By the definitions in \eqref{eq:covariance-operators} and \eqref{eq:bridge-normalized-operator},
\[
\begin{aligned}
\left\lvert\lVert v\rVert_{L_2(P_X)}^2-\lVert v\rVert_n^2\right\rvert
&=\left|\langle v,(\mathcal C-\mathcal C_n)v\rangle_{\mathcal H_{K}}\right|\\
&=\left|\langle u,A_{n,\lambda_n}u\rangle_{\mathcal H_{K}}\right|\\
&\le\tfrac12\lVert u\rVert_{\mathcal H_{K}}^2
=\tfrac12\{\lVert v\rVert_{L_2(P_X)}^2+\lambda_n\lVert v\rVert_{\mathcal H_{K}}^2\}.
\end{aligned}
\]
Rearranging gives \eqref{eq:bridge-sharp-comparison}. Assumption~\ref{a:9} follows with \(a_{n,\lambda_n}=\lambda_n\), since
\[
\frac{a_{n,\lambda_n}}{n\lambda_n}=\frac1n\longrightarrow0.
\]

For the final assertion, the eigenvalue bound \eqref{eq:a6-spectrum} and the definition of \(\mathcal N\) in \eqref{eq:bridge-N-g} yield
\[
\begin{aligned}
\mathcal N(\lambda)
&=\sum_{j\ge1}\frac{\mu_j}{\mu_j+\lambda}\\
&\le\sum_{j\le\lambda^{-1/\beta}}1
+\frac1\lambda\sum_{j>\lambda^{-1/\beta}}\mu_j
\lesssim\lambda^{-1/\beta},\qquad\lambda\downarrow0.
\end{aligned}
\]
For \(\lambda_n\) in \eqref{RKHS-inf-seq}, the definition of \(g_\lambda\) in \eqref{eq:bridge-N-g} gives
\[
g_{\lambda_n}=O\!\left(\log\frac1{\lambda_n}\right)=O(\log n).
\]
Assumptions~\ref{a:7}--\ref{a:8} ensure \(\alpha_0<\min\{1,s+1/\beta\}\). For every \(\alpha\in(\alpha_0,\min\{1,s+1/\beta\})\),
\[
M_\alpha<\infty,
\qquad
\frac{n\lambda_n^\alpha}{g_{\lambda_n}}
\gtrsim\frac{n^{1-\alpha/(s+1/\beta)}}{\log n}\longrightarrow\infty.
\]
\end{proof}

\section{Proofs for Section~\ref{sec:general-rkhs}}\label{app:proofs-general-rkhs}

\subsection{Proof of Theorem~\ref{thm:stage1-main}}\label{th1:proof}

We now give the proof of Theorem~\ref{thm:stage1-main}. The argument is separated into three auxiliary empirical process lemmas and the final expansion of the first-stage estimator. Lemma~\ref{lem:gc-consistency} establishes consistency of the first-stage \(M\)-estimator. Lemma~\ref{lem:donsker-score} verifies the Donsker property of the localized score class. Lemma~\ref{lem:stochastic-equicont} provides the empirical process control required for the subsequent score expansion. Combining these three facts with differentiability of the population score map and nonsingularity of \(\m{V}_{\v{\theta}^*}\) defined in \eqref{eq:stage1-v-def} proves the asymptotic linear representation used in Theorem~\ref{thm:stage1-main}.

On the \(P_X\)-null set \(\mathcal X\setminus\Omega_m\) in Assumption~\ref{a:2}, set \(m(\v{x},\v{\theta})=m(\v{x},\v{\theta}_0)\) for all \(\v{\theta}\) and set the derivatives and the envelopes \(L_m,F_1,F_2\) to zero. The bounds in \eqref{eq:lip} and \eqref{eq:derivative-bounds} then hold on all of \(\mathcal X\). These versions leave the loss, score and derivatives unchanged \(P\)-almost surely.

The versions defined above are used in the first-stage empirical process proofs. Section~\ref{sec:pointwise-uq} uses the original point values and derivatives specified in Assumption~\ref{a:14}.

\begin{lemma}[Glivenko--Cantelli consistency]\label{lem:gc-consistency}
	Under Assumptions~\ref{a:1}--\ref{a:2}, the class
	\[
	\mathcal{F}_{loss}:=\{l_{\v{\theta}}:\v{\theta}\in\Theta\}
	\]
	is \(P\)-Glivenko--Cantelli, where \(l_{\v{\theta}}\) is defined in \eqref{eq:squared loss}. Consequently, any empirical risk minimizer
	\[
	\hat{\v{\theta}}_n\in\arg\min_{\v{\theta}\in\Theta}\mathcal R_n(\v{\theta})
	\]
	satisfies
	\[
	\hat{\v{\theta}}_n\xrightarrow{p}\v{\theta}^*.
	\]
\end{lemma}
\begin{proof}
	Under the pointwise Lipschitz condition in Assumption~\ref{a:2}, define
	\begin{equation}\label{eq:app-fm-envelope}
		F_m(\v{x}):=|m(\v{x},\v{\theta}_0)|+L_m(\v{x})\operatorname{diam}(\Theta),
	\end{equation}
	where the parametric regression function \(m(\cdot,\v{\theta})\) is given in \eqref{eq:param_model} and \(L_m\) is defined by \eqref{eq:lip}. Then, for every \(\v{x}\in\mathcal X\) and every \(\v{\theta}\in\Theta\),
	\[
	|m(\v{x},\v{\theta})|
	\le
	|m(\v{x},\v{\theta}_0)|+L_m(\v{x})\lVert \v{\theta}-\v{\theta}_0\rVert_2
	\le
	F_m(\v{x}).
	\]
	Since \(m(\cdot,\v{\theta}_0)\in L_4(P_X)\) and \(L_m\in L_4(P_X)\), it follows that \(F_m\in L_4(P_X)\).
	
	On the other hand, by the model specification \eqref{eq:model-setup}, the fourth moment condition in Assumption~\ref{a:2}, and Minkowski's inequality,
	\[
	\bigl(P|Y|^4\bigr)^{1/4}
	\le
	\lVert\zeta\rVert_{L_4(P_X)}+\bigl(P|\epsilon|^4\bigr)^{1/4}.
	\]
	Hence \(P|Y|^4<\infty\).
	
	For the squared loss, define the envelope
	\begin{equation}\label{eq:app-floss-envelope}
		F_{loss}(\v{x},y):=(|y|+F_m(\v{x}))^2.
	\end{equation}
	For every \((\v{x},y)\in\mathcal X\times\mathbb R\) and every \(\v{\theta}\in\Theta\), the previous display implies
	\[
	l_{\v{\theta}}(\v{x},y)
	=
	\bigl(y-m(\v{x},\v{\theta})\bigr)^2
	\le
	F_{loss}(\v{x},y),
	\]
	where \(l_{\v{\theta}}\) is defined in \eqref{eq:squared loss}. Since \(P|Y|^4<\infty\) and \(F_m\in L_4(P_X)\), we have \(F_{loss}\in L_2(P)\subset L_1(P)\).
	
	Moreover, for any deterministic \(\v{\theta}_1,\v{\theta}_2\in\Theta\),
	\begin{align*}
		|l_{\v{\theta}_1}(\v{x},y)-l_{\v{\theta}_2}(\v{x},y)|
		&= |m(\v{x},\v{\theta}_1)-m(\v{x},\v{\theta}_2)| \\
		&\quad \cdot |2y-m(\v{x},\v{\theta}_1)-m(\v{x},\v{\theta}_2)| \\
		&\le 2L_m(\v{x})(|y|+F_m(\v{x}))\lVert\v{\theta}_1-\v{\theta}_2\rVert_2
	\end{align*}
	for every \((\v{x},y)\in\mathcal X\times\mathbb R\). Define
	\begin{equation}\label{eq:app-lloss-envelope}
		L_{loss}(\v{x},y):=2L_m(\v{x})(|y|+F_m(\v{x})).
	\end{equation}
	Another application of H\"older's inequality, together with \(L_m,F_m\in L_4(P_X)\) and \(P|Y|^4<\infty\), yields \(L_{loss}\in L_2(P)\subset L_1(P)\).
	
	Therefore, \(\mathcal{F}_{loss}\) is a finite-dimensional Lipschitz parametric class indexed by the compact set \(\Theta\) and equipped with the \(L_1(P)\)-integrable envelope \(F_{loss}\). By \citet[Example~19.7 and Theorem~19.4]{vandervaart1998asymptotic}, \(\mathcal{F}_{loss}\) is \(P\)-Glivenko--Cantelli. Consequently, the empirical and population risks in \eqref{eq:stage1-risks} satisfy
	\[
	\sup_{\v{\theta}\in\Theta}|\mathcal R_n(\v{\theta})-\mathcal R(\v{\theta})|\xrightarrow{p}0.
	\]
The integrable Lipschitz bound implies continuity of \(\mathcal R\). Compactness of \(\Theta\) and uniqueness of the minimizer therefore give separation of \(\v{\theta}^*\). By \citet[Theorem~5.7]{vandervaart1998asymptotic},
	\[
	\hat{\v{\theta}}_n\xrightarrow{p}\v{\theta}^*.
	\]
\end{proof}

\begin{lemma}[Localized score class]\label{lem:donsker-score}
	For each \(j=1,\dots,p\), define the scalar coordinate class
	\begin{equation}\label{eq:stage1-score-coordinate-class}
		\mathcal{F}_{\psi,j}:=\{\psi_{\v{\theta},j}:\v{\theta}\in\mathcal{U}\},
	\end{equation}
	where \(\psi_{\v{\theta},j}\) is the \(j\)th coordinate of the vector \(\v{\psi}_{\v{\theta}}\) defined in \eqref{eq:f-m}. Under Assumptions~\ref{a:1}--\ref{a:2}, each \(\mathcal{F}_{\psi,j}\) is \(P\)-Donsker. Equivalently, the vector valued class
	\[
	\mathcal{F}_\psi:=\{\v{\psi}_{\v{\theta}}:\v{\theta}\in\mathcal{U}\}
	\]
	is \(P\)-Donsker coordinatewise, where \(\v{\psi}_{\v{\theta}}\) is again defined by \eqref{eq:f-m}.
\end{lemma}
\begin{proof}
	For \(\v{x}\in\mathcal X\), \(y\in\mathbb{R}\), and \(\v{\theta}\in\mathcal{U}\), let \(\v{\psi}_{\v{\theta}}(\v{x},y)\) be defined as in \eqref{eq:f-m}. By the product rule, together with the derivative notation in \eqref{eq:model-derivatives},
	\[
	\nabla_{\v{\theta}}\v{\psi}_{\v{\theta}}(\v{x},y)
	:=
	2\dot m_{\v{\theta}}(\v{x})\dot m_{\v{\theta}}(\v{x})^\top
	-2\bigl(y-m(\v{x},\v{\theta})\bigr)\ddot m_{\v{\theta}}(\v{x}).
	\]
	\begin{equation}\label{eq:app-dotpsi-envelope}
		\lVert\nabla_{\v{\theta}}\v{\psi}_{\v{\theta}}(\v{x},y)\rVert_{op}
		\le
		2F_1(\v{x})^2+2\bigl(|y|+F_m(\v{x})\bigr)F_2(\v{x})
		=:\dot\psi(\v{x},y)
	\end{equation}
	for every \((\v{x},y)\in\mathcal X\times\mathbb{R}\) and \(\v{\theta}\in\mathcal U\). Here \(F_m\) is defined in \eqref{eq:app-fm-envelope}. The functions \(F_1\) and \(F_2\) are defined in \eqref{eq:derivative-bounds}. Since \(F_1,F_2,F_m\in L_4(P_X)\) and \(P|Y|^4<\infty\), H\"older's inequality implies \(\dot\psi\in L_2(P)\).
	
	For any deterministic \(\v{\theta}_1,\v{\theta}_2\in\mathcal{U}\), because \(\mathcal{U}\) is convex, the line segment
	\[
	\v{\theta}_t:=\v{\theta}_2+t(\v{\theta}_1-\v{\theta}_2)\qquad t\in[0,1]
	\]
	lies entirely in \(\mathcal{U}\). For every \((\v{x},y)\in\mathcal X\times\mathbb{R}\), the fundamental theorem of calculus for vector valued functions gives
	\[
	\v{\psi}_{\v{\theta}_1}(\v{x},y)-\v{\psi}_{\v{\theta}_2}(\v{x},y)
	=
	\int_0^1\nabla_{\v{\theta}}\v{\psi}_{\v{\theta}_t}(\v{x},y)(\v{\theta}_1-\v{\theta}_2)dt.
	\]
	Hence, by \eqref{eq:app-dotpsi-envelope},
	\[
	\lVert\v{\psi}_{\v{\theta}_1}(\v{x},y)-\v{\psi}_{\v{\theta}_2}(\v{x},y)\rVert_2
	\le
	\dot\psi(\v{x},y)\lVert\v{\theta}_1-\v{\theta}_2\rVert_2
	\]
	for every \((\v{x},y)\in\mathcal X\times\mathbb R\). In particular, for any coordinate \(j\), let \(\psi_{\v{\theta},j}(\v{x},y)\) denote the \(j\)th component of the vector \(\v{\psi}_{\v{\theta}}(\v{x},y)\). Then
	\[
	|\psi_{\v{\theta}_1,j}(\v{x},y)-\psi_{\v{\theta}_2,j}(\v{x},y)|
	\le
	\dot\psi(\v{x},y)\lVert\v{\theta}_1-\v{\theta}_2\rVert_2
	\]
for every \((\v{x},y)\in\mathcal X\times\mathbb R\). Since
\[
\operatorname{diam}(\mathcal U)<\infty,
\qquad
P\dot\psi^2<\infty,
\]
\citet[Example~19.7]{vandervaart1998asymptotic} gives
\[
\mathcal F_{\psi,j}\text{ is }P\text{-Donsker},
\qquad j=1,\ldots,p.
\]
\end{proof}

\begin{lemma}[Score process at the truncated estimator]\label{lem:stochastic-equicont}
	Under Assumptions~\ref{a:1}--\ref{a:2}, let \(\hat{\v{\theta}}_n\) be defined by \eqref{eq:stage1-theta-hat}, let \(\v{\theta}^*\) be defined by \eqref{eq:stage1-pseudotruth}, let \(\v{\psi}_{\v{\theta}}\) be defined by \eqref{eq:f-m}, and let \(\mathbb{G}_n\) be defined by \eqref{eq:stage1-empirical-operators}.
	Define
	\begin{equation}\label{eq:app-lem3-truncated-theta}
		\tilde{\v{\theta}}_n
		:=
		\hat{\v{\theta}}_n\mathbf{1}_{\{{\hat{\v{\theta}}_n\in\mathcal{U}}\}}
		+
		\v{\theta}^*\mathbf{1}_{\{{\hat{\v{\theta}}_n\notin\mathcal{U}}\}}.
	\end{equation}
	Then
	\[
\mathbb{G}_n(\v{\psi}_{\tilde{\v{\theta}}_n})-\mathbb{G}_n(\v{\psi}_{\v{\theta}^*})=o_p(1).
	\]
\end{lemma}
\begin{proof}
	By Lemma~\ref{lem:gc-consistency}, \(\hat{\v{\theta}}_n\xrightarrow{p}\v{\theta}^*\). Since \(\mathcal{U}\) is an open neighborhood of \(\v{\theta}^*\),
	\[
	\mathbb{P}(\hat{\v{\theta}}_n\notin\mathcal{U})\to0,
	\qquad
	\tilde{\v{\theta}}_n\xrightarrow{p}\v{\theta}^*,
	\qquad
	\tilde{\v{\theta}}_n\in\mathcal{U}.
	\]
	
	Fix any \(j\in\{1,\dots,p\}\). Let \(\psi_{\v{\theta},j}(\v{x},y)\) denote the \(j\)th component of \(\v{\psi}_{\v{\theta}}(\v{x},y)\). By the pointwise Lipschitz bound from Lemma~\ref{lem:donsker-score},
	\[
	|\psi_{\tilde{\v{\theta}}_n,j}(\v{x},y)-\psi_{\v{\theta}^*,j}(\v{x},y)|
	\le
	\dot\psi(\v{x},y)\lVert\tilde{\v{\theta}}_n-\v{\theta}^*\rVert_2
	\]
	for every \((\v{x},y)\in\mathcal X\times\mathbb R\). Taking \(L_2(P)\)-norms yields
	\[
	\lVert\psi_{\tilde{\v{\theta}}_n,j}-\psi_{\v{\theta}^*,j}\rVert_{L_2(P)}
	\le
	\lVert\dot\psi\rVert_{L_2(P)}\lVert\tilde{\v{\theta}}_n-\v{\theta}^*\rVert_2
	\xrightarrow{p}0.
	\]
	Because \(\mathcal{F}_{\psi,j}\) in \eqref{eq:stage1-score-coordinate-class} is \(P\)-Donsker, \citet[Lemma~19.24]{vandervaart1998asymptotic} implies that
	\[
	\mathbb{G}_n(\psi_{\tilde{\v{\theta}}_n,j})-\mathbb{G}_n(\psi_{\v{\theta}^*,j})=o_p(1).
	\]
	Since \(p\) is fixed, equivalence of norms in finite dimension gives
	\[
	\mathbb{G}_n(\v{\psi}_{\tilde{\v{\theta}}_n})-\mathbb{G}_n(\v{\psi}_{\v{\theta}^*})=o_p(1).
	\]
\end{proof}

\begin{proof}[Proof of Theorem~\ref{thm:stage1-main}]
	The proof is organized into six steps.
	
	\medskip\noindent\textit{Step 1. Establish the empirical first order condition.}\label{app:stage1-step1}\quad
	
	\begin{equation}\label{eq:app-stage1-An}
		A_n:=\{\hat{\v{\theta}}_n\in\mathcal{U}\}.
	\end{equation}
	By Lemma~\ref{lem:gc-consistency}, \(\hat{\v{\theta}}_n\xrightarrow{p}\v{\theta}^*\), and \(\mathcal{U}\) is the open neighborhood introduced in Assumption~\ref{a:2}. Hence
	\[
	\mathbb{P}(A_n^c)=\mathbb{P}(\hat{\v{\theta}}_n\notin\mathcal{U})\to0.
	\]
	
	Fix any \(\omega\in A_n\). Since \(\hat{\v{\theta}}_n(\omega)\in\mathcal{U}\subset\Theta^\circ\) and \(\hat{\v{\theta}}_n(\omega)\) is a global minimizer of \(\mathcal R_n(\cdot,\omega)\) over \(\Theta\), it is also a local minimizer of \(\mathcal R_n(\cdot,\omega)\) over the open set \(\mathcal{U}\), where \(\mathcal R_n\) is defined in \eqref{eq:stage1-risks}. By the local differentiability condition in Assumption~\ref{a:2}, each map \(\v{\theta}\mapsto l_{\v{\theta}}(\v{X}_i(\omega),Y_i(\omega))\) is continuously differentiable on \(\mathcal U\), and therefore the finite average \(\mathcal R_n(\cdot,\omega)\) is continuously differentiable on \(\mathcal U\) as well. Fermat's lemma then gives
	\[
	\nabla_{\v{\theta}} \mathcal R_n(\hat{\v{\theta}}_n(\omega),\omega)=0.
	\]
	On the other hand, by \eqref{eq:stage1-risks}, \eqref{eq:f-m}, and \eqref{eq:s-h},
	\[
	\nabla_{\v{\theta}} \mathcal R_n(\v{\theta})=P_n\v{\psi}_{\v{\theta}}.
	\]
	Hence, on the event \(A_n\),
	\[
	P_n\v{\psi}_{\hat{\v{\theta}}_n}=0.
	\]

	\medskip\noindent\textit{Step 2. Expand the score at the truncated estimator.}\phantomsection\label{app:stage1-step2}\quad
By \eqref{eq:app-lem3-truncated-theta} and \eqref{eq:app-stage1-An},
	
	\begin{equation}\label{eq:app-stage1-tilde-theta}
		\tilde{\v{\theta}}_n-\v{\theta}^*
		=
		\mathbf{1}_{A_n}
		(\hat{\v{\theta}}_n
		-\v{\theta}^*).
	\end{equation}
Thus \eqref{eq:app-lem3-truncated-theta} and consistency of \(\hat{\v{\theta}}_n\) imply
	\[
	\tilde{\v{\theta}}_n\in\mathcal{U},
	\qquad
	\tilde{\v{\theta}}_n\xrightarrow{p}\v{\theta}^*.
	\]
	By Lemma~\ref{lem:stochastic-equicont},
	\[
	\mathbb{G}_n(\v{\psi}_{\tilde{\v{\theta}}_n})-\mathbb{G}_n(\v{\psi}_{\v{\theta}^*})=o_p(1).
	\]
	By Step 1 and \(\mathbb{P}(A_n^c)\to0\),
	\[
	\sqrt{n}P_n\v{\psi}_{\tilde{\v{\theta}}_n}
	=
	\mathbf{1}_{A_n^c}\sqrt{n}P_n\v{\psi}_{\v{\theta}^*}
	= o_p(1).
	\]

	Hence
	\[
	\sqrt{n}P_n\v{\psi}_{\tilde{\v{\theta}}_n}
	=
	\sqrt{n}P\v{\psi}_{\tilde{\v{\theta}}_n}
	+
	\mathbb{G}_n(\v{\psi}_{\tilde{\v{\theta}}_n})
	=
	\sqrt{n}\v{\Psi}(\tilde{\v{\theta}}_n)
	+
	\mathbb{G}_n(\v{\psi}_{\v{\theta}^*})
	+
	o_p(1),
	\]
	where \(\v{\Psi}\) is defined in \eqref{eq:s-h}. Moreover, by the derivative envelopes in \eqref{eq:derivative-bounds} and the local envelope in \eqref{eq:app-fm-envelope}, for every \((\v{x},y)\in\mathcal X\times\mathbb R\) and every \(\v{\theta}\in\mathcal U\) we have
	\begin{equation}\label{eq:app-stage1-Fpsi}
		\lVert\v{\psi}_{\v{\theta}}(\v{x},y)\rVert_2
		\le
		2\bigl(|y|+F_m(\v{x})\bigr)F_1(\v{x})
		=:F_\psi(\v{x},y),
	\end{equation}
	and \(F_\psi\in L_2(P)\subset L_1(P)\). It follows that
	\begin{equation}\label{eq:app-stage1-score-expansion}
		\sqrt{n}\v{\Psi}(\tilde{\v{\theta}}_n)
		=
		-\mathbb{G}_n(\v{\psi}_{\v{\theta}^*})+o_p(1).
	\end{equation}
	In particular,
	\[
	\v{\Psi}(\tilde{\v{\theta}}_n)=O_p(n^{-1/2}).
	\]
	
	\medskip\noindent\textit{Step 3. Establish Fr\'echet differentiability of \(\v{\Psi}\) at \(\v{\theta}^*\).}\label{app:stage1-step3}\quad
	
	By \eqref{eq:app-stage1-Fpsi}, dominated convergence yields \(\nabla \mathcal R(\v{\theta})=P\v{\psi}_{\v{\theta}}=\v{\Psi}(\v{\theta})\) on \(\mathcal U\), where \(\mathcal R\), \(\v{\psi}_{\v{\theta}}\), and \(\v{\Psi}\) are defined in \eqref{eq:stage1-risks}, \eqref{eq:f-m}, and \eqref{eq:s-h}, respectively. Since \(\v{\theta}^*\in\Theta^\circ\) is a minimizer of \(\mathcal R\), Fermat's lemma implies
	\begin{equation}\label{eq:app-stage1-score-zero}
		\v{\Psi}(\v{\theta}^*)=0.
	\end{equation}
	
	Take any sufficiently small \(h\in\mathbb{R}^p\) such that \(\v{\theta}^*+h\in\mathcal{U}\). Because \(\mathcal{U}\) is open and convex, \(\v{\theta}^*+th\in\mathcal{U}\) for every \(t\in[0,1]\). For \(P\)-almost every \((\v{x},y)\), differentiability of \(\v{\theta}\mapsto\v{\psi}_{\v{\theta}}(\v{x},y)\) gives
	\[
	\v{\psi}_{\v{\theta}^*+h}(\v{x},y)-\v{\psi}_{\v{\theta}^*}(\v{x},y)-\nabla_{\v{\theta}}\v{\psi}_{\v{\theta}^*}(\v{x},y)h
	=
	\int_0^1
	\bigl[
	\nabla_{\v{\theta}}\v{\psi}_{\v{\theta}^*+th}(\v{x},y)-\nabla_{\v{\theta}}\v{\psi}_{\v{\theta}^*}(\v{x},y)
	\bigr]hdt.
	\]
	Therefore
	\[
	\frac{
		\lVert\v{\psi}_{\v{\theta}^*+h}(\v{x},y)-\v{\psi}_{\v{\theta}^*}(\v{x},y)-\nabla_{\v{\theta}}\v{\psi}_{\v{\theta}^*}(\v{x},y)h\rVert_2
	}{
		\lVert h\rVert_2
	}
	\le
	\int_0^1
	\lVert\nabla_{\v{\theta}}\v{\psi}_{\v{\theta}^*+th}(\v{x},y)-\nabla_{\v{\theta}}\v{\psi}_{\v{\theta}^*}(\v{x},y)\rVert_{op}dt.
	\]
	Evaluating this inequality at \((\v{X},Y)\) yields the same relation almost surely. Taking expectations and using Tonelli's theorem to exchange the order of integration yields
	\[
	\frac{
		\lVert\v{\Psi}(\v{\theta}^*+h)-\v{\Psi}(\v{\theta}^*)-P[\nabla_{\v{\theta}}\v{\psi}_{\v{\theta}^*}]h\rVert_2
	}{
		\lVert h\rVert_2
	}
	\le
	\int_0^1
	P\lVert\nabla_{\v{\theta}}\v{\psi}_{\v{\theta}^*+th}-\nabla_{\v{\theta}}\v{\psi}_{\v{\theta}^*}\rVert_{op}dt.
	\]
	By the local twice continuous differentiability in Assumption~\ref{a:2}, for each fixed \(t\in[0,1]\) the integrand converges pointwise to zero for \(P\)-almost every \((\v{x},y)\). Moreover, for \(P\)-almost every \((\v{x},y)\),
	\[
	\lVert\nabla_{\v{\theta}}\v{\psi}_{\v{\theta}^*+th}(\v{x},y)-\nabla_{\v{\theta}}\v{\psi}_{\v{\theta}^*}(\v{x},y)\rVert_{op}\le2\dot\psi(\v{x},y).
	\]
	Since \(\dot\psi\in L_2(P)\subset L_1(P)\), the dominated convergence theorem gives
	\[
	P\lVert\nabla_{\v{\theta}}\v{\psi}_{\v{\theta}^*+th}-\nabla_{\v{\theta}}\v{\psi}_{\v{\theta}^*}\rVert_{op}\to0.
	\]
	Applying dominated convergence once again to the integral over \(t\), we obtain
	\[
	\frac{
		\lVert\v{\Psi}(\v{\theta}^*+h)-\v{\Psi}(\v{\theta}^*)-\m{V}_{\v{\theta}^*}h\rVert_2
	}{
		\lVert h\rVert_2
	}\to0,
	\qquad
	h\to0.
	\]
	Therefore \(\v{\Psi}\) is Fr\'echet differentiable at \(\v{\theta}^*\), with derivative equal to \(\m{V}_{\v{\theta}^*}\) defined in \eqref{eq:stage1-v-def}.
	
Taking \(h=\tilde{\v{\theta}}_n-\v{\theta}^*\) from \eqref{eq:app-stage1-tilde-theta} gives
	\begin{equation}\label{eq:app-stage1-psi-expansion}
		\v{\Psi}(\tilde{\v{\theta}}_n)
		=
		\m{V}_{\v{\theta}^*}(\tilde{\v{\theta}}_n-\v{\theta}^*)+r_n,
		\qquad
		\lVert r_n\rVert_2=o_p(\lVert\tilde{\v{\theta}}_n-\v{\theta}^*\rVert_2).
	\end{equation}
	
	\medskip\noindent\textit{Step 4. Derive \(\tilde{\v{\theta}}_n-\v{\theta}^*=O_p(n^{-1/2})\).}\label{app:stage1-step4}\quad
	
	By the condition in Assumption~\ref{a:3} for the matrix defined in \eqref{eq:stage1-v-def}, \(\m{V}_{\v{\theta}^*}\) is strictly positive definite. Let \(\lambda_{\min}(\m{V}_{\v{\theta}^*})>0\) denote its smallest eigenvalue. By Fr\'echet differentiability, there exists \(\eta>0\) such that whenever \(\lVert\v{\theta}-\v{\theta}^*\rVert_2\le\eta\),
	\[
	\lVert\v{\Psi}(\v{\theta})-\m{V}_{\v{\theta}^*}(\v{\theta}-\v{\theta}^*)\rVert_2
	\le
	\frac12\lambda_{\min}(\m{V}_{\v{\theta}^*})\lVert\v{\theta}-\v{\theta}^*\rVert_2.
	\]
	Hence, on the same neighborhood,
	\[
	\lVert\v{\Psi}(\v{\theta})\rVert_2
	\ge
	\frac12\lambda_{\min}(\m{V}_{\v{\theta}^*})\lVert\v{\theta}-\v{\theta}^*\rVert_2.
	\]
	Since \(\tilde{\v{\theta}}_n\xrightarrow{p}\v{\theta}^*\), this bound holds with probability tending to one when \(\v{\theta}=\tilde{\v{\theta}}_n\). Combining this with the conclusion from Step 2 that \(\v{\Psi}(\tilde{\v{\theta}}_n)=O_p(n^{-1/2})\), we obtain
	\begin{equation}\label{eq:app-stage1-tilde-theta-rate}
		\tilde{\v{\theta}}_n-\v{\theta}^*=O_p(n^{-1/2}).
	\end{equation}
	Consequently,
	\begin{equation}\label{eq:app-stage1-remainder-rate}
		r_n=o_p(n^{-1/2}).
	\end{equation}
	
	\medskip\noindent\textit{Step 5. Asymptotic linear representation and asymptotic normality.}\label{app:stage1-step5}\quad
	
	By \eqref{eq:app-stage1-psi-expansion} and \eqref{eq:app-stage1-remainder-rate},
	\begin{equation}\label{eq:app-stage1-psi-linear}
		\v{\Psi}(\tilde{\v{\theta}}_n)
		=
		\m{V}_{\v{\theta}^*}(\tilde{\v{\theta}}_n-\v{\theta}^*)+o_p(n^{-1/2}).
	\end{equation}
	Multiplying both sides of \eqref{eq:app-stage1-psi-linear} by \(\sqrt{n}\) and combining the result with \eqref{eq:app-stage1-score-expansion}, we obtain
	\begin{equation}\label{eq:app-stage1-linear-representation}
		\m{V}_{\v{\theta}^*}\sqrt{n}(\tilde{\v{\theta}}_n-\v{\theta}^*)
		=
		-\mathbb{G}_n(\v{\psi}_{\v{\theta}^*})+o_p(1).
	\end{equation}
	Since \(\v{\psi}_{\v{\theta}^*}\in L_2(P)^p\), the multivariate central limit theorem for a fixed function yields
	\[
	\mathbb{G}_n(\v{\psi}_{\v{\theta}^*})
	\xrightarrow{d}
	N(0,\m{\Sigma}_{\v{\theta}^*})
	\qquad
	\m{\Sigma}_{\v{\theta}^*}=P[\v{\psi}_{\v{\theta}^*}\v{\psi}_{\v{\theta}^*}^\top],
	\]
	and Slutsky's theorem then gives
	\[
	\sqrt{n}(\tilde{\v{\theta}}_n-\v{\theta}^*)
	\xrightarrow{d}
	N(0,\m{V}_{\v{\theta}^*}^{-1}\m{\Sigma}_{\v{\theta}^*}\m{V}_{\v{\theta}^*}^{-1}).
	\]
	
	Here \(\m{\Sigma}_{\v{\theta}^*}\) is the matrix defined in \eqref{eq:stage1-sigma-def}, and \(\m{V}_{\v{\theta}^*}^{-1}\m{\Sigma}_{\v{\theta}^*}\m{V}_{\v{\theta}^*}^{-1}\) is precisely \(\m{\Xi}_{\v{\theta}^*}\) in \eqref{eq:stage1-clt}.
	
	Moreover,
	\[
	\mathbb{P}(\tilde{\v{\theta}}_n\neq\hat{\v{\theta}}_n)=\mathbb{P}(A_n^c)\to0,
	\]
	so
	\[
	\sqrt{n}(\hat{\v{\theta}}_n-\tilde{\v{\theta}}_n)=o_p(1)
	\]
	and therefore
	\[
	\sqrt{n}(\hat{\v{\theta}}_n-\v{\theta}^*)
	\xrightarrow{d}
	N(0,\m{V}_{\v{\theta}^*}^{-1}\m{\Sigma}_{\v{\theta}^*}\m{V}_{\v{\theta}^*}^{-1}).
	\]
	
	Under squared loss, the score identity in \eqref{eq:f-m}, together with \eqref{eq:a4-oracle-response}, gives
	\begin{equation}\label{eq:app-stage1-score-squared-loss}
		\v{\psi}_{\v{\theta}^*}(\v{X},Y)
		=
		-2\bigl(\delta^*(\v{X})+\epsilon\bigr)\dot m_{\v{\theta}^*}(\v{X}).
	\end{equation}
	Hence
	\[
	\m{\Sigma}_{\v{\theta}^*}
	=
	4E\Bigl[
	\bigl(\delta^*(\v{X})+\epsilon\bigr)^2
	\dot m_{\v{\theta}^*}(\v{X})\dot m_{\v{\theta}^*}(\v{X})^\top
	\Bigr].
	\]
	Using \(E[\epsilon\mid \v{X}]=0\), we obtain
	\[
	\m{\Sigma}_{\v{\theta}^*}
	=
	4E\Bigl[
	\bigl(\delta^*(\v{X})^2+\sigma^2(\v{X})\bigr)
	\dot m_{\v{\theta}^*}(\v{X})\dot m_{\v{\theta}^*}(\v{X})^\top
	\Bigr].
	\]
	
	\medskip\noindent\textit{Step 6. Plug-in error in the parametric component.}\label{app:stage1-step6}\quad
	
	By the Lipschitz bound in \eqref{eq:lip},
	\[
	|m(\v{x},\hat{\v{\theta}}_n)-m(\v{x},\v{\theta}^*)|
	\le
	L_m(\v{x})\lVert\hat{\v{\theta}}_n-\v{\theta}^*\rVert_2.
	\]
	Squaring both sides and integrating with respect to \(P_X\) yields
	\[
	\lVert m(\cdot,\hat{\v{\theta}}_n)-m(\cdot,\v{\theta}^*)\rVert_{L_2(P_X)}
	\le
	\lVert L_m\rVert_{L_2(P_X)}\lVert\hat{\v{\theta}}_n-\v{\theta}^*\rVert_2
	=
	O_p(n^{-1/2}).
	\]
	
	For the empirical norm in \eqref{eq:empirical-design-norm},
	\[
	\lVert m(\cdot,\hat{\v{\theta}}_n)-m(\cdot,\v{\theta}^*)\rVert_n^2
	\le
	P_nL_m^2\lVert\hat{\v{\theta}}_n-\v{\theta}^*\rVert_2^2.
	\]
	Since \(L_m\in L_4(P_X)\subset L_2(P_X)\), the weak law of large numbers gives
	\[
	P_nL_m^2=O_p(1).
	\]
	Combining this with \(\lVert\hat{\v{\theta}}_n-\v{\theta}^*\rVert_2^2=O_p(n^{-1})\), we obtain
	\[
	\lVert m(\cdot,\hat{\v{\theta}}_n)-m(\cdot,\v{\theta}^*)\rVert_n^2=O_p(n^{-1})
	\]
	and hence
	\[
	\lVert m(\cdot,\hat{\v{\theta}}_n)-m(\cdot,\v{\theta}^*)\rVert_n=O_p(n^{-1/2}).
	\]
\end{proof}

\subsection{Proof of Proposition~\ref{prop:oracle-krr-general}}\label{app:proof-prop-oracle-krr-general}

\begin{proof}

We apply \citet[Theorem~3.1]{zhang2023optimality} to the infeasible regression
pair \((\v{X},R)\), where
\[
R=Y-m(\v{X},\v{\theta}^*)=\delta^*(\v{X})+\epsilon .
\]
Assumptions~\ref{a:5}--\ref{a:8} encode the kernel, spectral, embedding, and
source regularity conditions required by that theorem. Assumption~\ref{a:4}
supplies the conditional noise moment bound. We verify below that the reference
response is square-integrable and that its centered noise satisfies the required
Bernstein condition.

By \eqref{eq:a8-source}, \(\delta^*\in L_q(P_X)\) for some \(q>2\), and hence
\(\delta^*\in L_2(P_X)\). By \eqref{eq:a4-bernstein}, evaluated at \(m=2\),
\[
E(\epsilon^2\mid \v{X})\le \sigma_\epsilon^2
\qquad\text{a.s.}
\]
Thus \(E(R^2)<\infty\). Moreover, by \eqref{eq:a4-oracle-response},
\(R-\delta^*(\v{X})=\epsilon\), and \eqref{eq:a4-bernstein} gives, for every
integer \(m\ge2\),
\[
E\bigl(|R-\delta^*(\v{X})|^m\mid \v{X}\bigr)
=
E\bigl(|\epsilon|^m\mid \v{X}\bigr)
\le
\frac12 m!\sigma_\epsilon^2L_\epsilon^{m-2}
\qquad\text{a.s.}
\]
Thus the square-integrability and noise moment requirements for applying
\citet[Theorem~3.1]{zhang2023optimality} are satisfied. Applying that theorem with
\[
\lambda_n\asymp n^{-\beta/(s\beta+1)}
\]
gives
\[
\lVert\bar\delta_{n,\lambda_n}-\delta^*\rVert_{L_2(P_X)}^2
=
O_p\bigl(n^{-s\beta/(s\beta+1)}\bigr).
\]

\end{proof}

\subsection{Proof of Proposition~\ref{prop:rough-gap}}\label{app:proof-prop-rough-gap}

\begin{proof}
For \(\lambda>0\), subtracting the two variational normal equations in \eqref{eq:stage2-krr-defs} gives
\[
\langle h_n,v\rangle_n+\lambda\langle h_n,v\rangle_{\mathcal H_{K}}
=\langle b_n,v\rangle_n,\qquad v\in\mathcal H_{K},
\]
where \(\langle f,g\rangle_n=n^{-1}\sum_{i=1}^nf(\v X_i)g(\v X_i)\). Taking \(v=h_n\) and applying Young's inequality yields
\[
\lVert h_n\rVert_n^2+\lambda\lVert h_n\rVert_{\mathcal H_{K}}^2
=\langle b_n,h_n\rangle_n
\le\tfrac12\lVert b_n\rVert_n^2+\tfrac12\lVert h_n\rVert_n^2.
\]
In particular,
\[
\tfrac12\lVert h_n\rVert_n^2+\lambda\lVert h_n\rVert_{\mathcal H_{K}}^2
\le\tfrac12\lVert b_n\rVert_n^2,
\]
which is \eqref{eq:rough-gap-energy}. Theorem~\ref{thm:stage1-main} gives \(\lVert b_n\rVert_n^2=O_p(n^{-1})\). Finally, by Assumption~\ref{a:5},
\[
\lVert h_n\rVert_{L_2(P_X)}^2
\le\kappa^2\lVert h_n\rVert_{\mathcal H_{K}}^2
\le\frac{\kappa^2}{2\lambda}\lVert b_n\rVert_n^2
=O_p((n\lambda)^{-1}).
\]
These identities hold samplewise and require no independence between the two stages.
\end{proof}

\subsection{Proof of Theorem~\ref{thm:transfer-max}}\label{app:proof-thm-transfer-max}

\begin{proof}
\medskip\noindent\textit{Step 1. Compare the plug-in estimator with the infeasible estimator.}\quad
Fix any \(\varepsilon\in(0,1)\). By Assumption~\ref{a:9}, there exist a constant \(C_{\mathrm{tr},\varepsilon/2}>0\), a positive integer \(n_{1,\varepsilon}\), and events \(\Omega_{n,\varepsilon/2}^{\mathrm{tr}}\) such that, whenever \(n\ge n_{1,\varepsilon}\),
\[
\mathbb P(\Omega_{n,\varepsilon/2}^{\mathrm{tr}})\ge 1-\frac{\varepsilon}{2},
\]
and on \(\Omega_{n,\varepsilon/2}^{\mathrm{tr}}\),
\[
\lVert h_n\rVert_{L_2(P_X)}^2
\le
C_{\mathrm{tr},\varepsilon/2}
\Bigl(
\lVert h_n\rVert_n^2+a_{n,\lambda}\lVert h_n\rVert_{\mathcal H_{K}}^2
\Bigr).
\]
By Proposition~\ref{prop:rough-gap},
\[
\frac12\lVert h_n\rVert_n^2+\lambda\lVert h_n\rVert_{\mathcal H_{K}}^2
\le
\frac12\lVert b_n\rVert_n^2.
\]
Hence
\[
\lVert h_n\rVert_n^2\le\lVert b_n\rVert_n^2,
\qquad
\lVert h_n\rVert_{\mathcal H_{K}}^2\le\frac{1}{2\lambda}\lVert b_n\rVert_n^2.
\]
Substituting these bounds back yields, on \(\Omega_{n,\varepsilon/2}^{\mathrm{tr}}\),
\[
\lVert h_n\rVert_{L_2(P_X)}^2
\le
C_{\mathrm{tr},\varepsilon/2}
\left(1+\frac{a_{n,\lambda}}{2\lambda}\right)
\lVert b_n\rVert_n^2.
\]
By Theorem~\ref{thm:stage1-main}, there exist a constant \(M_\varepsilon>0\) and a positive integer \(n_{2,\varepsilon}\) such that, whenever \(n\ge n_{2,\varepsilon}\),
\[
\mathbb P\bigl(\lVert b_n\rVert_n^2\le M_\varepsilon n^{-1}\bigr)\ge 1-\frac{\varepsilon}{2}.
\]
Define
\[
\Gamma_{n,\varepsilon}
:=
\Omega_{n,\varepsilon/2}^{\mathrm{tr}}
\cap
\bigl\{\lVert b_n\rVert_n^2\le M_\varepsilon n^{-1}\bigr\}.
\]
Then, for \(n\ge n_{0,\varepsilon}:=\max\{n_{1,\varepsilon},n_{2,\varepsilon}\}\), the union bound implies
\[
\mathbb P(\Gamma_{n,\varepsilon})\ge 1-\varepsilon.
\]
On \(\Gamma_{n,\varepsilon}\),
\[
\lVert h_n\rVert_{L_2(P_X)}^2
\le
C_{\mathrm{tr},\varepsilon/2}M_\varepsilon
\left(1+\frac{a_{n,\lambda}}{2\lambda}\right)
n^{-1}.
\]
Therefore
\begin{equation}\label{eq:app-transfer-gap-rate}
\lVert h_n\rVert_{L_2(P_X)}^2
=
O_p\left(
n^{-1}\Bigl(1+\frac{a_{n,\lambda}}{\lambda}\Bigr)
\right).
\end{equation}

\medskip\noindent\textit{Step 2. Population error rate.}\quad
Fix any \(\varepsilon\in(0,1)\). By the convergence rate established in \eqref{eq:app-transfer-gap-rate}, there exist a constant \(M_{1,\varepsilon}>0\) and a positive integer \(n_{1,\varepsilon}\) such that, whenever \(n\ge n_{1,\varepsilon}\),
\[
\mathbb P\left(
\lVert h_n\rVert_{L_2(P_X)}^2
\le
M_{1,\varepsilon}n^{-1}\Bigl(1+\frac{a_{n,\lambda}}{\lambda}\Bigr)
\right)\ge 1-\frac{\varepsilon}{2}.
\]
By the rate assumption for the infeasible estimator, there exist a constant \(M_{2,\varepsilon}>0\) and a positive integer \(n_{2,\varepsilon}\) such that, whenever \(n\ge n_{2,\varepsilon}\),
\[
\mathbb P\left(
\lVert\bar\delta_{n,\lambda}-\delta^*\rVert_{L_2(P_X)}^2
\le
M_{2,\varepsilon}\mathfrak r_{n,\lambda}
\right)\ge 1-\frac{\varepsilon}{2}.
\]
Using \eqref{eq:stage2-error-decomp},
\[
\hat\delta_{n,\lambda}-\delta^*
=
h_n+(\bar\delta_{n,\lambda}-\delta^*),
\]
and the inequality
\[
\lVert u+v\rVert_{L_2(P_X)}^2\le 2\lVert u\rVert_{L_2(P_X)}^2+2\lVert v\rVert_{L_2(P_X)}^2,
\]
we obtain, with probability at least \(1-\varepsilon\) whenever \(n\ge \max\{n_{1,\varepsilon},n_{2,\varepsilon}\}\),
\[
\lVert\hat\delta_{n,\lambda}-\delta^*\rVert_{L_2(P_X)}^2
\le
2M_{1,\varepsilon}n^{-1}\Bigl(1+\frac{a_{n,\lambda}}{\lambda}\Bigr)
+2M_{2,\varepsilon}\mathfrak r_{n,\lambda}.
\]
Hence
\[
\lVert\hat\delta_{n,\lambda}-\delta^*\rVert_{L_2(P_X)}^2
=
O_p\left(
\mathfrak r_{n,\lambda}
\vee
n^{-1}\Bigl(1+\frac{a_{n,\lambda}}{\lambda}\Bigr)
\right).
\]

%
By \eqref{eq:stage1-bias-function} and \eqref{eq:stage2-error-decomp},
\[
\hat\zeta_n-\zeta
=
\bigl\{m(\cdot,\hat{\v{\theta}}_n)-m(\cdot,\v{\theta}^*)\bigr\}
+
\bigl\{\hat\delta_{n,\lambda}-\delta^*\bigr\}.
\]
By the squared triangle inequality,
\[
\lVert\hat\zeta_n-\zeta\rVert_{L_2(P_X)}^2
\le
2\lVert m(\cdot,\hat{\v{\theta}}_n)-m(\cdot,\v{\theta}^*)\rVert_{L_2(P_X)}^2
+
2\lVert\hat\delta_{n,\lambda}-\delta^*\rVert_{L_2(P_X)}^2.
\]
By Theorem~\ref{thm:stage1-main},
\[
\lVert m(\cdot,\hat{\v{\theta}}_n)-m(\cdot,\v{\theta}^*)\rVert_{L_2(P_X)}^2=O_p(n^{-1}).
\]
Since
\[
n^{-1}
\le
n^{-1}\Bigl(1+\frac{a_{n,\lambda}}{\lambda}\Bigr),
\]
combining the two rate statements yields
\[
\lVert\hat\zeta_n-\zeta\rVert_{L_2(P_X)}^2
=
O_p\left(
\mathfrak r_{n,\lambda}
\vee
n^{-1}\Bigl(1+\frac{a_{n,\lambda}}{\lambda}\Bigr)
\right).
\]
\end{proof}

\subsection{Proof of Proposition~\ref{prop:sobolev-design-implies-a9}}
\label{app:proofs-sobolev-specialization}
\begin{proof}
By \eqref{eq:sobolev-beta}, \(\beta=2r/d>1\). The Sobolev and density assumptions give
\(\mu_j\asymp j^{-\beta}\), and
\([\mathcal H_{K}]^\alpha\simeq H^{r\alpha}(\mathcal X)\hookrightarrow L_\infty(P_X)\) for \(1/\beta<\alpha<1\); see \citet[Section~4]{fischer2020sobolev}. Thus \(M_\alpha<\infty\) in \eqref{eq:a7-M-alpha}. Choose
\[
\alpha=1/\beta+\tfrac12\min\{s,1-1/\beta\}\in(1/\beta,\min\{1,s+1/\beta\}).
\]
At the regularization scale \eqref{eq:sobolev-lambda}, the eigenvalue decay yields
\(\mathcal N(\lambda_n)\lesssim\lambda_n^{-1/\beta}\) and \(g_{\lambda_n}=O(\log n)\),
where \(\mathcal N(\lambda)\) and \(g_\lambda\) are defined in \eqref{eq:bridge-N-g}. Thus
\[
\frac{n\lambda_n^\alpha}{g_{\lambda_n}}
\gtrsim\frac{n^{1-\alpha\beta/(s\beta+1)}}{\log n}\longrightarrow\infty.
\]
Proposition~\ref{prop:bridge-implies-transfer} yields the bound in \eqref{eq:bridge-sharp-comparison} on the event defined in \eqref{eq:bridge-event}, proving the asserted norm comparison.
For \(h_n=\hat\delta_{n,\lambda_n}-\bar\delta_{n,\lambda_n}\), the same event and \eqref{eq:rough-gap-energy} give
\[
\lVert h_n\rVert_{L_2(P_X)}^2
\le2\lVert h_n\rVert_n^2+\lambda_n\lVert h_n\rVert_{\mathcal H_{K}}^2
\le2\lVert b_n\rVert_n^2=O_p(n^{-1}),
\]
where the last bound follows from Theorem~\ref{thm:stage1-main}. No independence between the stages is needed.
\end{proof}

\subsection{Proof of Theorem~\ref{thm:sobolev-final-rate}}\label{theo:sobolev-final-rate}
\begin{proof}
For \(R=\delta^*(\v X)+\epsilon\), Assumptions~\ref{a:1}--\ref{a:2} give \(\delta^*\in L_4(P_X)\), \(E(R^2)<\infty\), and \(E(R\mid\v X)=\delta^*(\v X)\). Assumption~\ref{a:4} supplies the conditional Bernstein moment bound, while Assumptions~\ref{a:5}, \ref{a:11}, and~\ref{a:13} supply the kernel, Sobolev, density, and source conditions. Hence Theorem~3.6 of \citet{zhang2023optimality}, with \(\beta=2r/d\) and \eqref{eq:sobolev-lambda}, yields
\[
\lVert\bar\delta_{n,\lambda_n}-\delta^*\rVert_{L_2(P_X)}^2
=O_p\left(n^{-2rs/(2rs+d)}\right).
\]
Proposition~\ref{prop:sobolev-design-implies-a9} gives Assumption~\ref{a:9} with \(a_{n,\lambda_n}=\lambda_n\). Applying Theorem~\ref{thm:transfer-max} with \(\mathfrak r_{n,\lambda_n}=n^{-2rs/(2rs+d)}\) proves \eqref{eq:sobolev-delta-final-rate} and \eqref{eq:sobolev-zeta-final-rate}, since \(2rs/(2rs+d)<1\).
\end{proof}

\subsection{Bias and noise in the comparison with direct KRR}\label{app:comparison-tools}

For a function \(f\) defined at the design points, write \(f_X=(f(\v X_1),\ldots,f(\v X_n))^\top\). We retain the canonical map \(J\) of Appendix~\ref{app:rkhs-operator} in operator compositions. Define \(J_n:\mathcal H_K\to\mathbb R^n\) by \(J_n h=h_X/\sqrt n\), with the Euclidean inner product on \(\mathbb R^n\). Equations~\eqref{eq:integral-operator} and~\eqref{eq:covariance-operators} give
\[
 \mathcal C=J^*J,\quad \mathcal C_n=J_n^*J_n,\quad T=JJ^*.
\]
In the proofs for Section~\ref{sec:direct-krr}, write \(C_\lambda=\mathcal C+\lambda I\) and \(C_{n,\lambda}=\mathcal C_n+\lambda I\). The normal equations for the population fit in \eqref{eq:comparison-bias} give \(C_\lambda f_\lambda=J^*f\). Since \(JC_\lambda=(T+\lambda I)J\), for \(f=Tg\) with \(g\perp\ker T\),
\begin{equation}\label{eq:comparison-population}
 \frac{f-f_\lambda}{\lambda}
 =T(T+\lambda I)^{-1}g\longrightarrow g\quad\text{in }L_2(P_X)\quad(\lambda\downarrow0).
\end{equation}
Indeed, the multipliers \(\mu_j/(\mu_j+\lambda)\) are bounded by one and converge to one on the positive spectrum. Parseval's identity and dominated convergence prove \eqref{eq:comparison-population} and hence \eqref{eq:comparison-bias}.

To study the empirical fit, set \(S=JS_{n,\lambda}\), \(B_{n,\lambda} f=f-S f_X\), and \(W_{n,\lambda}=S\v\epsilon\), where \(\v\epsilon=(\epsilon_1,\ldots,\epsilon_n)^\top\). Let \(\mathcal X_n=\sigma(\v X_1,\ldots,\v X_n)\). For \(f=Tg\) we evaluate the representative \(J^*g\in\mathcal H_K\) at the design points. It agrees with \(f\) almost surely under \(P_X\).

\begin{lemma}\label{lem:comparison-operators}%
Under Assumptions~\ref{a:5} and~\ref{a:6}, take a deterministic \(\lambda=\lambda_n\asymp n^{-q_\beta}\) as in Theorem~\ref{thm:comparison-common}. For each fixed \(g\perp\ker T\) in \(L_2(P_X)\),
\begin{equation}\label{eq:comparison-empirical-bias}
 \lVert \lambda^{-1}B_{n,\lambda}(Tg)-g\rVert_2=o_p(1).
\end{equation}
With \(\mathcal N(\lambda)\) as in \eqref{eq:bridge-N-g}, put
\(\mathcal N_2(\lambda)=\sum_{j\ge1}\{\mu_j/(\mu_j+\lambda)\}^2\). Then
\begin{equation}\label{eq:comparison-traces}
 n\lVert S S^*\rVert_{op}=O_p(1),\qquad
 n\operatorname{Tr}(S S^*)=\mathcal N_2(\lambda)\{1+o_p(1)\}.
\end{equation}
\end{lemma}

\begin{proof}
For the trace estimate in \eqref{eq:comparison-traces}, we first compare \(\mathcal N_2(\lambda)\) and \(\mathcal N(\lambda)\). Writing \(r_j=\mu_j/(\mu_j+\lambda)\), we have
\[
 \mathcal N_2(\lambda)=\sum_{j\ge1}r_j^2
 \le\sum_{j\ge1}r_j=\mathcal N(\lambda)\lesssim\lambda^{-1/\beta},
\]
where the last bound follows from the proof of Proposition~\ref{prop:bridge-implies-transfer}.
For the lower bound, let \(k_\lambda=\#\{j:\mu_j\ge\lambda\}\). By \eqref{eq:a6-spectrum}, \(k_\lambda\asymp\lambda^{-1/\beta}\).
Since \(r_j\ge1/2\) for \(j\le k_\lambda\), we have \(\mathcal N_2(\lambda)\ge k_\lambda/4\).
Thus \(\mathcal N_2(\lambda)\asymp\mathcal N(\lambda)\asymp\lambda^{-1/\beta}\).
The reproducing property gives \(M_1\le\kappa\) in \eqref{eq:a7-M-alpha}, and \(g_\lambda=O(\log n)\) in \eqref{eq:bridge-N-g}. Thus \(n\lambda/g_\lambda\to\infty\). Since \(\mu_1>0\), applying Proposition~\ref{prop:bridge-implies-transfer} with \(\alpha=1\) to \(A=A_{n,\lambda}\) in \eqref{eq:bridge-normalized-operator} gives \(\lVert A\rVert_{op}=o_p(1)\).

Set \(H=JC_\lambda^{-1/2}\), \(L=H^*H\), and \(U=(I-A)^{-1}\). We have \(\lVert H\rVert_{op}\le1\), \(\lVert U-I\rVert_{op}=o_p(1)\), and
\begin{equation}\label{eq:comparison-factorization}
 C_{n,\lambda}^{-1}=C_\lambda^{-1/2}U C_\lambda^{-1/2},
 \qquad C_\lambda^{-1/2}\mathcal C_n C_\lambda^{-1/2}=L-A.
\end{equation}
The normal equations in \eqref{eq:comparison-smoother} yield
\(S=n^{-1/2}JC_{n,\lambda}^{-1}J_n^*\). For \(f=Tg\) we have \(f_X=\sqrt n J_n J^*g\) almost surely. Consequently,
\begin{equation}\label{eq:comparison-sample-identities}
 \lambda^{-1}B_{n,\lambda}(Tg)=H U H^*g,\qquad
 n S S^*=H U(L-A)U H^* .
\end{equation}
The first identity follows from \(I-C_{n,\lambda}^{-1}\mathcal C_n=\lambda C_{n,\lambda}^{-1}\), and the second from \eqref{eq:comparison-factorization}. Since \(HH^*=T(T+\lambda I)^{-1}\), \eqref{eq:comparison-population} gives \eqref{eq:comparison-empirical-bias}.

For the trace, put \(V=U(L-A)U\). Expanding
\(V-L=(U-I)LU+L(U-I)-UAU\) gives \(\lVert V-L\rVert_{op}=o_p(1)\). Thus \(n\lVert S S^*\rVert_{op}\le\lVert V\rVert_{op}=O_p(1)\). Since \(L\) is positive with trace \(\mathcal N(\lambda)\) and \(\operatorname{Tr}(L^2)=\mathcal N_2(\lambda)\), cyclicity of the trace gives
\[
 \big|n\operatorname{Tr}(S S^*)-\mathcal N_2(\lambda)\big|
 =|\operatorname{Tr}\{L(V-L)\}|
 \le\mathcal N(\lambda)\lVert V-L\rVert_{op}
 =o_p\{\mathcal N_2(\lambda)\}.\qedhere
\]
\end{proof}

\subsection{Proof of Theorem~\ref{thm:comparison-common}}\label{app:comparison-common}
\begin{proof}
Retain the notation of Appendix~\ref{app:comparison-tools} and write \(\lambda=\lambda_n\), \(B=B_{n,\lambda}\) and \(W=W_{n,\lambda}\). With the infeasible fit in \eqref{eq:stage2-krr-defs}, define \(O_\lambda=m^*+\bar\delta_{n,\lambda}\). In \(L_2(P_X)\), \eqref{eq:comparison-predictors} gives \(D_\lambda=S\v Y\) and \(F_\lambda=\hat m_n+S\hat{\v R}_n\). By linearity of \(S\) and \eqref{eq:stage1-bias-function},
\begin{equation}\label{eq:comparison-decomposition}
 D_\lambda-\zeta=W-B\zeta,\qquad
 O_\lambda-\zeta=W-B\delta^*,\qquad
 F_\lambda-O_\lambda=h_n-b_n,
\end{equation}
where \(h_n\) and \(b_n\) are defined in \eqref{eq:rough-gap-hn} and \eqref{eq:stage1-plugin-bias}. On the event \eqref{eq:bridge-event}, inequalities \eqref{eq:bridge-sharp-comparison} and \eqref{eq:rough-gap-energy} give
\[
 \lVert h_n\rVert_2^2\le 2\lVert h_n\rVert_n^2+
       \lambda\lVert h_n\rVert_{\mathcal H_K}^2
 \le 2\lVert b_n\rVert_n^2.
\]
This event has probability tending to one by the proof of Lemma~\ref{lem:comparison-operators}. Equations~\eqref{eq:stage1-fn-error-pop} and~\eqref{eq:stage1-fn-error-emp} therefore imply
\begin{equation}\label{eq:comparison-plugin}
 \lVert F_\lambda-O_\lambda\rVert_2
 \le \lVert h_n\rVert_2+\lVert b_n\rVert_2=O_p(n^{-1/2})=o_p(\lambda).
\end{equation}
This bound applies even though the fitted residuals and the first-stage estimate use the same observations.

Given \(\mathcal X_n\), the errors are independent and centered, and their variances are bounded by \(\bar m_4^{1/2}\) by Assumption~\ref{a:2}. Equation~\eqref{eq:comparison-traces} gives
\begin{equation}\label{eq:comparison-noise-bounds}
 \begin{aligned}
 E(\lVert W\rVert_2^2\mid\mathcal X_n)
 &\le\bar m_4^{1/2}\operatorname{Tr}(S S^*)=O_p(\lambda^{-1/\beta}/n),\\
 E(\langle W,u\rangle_{L_2(P_X)}^2\mid\mathcal X_n)
 &\le\bar m_4^{1/2}\lVert S S^*\rVert_{op}\lVert u\rVert_2^2
 \end{aligned}
\end{equation}
for any \(\mathcal X_n\)-measurable \(u\in L_2(P_X)\). Since
\(\lambda^{-1/\beta}/n\asymp\lambda^2\), conditional Markov's inequality gives \(\lVert W\rVert_2=O_p(\lambda)\). For \(f=\zeta,\delta^*\), Assumption~\ref{a:comparison-source} and \eqref{eq:comparison-empirical-bias} give \(\lVert B f\rVert_2=O_p(\lambda)\). Taking \(u=B f\) in \eqref{eq:comparison-noise-bounds} gives
\[
 \langle W,B f\rangle_{L_2(P_X)}=O_p(\lambda/\sqrt n)=o_p(\lambda^2).
\]
These conditional bounds yield the stated orders by first restricting to design events on which the scaled conditional moments are bounded by a sufficiently large constant.

By \eqref{eq:comparison-decomposition}, \(\lVert O_\lambda-\zeta\rVert_2=O_p(\lambda)\). Hence \eqref{eq:comparison-plugin} yields
\[
 \big|R_F(\lambda)-\lVert O_\lambda-\zeta\rVert_2^2\big|
 \le\lVert F_\lambda-O_\lambda\rVert_2
 \big(2\lVert O_\lambda-\zeta\rVert_2+\lVert F_\lambda-O_\lambda\rVert_2\big)
 =o_p(\lambda^2).
\]
For the errors in \eqref{eq:comparison-errors}, taking squared norms in the first two identities of \eqref{eq:comparison-decomposition} and using \eqref{eq:comparison-empirical-bias} yields
\begin{equation}\label{eq:comparison-shared-noise}
 \begin{aligned}
 R_D(\lambda)&=\lVert W\rVert_2^2+\lambda^2 C_\zeta+o_p(\lambda^2),\\
 R_F(\lambda)&=\lVert W\rVert_2^2+\lambda^2 C_{\delta^*}+o_p(\lambda^2).
 \end{aligned}
\end{equation}
Subtracting proves \eqref{eq:comparison-difference}. A strictly positive limit gives the asserted ordering with probability tending to one.
\end{proof}

\subsection{Proof of Theorem~\ref{thm:comparison-separate}}\label{app:comparison-separate}
\begin{proof}
Fix \(a>0\) and set \(\lambda=a n^{-q_\beta}\). We first evaluate \(\mathcal N_2(\lambda)\) in Lemma~\ref{lem:comparison-operators}. With \(c_\mu\) from \eqref{eq:comparison-spectrum}, put \(b=(c_\mu/\lambda)^{1/\beta}\). Then for \(t>0\), we have
\[
 \left(\frac{\mu_{\lceil bt\rceil}}{\mu_{\lceil bt\rceil}+\lambda}\right)^2
 \longrightarrow (1+t^\beta)^{-2}.
\]
The integral over \(t>0\) of the left side equals \(\mathcal N_2(\lambda)/b\). By \eqref{eq:a6-spectrum} the integrand is bounded by \(\min(1,Ct^{-2\beta})\) for a finite constant \(C\). Dominated convergence yields
\(\mathcal N_2(\lambda)\sim V_\beta\lambda^{-1/\beta}\) with \(V_\beta\) as in \eqref{eq:comparison-leading}.

In the notation of Appendix~\ref{app:comparison-tools}, let \(M=S^*S\). Conditional on the design,
\[
 \lVert W_{n,\lambda}\rVert_2^2=\v\epsilon^\top M\v\epsilon,\qquad
 E(\v\epsilon^\top M\v\epsilon\mid\mathcal X_n)
 =\sigma^2\operatorname{Tr}(M).
\]
Conditional independence and centering give
\begin{align*}
 \operatorname{Var}(\v\epsilon^\top M\v\epsilon\mid\mathcal X_n)
 &=\sum_i M_{ii}^2\operatorname{Var}(\epsilon_i^2\mid\mathcal X_n)
      +4\sigma^4\sum_{i<j}M_{ij}^2\\
 &\le(\bar m_4+2\sigma^4)\lVert M\rVert_{op}\operatorname{Tr}(M)
 =O_p\{\mathcal N_2(\lambda)/n^2\},
\end{align*}
where the inequality uses Assumption~\ref{a:2} and
\(\operatorname{Tr}(M^2)\le\lVert M\rVert_{op}\operatorname{Tr}(M)\), and the last step uses \eqref{eq:comparison-traces}. Since \(\mathcal N_2(\lambda)\to\infty\), conditional Chebyshev's inequality and \eqref{eq:comparison-traces} yield
\[
 \lVert W_{n,\lambda}\rVert_2^2
 =\frac{\sigma^2}{n}\mathcal N_2(\lambda)\{1+o_p(1)\}
 =n^{-2q_\beta}\{\sigma^2V_\beta a^{-1/\beta}+o_p(1)\}.
\]
Applying this relation in \eqref{eq:comparison-shared-noise} first at \(a_D\) and then at \(a_F\) proves \eqref{eq:comparison-expansions}.

For \(C_f>0\), \(G_f\) in \eqref{eq:comparison-leading} is strictly convex on \((0,\infty)\). Its derivative vanishes at \(a_f\) satisfying
\(2\beta C_f a_f^{2+1/\beta}=\sigma^2V_\beta\).
Thus \(\lambda_{f,n}=a_fn^{-q_\beta}\) is given by \eqref{eq:comparison-tuning} and
\[
 G_f(a_f)=(1+2\beta) C_f a_f^2
 =(1+2\beta)\left(\frac{\sigma^2V_\beta}{2\beta}\right)^{2q_\beta}
 C_f^{1/(2\beta+1)}.
\]
The two limits in \eqref{eq:comparison-expansions} hold jointly for the two fixed multipliers. The direct KRR limit is positive, so taking the ratio proves \eqref{eq:comparison-ratio}. Here and below, a ratio may be set to zero when its denominator vanishes, an event of probability tending to zero.
\end{proof}

\subsection{Proof of Corollary~\ref{cor:comparison-local}}\label{app:comparison-local}
\begin{proof}
For the sequences in Corollary~\ref{cor:comparison-local}, write \(\lambda_D=\lambda_{D,n}\) and \(\lambda_F=\lambda_{F,n}\). Since \(\rho_n\to0\), we have \(\lambda_D\le\lambda_F\le1\) eventually. By the proof of Lemma~\ref{lem:comparison-operators}, \(\lVert A_{n,\lambda_D}\rVert_{op}=o_p(1)\). Equation~\eqref{eq:bridge-normalized-operator} yields
\[
 A_{n,\lambda_F}=V_n A_{n,\lambda_D}V_n,\qquad
 V_n=C_{\lambda_F}^{-1/2}C_{\lambda_D}^{1/2},\qquad
 \lVert V_n\rVert_{op}\le1.
\]
Thus the same stability holds at \(\lambda_F\), even if \(\lambda_F\) does not tend to zero. For either choice, \eqref{eq:comparison-sample-identities} gives, on \(\lVert A_{n,\lambda}\rVert_{op}\le1/2\),
\[
 \lVert B_{n,\lambda}(Tg_n)\rVert_2\le 2\lambda\rho_n,\qquad
 n\lVert S S^*\rVert_{op}\le 2,\qquad
 n\operatorname{Tr}(S S^*)\le 2\mathcal N(\lambda).
\]
Indeed \(0\preceq L-A\preceq I-A\), so \(0\preceq U(L-A)U\preceq U\preceq2I\).
The bounds in \eqref{eq:comparison-noise-bounds} now hold with the common variance bound in Assumption~\ref{a:comparison-local} in place of \(\bar m_4^{1/2}\). Also, \eqref{eq:comparison-local-fit} gives the first-stage bound in \eqref{eq:comparison-plugin} by the same empirical norm argument. Using \eqref{eq:comparison-decomposition} with \(m^*=m_0\) and \(\delta^*=Tg_n\), we obtain
\begin{align*}
 R_F(\lambda_F)
 &=O_p\bigl(\lambda_F^2\rho_n^2+n^{-1}\lambda_F^{-1/\beta}+n^{-1}\bigr)\\
 &=O_p\bigl(n^{-1}+n^{-2q_\beta}\rho_n^{2/(2\beta+1)}\bigr)
 =o_p(n^{-2q_\beta}).
\end{align*}
The second line follows by considering \(n\rho_n^2\le1\) and \(n\rho_n^2>1\) separately.

For direct KRR, \eqref{eq:comparison-empirical-bias} applied to \(m_0\) and the bound for \(Tg_n\) imply \(B_{n,\lambda_D}\zeta_n/\lambda_D\to g_0\) in probability in \(L_2(P_X)\). By the directional bound in \eqref{eq:comparison-noise-bounds}, the cross term is \(O_p(\lambda_D/\sqrt n)\). Hence
\[
 R_D(\lambda_D)=\lVert W_{n,\lambda_D}\rVert_2^2+
 \lambda_D^2\{\lVert g_0\rVert_2^2+o_p(1)\}.
\]
Thus \(R_D(\lambda_D)>\lambda_D^2\lVert g_0\rVert_2^2/2>0\) with probability tending to one, as required.
\end{proof}

\section{Supplementary proofs for Section~\ref{sec:uq}}\label{app:proofs-uq}

\subsection{Point evaluation bounds}\label{app:pointwise-kernel-bounds}

In this subsection write \(\mathcal H=\mathcal H_{K}\), \(k_{\v x}=K(\cdot,\v x)\), and \(\beta=2r/d>1\).
Let \(C_\lambda=\mathcal C+\lambda I\), and define
\[
\ell_\lambda(\v x)=\langle k_{\v x},C_\lambda^{-1}k_{\v x}\rangle_{\mathcal H},
\qquad
s_\lambda(\v x)=\langle k_{\v x},C_\lambda^{-1}\mathcal C C_\lambda^{-1}k_{\v x}\rangle_{\mathcal H}.
\]

\begin{lemma}[Population point evaluation bounds]\label{lem:pointwise-population}
Under Assumptions~\ref{a:5} and~\ref{a:11} and the density condition \eqref{eq:a13-density}, as \(\lambda\downarrow0\),
\[
\sup_{\v x\in\mathcal X}\ell_\lambda(\v x)\lesssim\lambda^{-1/\beta},
\qquad
\ell_\lambda(\v x_0)\asymp s_\lambda(\v x_0)\asymp\lambda^{-1/\beta}
\]
for each fixed interior point \(\v x_0\).
\end{lemma}

\begin{proof}
The Sobolev interpolation inequality \citep[Section~4.1, equation~(18)]{tuo2024asymptotic}, together with norm equivalence and the density bounds, yields
\begin{equation}\label{eq:pointwise-sobolev-interpolation}
\lVert h\rVert_\infty
\le C\lVert h\rVert_{L_2(P_X)}^{1-1/\beta}\lVert h\rVert_{\mathcal H}^{1/\beta},
\qquad h\in\mathcal H.
\end{equation}
The variational identity
\[
\ell_\lambda(\v x)=
\sup_{h\ne0}\frac{\lvert h(\v x)\rvert^2}
{\lVert h\rVert_{L_2(P_X)}^2+\lambda\lVert h\rVert_{\mathcal H}^2}
\]
and \eqref{eq:pointwise-sobolev-interpolation} imply the uniform upper bound.
For the lower bound, take \(\phi\in C_c^\infty(B(0,1))\) with \(\phi(0)=1\), and put
\(\phi_t(\v x)=\phi((\v x-\v x_0)/t)\). For small \(t\), its support is inside \(\mathcal X\), and
\(\lVert\phi_t\rVert_{L_2(P_X)}^2\lesssim t^d\) and
\(\lVert\phi_t\rVert_{\mathcal H}^2\lesssim t^{d-2r}\).
The latter bound follows from Sobolev norm equivalence and the Fourier scaling of the smooth compactly supported function, also for noninteger \(r\). Taking \(t=\lambda^{1/(2r)}\) in the variational identity gives \(\ell_\lambda(\v x_0)\gtrsim\lambda^{-1/\beta}\).

To bound \(s_\lambda\) from below, we use spectral calculus to obtain, for every fixed \(c>1\),
\[
\begin{split}
\ell_\lambda(\v x_0)-c^{-1}\ell_{\lambda/c}(\v x_0)
&=(c-1)\langle k_{\v x_0},C_\lambda^{-1}
\mathcal C(c\mathcal C+\lambda I)^{-1}k_{\v x_0}\rangle_{\mathcal H}\\
&\le(c-1)s_\lambda(\v x_0).
\end{split}
\]
If \(A_-\lambda^{-1/\beta}\le\ell_\lambda(\v x_0)\le A_+\lambda^{-1/\beta}\), the left side is at least
\((A_--A_+c^{1/\beta-1})\lambda^{-1/\beta}\). Since \(\beta>1\), a sufficiently large fixed \(c\) makes this positive and of order \(\lambda^{-1/\beta}\).
The upper bound follows from \(s_\lambda\le\ell_\lambda\).
\end{proof}

\subsection{Sample weights and regularization bias}\label{app:pointwise-sample-bounds}

Write \(C_{n,\lambda}=\mathcal C_n+\lambda I\), and retain the notation of the preceding subsection. With \(\v u_n\) defined in \eqref{eq:pointwise-weights}, let
\begin{equation}\label{eq:pointwise-sample-matrices}
Q_n=\lVert\v u_n\rVert_2^2,\qquad
\m S_n=\m K_n(\m K_n+n\lambda_n I_n)^{-1},
\end{equation}
where \(S_{n,ii}\) denotes the \(i\)th diagonal entry of \(\m S_n\).
Here vector norms are Euclidean, and \(\v h_n\) is as defined in Section~\ref{sec:pointwise-uq}.

\begin{lemma}[Sample point evaluation bounds]\label{lem:pointwise-sample}
Under the assumptions of Lemma~\ref{lem:pointwise-population} and Assumption~\ref{a:15},
\[
\begin{gathered}
Q_n\asymp_p n^{-1}\lambda_n^{-1/\beta},\qquad
\frac{\max_i u_{n,i}^2}{Q_n}=O_p\{(n\lambda_n^{1/\beta})^{-1}\}=o_p(1),\\
\max_i S_{n,ii}=O_p\{(n\lambda_n^{1/\beta})^{-1}\}=o_p(1).
\end{gathered}
\]
Moreover,
\begin{equation}\label{eq:pointwise-uniform-bias}
\sup_{\v x\in\mathcal X}
\sup_{\lVert h\rVert_{\mathcal H}\le1}
\left\lvert\langle k_{\v x},C_{n,\lambda_n}^{-1}\mathcal C_n h\rangle_{\mathcal H}
-h(\v x)\right\rvert
=O_p\{\lambda_n^{(\beta-1)/(2\beta)}\}.
\end{equation}
Ratios involving \(Q_n\) are given an arbitrary fixed value on \(\{Q_n=0\}\), an event whose probability tends to zero.
\end{lemma}

\begin{proof}
Set \(D_n=-A_{n,\lambda_n}\), with \(A_{n,\lambda_n}\) defined in \eqref{eq:bridge-normalized-operator}, and \(\eta_n=\lVert D_n\rVert_{op}\).
By \eqref{eq:sobolev-beta} and the embedding that follows it, \(M_a<\infty\) for the exponent \(a\) in Assumption~\ref{a:15}. Moreover,
\(\mathcal N(\lambda)=E\ell_\lambda(\v X)\lesssim\lambda^{-1/\beta}\) and \(g_\lambda=O(\log(1/\lambda))\), where \(\mathcal N(\lambda)\) and \(g_\lambda\) are defined in \eqref{eq:bridge-N-g}.
The operator norm bound from the proof of \citet[Lemma~17]{fischer2020sobolev}, applied in Proposition~\ref{prop:bridge-implies-transfer}, gives \(\eta_n=o_p(1)\).

For \(\v q=C_{\lambda_n}^{-1/2}k_{\v x_0}\),
\(G=C_{\lambda_n}^{-1/2}\mathcal C C_{\lambda_n}^{-1/2}\), and
\(R_n=(I+D_n)^{-1}\), the normal equations yield
\[
nQ_n=\langle\v q,R_n(G+D_n)R_n\v q\rangle_{\mathcal H},
\qquad
s_{\lambda_n}(\v x_0)=\langle\v q,G\v q\rangle_{\mathcal H}.
\]
On \(\{\eta_n\le1/2\}\), \(\lVert G\rVert_{op}\le1\),
\(\lVert R_n\rVert_{op}\le2\), and \(\lVert R_n-I\rVert_{op}\le2\eta_n\). Expanding
\(R_nGR_n-G=(R_n-I)GR_n+G(R_n-I)\) gives
\[
\left\lvert nQ_n-s_{\lambda_n}(\v x_0)\right\rvert
\le10\eta_n\ell_{\lambda_n}(\v x_0).
\]
Lemma~\ref{lem:pointwise-population} therefore proves \(nQ_n/s_{\lambda_n}(\v x_0)\to_p1\).

The same event gives, simultaneously for all \(\v x\),
\[
\ell_{n,\lambda_n}(\v x):=
\langle k_{\v x},C_{n,\lambda_n}^{-1}k_{\v x}\rangle_{\mathcal H}
\le2\ell_{\lambda_n}(\v x)\lesssim\lambda_n^{-1/\beta}.
\]
Since
\(u_{n,i}=n^{-1}\langle k_{\v X_i},C_{n,\lambda_n}^{-1}k_{\v x_0}\rangle_{\mathcal H}\),
Cauchy--Schwarz implies \(\max_i\lvert u_{n,i}\rvert\lesssim n^{-1}\lambda_n^{-1/\beta}\).
Also \mbox{\(S_{n,ii}=n^{-1}\ell_{n,\lambda_n}(\v X_i)\)}. The bounds follow since Assumption~\ref{a:15} gives \mbox{\(n\lambda_n^{1/\beta}\to\infty\)}.

Finally, \(C_{n,\lambda}^{-1}\mathcal C_n-I=-\lambda C_{n,\lambda}^{-1}\), so
\[
\begin{split}
\left\lvert\langle k_{\v x},C_{n,\lambda}^{-1}\mathcal C_nh\rangle_{\mathcal H}
-h(\v x)\right\rvert
&=\lambda\left\lvert\langle k_{\v x},C_{n,\lambda}^{-1}h\rangle_{\mathcal H}\right\rvert\\
&\le\sqrt{\lambda\ell_{n,\lambda}(\v x)}\,\lVert h\rVert_{\mathcal H}.
\end{split}
\]
The uniform sample bound proves \eqref{eq:pointwise-uniform-bias}.
\end{proof}

\subsection{Proof of Theorem~\ref{thm:pointwise-normality} and Corollary~\ref{cor:pointwise-homoskedastic}}
\label{app:proof-pointwise-main}

\begin{proof}
Let \(\mathcal X_n:=\sigma(\v X_1,\ldots,\v X_n)\) be the \(\sigma\)-algebra generated by the design points. Write \(\lambda=\lambda_n\), \(V_n=V_n(\v x_0)\), \(\hat V_n=\hat V_n(\v x_0)\), and \(\sigma_+^2=\bar m_4^{1/2}\). Here \(V_n\) and \(\hat V_n\) are defined in \eqref{eq:pointwise-variance} and \eqref{eq:pointwise-variance-estimator}, respectively, and \(Q_n\) is defined in \eqref{eq:pointwise-sample-matrices}. Throughout the proof, ratios with a zero denominator are defined to be zero. Assumption~\ref{a:14} and Lemma~\ref{lem:pointwise-sample} give
\[
\sigma_-^2Q_n\le V_n\le\sigma_+^2Q_n,\qquad
Q_n\asymp_p n^{-1}\lambda_n^{-1/\beta}.
\]
This proves the variance order and \(\mathbb P(Q_n>0)=\mathbb P(V_n>0)\to1\).

Conditional on \(\mathcal X_n\), the errors are independent and centered. On \(\{Q_n>0\}\), the conditional Lyapunov ratio satisfies
\[
\frac{\sum_i u_{n,i}^4E(\epsilon_i^4\mid\mathcal X_n)}{V_n^2}
\le\frac{\bar m_4}{(\sigma_-^2)^2}
\frac{\max_i u_{n,i}^2}{Q_n}\to_p0.
\]
Under this convention, every subsequence has a further subsequence along which the conditional Lyapunov ratio tends to zero almost surely and \(Q_n>0\) eventually almost surely. On this further subsequence, the conditional central limit theorem gives almost sure convergence of the conditional characteristic functions to those of \(N(0,1)\). Bounded convergence and the subsequence principle then yield the unconditional limit
\[
\frac{\sum_i u_{n,i}\epsilon_i}{\sqrt{V_n}}\Rightarrow N(0,1).
\]

For \(\mathcal A_n\) defined in \eqref{eq:pointwise-functional}, Lemma~\ref{lem:pointwise-sample} and Assumption~\ref{a:14} give
\[
\frac{\lvert\mathcal A_n(\delta^*)\rvert}{\sqrt{V_n}}
=O_p(\sqrt{n\lambda})=o_p(1).
\]
This proves the pointwise limit for the infeasible estimator.

To control the first-stage term \(\mathcal A_n(b_n)\) in \eqref{eq:pointwise-stage-decomposition}, choose a convex open neighborhood \(\mathcal U_0\) of \(\v\theta^*\) with compact closure in \(\mathcal U\). Assumption~\ref{a:14} gives \(\sup_{\v\theta\in\overline{\mathcal U_0}}\lVert\ddot m_{\v\theta}(\v x_0)\rVert_{op}<\infty\).
Put \(\v\Delta_n=\hat{\v\theta}_n-\v\theta^*\). On
\(\{\hat{\v\theta}_n\in\mathcal U_0\}\), whose probability tends to one,
Taylor's formula with integral remainder gives, for every \(\v x\in\mathcal X\),
\[
b_n(\v x)=-\sum_{j=1}^p\Delta_{n,j}g_j(\v x)+r_n(\v x),
\quad
r_n(\v x)=-\int_0^1(1-t)\v\Delta_n^\top
\ddot m_{\v\theta^*+t\v\Delta_n}(\v x)\v\Delta_n\,dt .
\]
By Assumption~\ref{a:2}, \(\lvert r_n(\v X_i)\rvert\le F_2(\v X_i)\lVert\v\Delta_n\rVert_2^2/2\) almost surely on this event, so \(\lVert\v r_n\rVert_2=O_p(n^{-1/2})\). The Hessian bound at \(\v x_0\) gives \(r_n(\v x_0)=O_p(n^{-1})\).
The first-stage rate and Lemma~\ref{lem:pointwise-sample} now imply
\[
\frac{\left\lvert\sum_j\Delta_{n,j}\mathcal A_n(g_j)\right\rvert}{\sqrt{V_n}}
=O_p(\sqrt{\lambda}),\qquad
\frac{\lvert\v u_n^\top\v r_n\rvert}{\sqrt{V_n}}
\le\sigma_-^{-1}\lVert\v r_n\rVert_2=O_p(n^{-1/2}),
\]
and
\[
\frac{\lvert r_n(\v x_0)\rvert}{\sqrt{V_n}}
=O_p(n^{-1/2}\lambda^{1/(2\beta)}).
\]
Thus \(\mathcal A_n(b_n)/\sqrt{V_n}=o_p(1)\), and the decomposition in \eqref{eq:pointwise-stage-decomposition} yields the asserted normal limit with denominator \(\sqrt{V_n}\).

It remains to show that \(\hat V_n/V_n\to_p1\) for the variance estimator in \eqref{eq:pointwise-variance-estimator}. On \(\{Q_n>0\}\), put
\(w_i=u_{n,i}^2/Q_n\), so \(\sum_iw_i=1\) and \(\max_iw_i=o_p(1)\).
Set \(\v\delta=(\delta^*(\v X_i))_{i=1}^n\),
\(\v b=(b_n(\v X_i))_{i=1}^n\), and \(\v\epsilon=(\epsilon_i)_{i=1}^n\).
With \(\m S_n\) defined in \eqref{eq:pointwise-sample-matrices}, the residual vector has the exact decomposition
\begin{equation}\label{eq:pointwise-training-residual}
\hat{\v e}=\v\epsilon-\m S_n\v\epsilon
+(I_n-\m S_n)\v\delta+(I_n-\m S_n)\v b.
\end{equation}
Lemma~\ref{lem:pointwise-sample} gives
\(\max_i\lvert\{(I_n-\m S_n)\v\delta\}_i\rvert^2
=O_p(\lambda^{1-1/\beta})=o_p(1)\).
Moreover, \(\lVert\v b\rVert_2^2=O_p(1)\) by Theorem~\ref{thm:stage1-main}, and the Lipschitz envelope in Assumption~\ref{a:2} gives
\[
\max_i b_i^2
\le\lVert\v\Delta_n\rVert_2^2
\left\{\sum_i L_m(\v X_i)^4\right\}^{1/2}
=O_p(n^{-1/2}).
\]
Since \(0\le\m S_n\le I_n\), \(\m S_n^2\le\m S_n\), whence
\[
\max_i\lvert(\m S_n\v b)_i\rvert^2
\le(\max_i S_{n,ii})\lVert\v b\rVert_2^2=o_p(1).
\]
Conditionally on \(\mathcal X_n\),
\[
E\left\{\sum_iw_i(\m S_n\v\epsilon)_i^2\mid\mathcal X_n\right\}
\le\sigma_+^2\sum_iw_i(\m S_n^2)_{ii}
\le\sigma_+^2\max_i S_{n,ii}=o_p(1).
\]
A conditional Markov argument, followed by \eqref{eq:pointwise-training-residual}, yields
\(H_n:=\sum_iw_i(\hat e_i-\epsilon_i)^2=o_p(1)\).
Here a conditional expectation tending to zero in probability suffices: split according as that expectation exceeds a fixed small threshold, and then apply Markov's inequality on its complement.

The conditional fourth moment bound and independence give
\[
\operatorname{Var}\left\{\sum_iw_i(\epsilon_i^2-\sigma^2(\v X_i))
\mid\mathcal X_n\right\}\le\bar m_4\max_iw_i=o_p(1).
\]
Thus
\(\sum_iw_i\{\epsilon_i^2-\sigma^2(\v X_i)\}=o_p(1)\), and
\(\sum_iw_i\epsilon_i^2=O_p(1)\).
Weighted Cauchy--Schwarz gives
\[
\left\lvert\sum_iw_i(\hat e_i^2-\epsilon_i^2)\right\rvert
\le H_n+2H_n^{1/2}\left(\sum_iw_i\epsilon_i^2\right)^{1/2}=o_p(1).
\]
On \(\{Q_n>0\}\), the bound \(\sum_iw_i\sigma^2(\v X_i)\ge\sigma_-^2\) gives
\[
\frac{\hat V_n}{V_n}-1
=\frac{\sum_iw_i\{\hat e_i^2-\sigma^2(\v X_i)\}}
{\sum_iw_i\sigma^2(\v X_i)}\to_p0.
\]
Since \(\mathbb P(Q_n>0)\to1\), this proves ratio consistency under the convention at the start of the proof. Moreover,
\[
\mathbb P(\hat V_n=0)
\le\mathbb P(V_n=0)
+\mathbb P\!\left(\left\lvert\frac{\hat V_n}{V_n}-1\right\rvert\ge1\right)
\longrightarrow0.
\]
Slutsky's theorem gives \eqref{eq:pointwise-studentized-clt}. On \(\{\hat V_n>0\}\), the interval in \eqref{eq:pointwise-confidence-interval} covers \(\zeta(\v x_0)\) if and only if the studentized statistic lies between \(-z_{1-\alpha/2}\) and \(z_{1-\alpha/2}\). The coverage probability therefore tends to \(1-\alpha\), by continuity of the normal distribution and \(\mathbb P(\hat V_n=0)\to0\).

For Corollary~\ref{cor:pointwise-homoskedastic}, applying the preceding residual comparison with weights \(w_i=1/n\) gives
\[
\frac1n\sum_i(\hat e_i^2-\epsilon_i^2)=o_p(1).
\]
The law of large numbers gives \(\hat\sigma_n^2\to_p\sigma^2\). Since \(V_n=\sigma^2Q_n\), on \(\{Q_n>0\}\),
\[
\frac{\hat\sigma_n^2Q_n}{V_n}
=\frac{\hat\sigma_n^2}{\sigma^2}\to_p1.
\]
Moreover, \(\mathbb P(\hat\sigma_n^2Q_n>0)\to1\). Slutsky's theorem and the preceding coverage argument give both conclusions with this variance estimate.
\end{proof}

\subsection{Proof of Lemma~\ref{lem:uq-theta-plug-in}}\label{app:proof-lem-uq-theta-plug-in}

In the first-stage inference below, random quantities are set to zero wherever their defining expressions are undefined.

\begin{lemma}[Sandwich plug-in consistency]\label{lem:uq-theta-plug-in}
Let
\[
\hat{\m{V}}_n:=P_n[\nabla_{\v{\theta}}\v{\psi}_{\hat{\v{\theta}}_n}],
\qquad
\hat{\m{\Sigma}}_n:=P_n[\v{\psi}_{\hat{\v{\theta}}_n}\v{\psi}_{\hat{\v{\theta}}_n}^\top],
\]
where \(\hat{\v{\theta}}_n\), \(\v{\psi}_{\v{\theta}}\), \(\m{V}_{\v{\theta}^*}\), \(\m{\Sigma}_{\v{\theta}^*}\), and \(\m{\Xi}_{\v{\theta}^*}\) are defined in \eqref{eq:stage1-theta-hat}, \eqref{eq:f-m}, \eqref{eq:stage1-v-def}, \eqref{eq:stage1-sigma-def}, and \eqref{eq:stage1-clt}, respectively. Under Assumptions~\ref{a:1}--\ref{a:3},
\[
\hat{\m{V}}_n\to_p \m{V}_{\v{\theta}^*},
\qquad
\hat{\m{\Sigma}}_n\to_p \m{\Sigma}_{\v{\theta}^*}.
\]
Moreover, \(\hat{\m{V}}_n\) is invertible with probability tending to one, and
\[
\hat{\m{V}}_n^{-1}\to_p \m{V}_{\v{\theta}^*}^{-1}.
\]
Therefore, for the natural sandwich estimator
\begin{equation}\label{eq:uq-sandwich-estimator}
\hat{\m{\Xi}}_n
:=
\hat{\m{V}}_n^{-1}\hat{\m{\Sigma}}_n\hat{\m{V}}_n^{-1},
\end{equation}
we have
\[
\hat{\m{\Xi}}_n\to_p \m{\Xi}_{\v{\theta}^*}.
\]
If, in addition, \(\m{\Xi}_{\v{\theta}^*}\) is strictly positive definite, then \(\hat{\m{\Xi}}_n\) is invertible with probability tending to one, and
\[
\hat{\m{\Xi}}_n^{-1}\to_p \m{\Xi}_{\v{\theta}^*}^{-1}.
\]
\end{lemma}

\begin{proof}
By Lemma~\ref{lem:gc-consistency}, the estimator \(\hat{\v{\theta}}_n\) defined in \eqref{eq:stage1-theta-hat} satisfies \(\hat{\v{\theta}}_n\to_p\v{\theta}^*\). Let \(\tilde{\v{\theta}}_n\) be defined in \eqref{eq:app-lem3-truncated-theta}. Then \(\tilde{\v{\theta}}_n\in\mathcal U\) for every \(n\), and
\[
\mathbb P\!\left\{
\tilde{\v{\theta}}_n\neq \hat{\v{\theta}}_n
\right\}
\le
\mathbb P\!\left\{
\hat{\v{\theta}}_n\notin\mathcal U
\right\}\to0.
\]
Hence \(\tilde{\v{\theta}}_n\to_p\v{\theta}^*\).

Adopt the same convention as in the proof of Theorem~\ref{thm:stage1-main}, so that the bounds in Assumption~\ref{a:2} hold pointwise on \(\mathcal X\) without changing any induced loss, score, or derivative term \(P\)-almost surely. Choose a compact set \(\mathcal K\subset\mathcal U\) such that \(\v{\theta}^*\in\mathcal K^\circ\). Define
\[
\bar{\v{\theta}}_n
:=
\tilde{\v{\theta}}_n\mathbf{1}_{\{\tilde{\v{\theta}}_n\in\mathcal K\}}
+
\v{\theta}^*\mathbf{1}_{\{\tilde{\v{\theta}}_n\notin\mathcal K\}}.
\]
Since \(\tilde{\v{\theta}}_n\to_p\v{\theta}^*\) and \(\v{\theta}^*\in\mathcal K^\circ\),
\[
\mathbb P(\bar{\v{\theta}}_n\neq\tilde{\v{\theta}}_n)
=
\mathbb P(\tilde{\v{\theta}}_n\notin\mathcal K)\to0,
\qquad
\bar{\v{\theta}}_n\to_p\v{\theta}^*.
\]
It is therefore enough to prove consistency for
\[
\bar{\m{V}}_n:=P_n[\nabla_{\v{\theta}}\v{\psi}_{\bar{\v{\theta}}_n}],
\qquad
\bar{\m{\Sigma}}_n:=P_n[\v{\psi}_{\bar{\v{\theta}}_n}\v{\psi}_{\bar{\v{\theta}}_n}^{\top}]
\]
and then transfer the conclusion back to \(\hat{\m{V}}_n\) and \(\hat{\m{\Sigma}}_n\).

We begin with \(\bar{\m{V}}_n\). For any \(1\le r,s\le p\), define
\[
g_{rs,\v{\theta}}(\v{x},y)
:=
\bigl[\nabla_{\v{\theta}}\v{\psi}_{\v{\theta}}(\v{x},y)\bigr]_{rs},
\qquad
\mathcal G_V
:=
\left\{
g_{rs,\v{\theta}}:\v{\theta}\in\mathcal K
\right\},
\]
where \(\v{\psi}_{\v{\theta}}\) is defined in \eqref{eq:f-m}. By \eqref{eq:app-dotpsi-envelope},
\[
\lvert g_{rs,\v{\theta}}(\v{x},y)\rvert\le \dot\psi(\v{x},y),
\qquad
(\v{x},y)\in\mathcal X\times\mathbb R,\ \v{\theta}\in\mathcal K,
\]
and the proof of Lemma~\ref{lem:donsker-score} shows that \(\dot\psi\in L_2(P)\subset L_1(P)\). In addition, for each fixed \((\v{x},y)\), the map \(\v{\theta}\mapsto g_{rs,\v{\theta}}(\v{x},y)\) is continuous on the compact set \(\mathcal K\). Therefore \(\mathcal G_V\) is pointwise compact and dominated by an \(L_1(P)\)-integrable envelope. By \citet[Example~19.8 and Theorem~19.4]{vandervaart1998asymptotic},
\[
\sup_{\v{\theta}\in\mathcal K}\bigl|(P_n-P)g_{rs,\v{\theta}}\bigr|=o_p(1).
\]
Consequently,
\[
\bar{\m{V}}_n-\m{V}_{\v{\theta}^*}
=
\Bigl\{
P_n[\nabla_{\v{\theta}}\v{\psi}_{\bar{\v{\theta}}_n}]
-P[\nabla_{\v{\theta}}\v{\psi}_{\bar{\v{\theta}}_n}]
\Bigr\}
+
\Bigl\{
P[\nabla_{\v{\theta}}\v{\psi}_{\bar{\v{\theta}}_n}]
-P[\nabla_{\v{\theta}}\v{\psi}_{\v{\theta}^*}]
\Bigr\},
\]
whose first bracketed term is \(o_p(1)\) coordinatewise. The second bracketed term is also \(o_p(1)\) coordinatewise by \(\bar{\v{\theta}}_n\to_p\v{\theta}^*\), pointwise continuity of \(\v{\theta}\mapsto g_{rs,\v{\theta}}(\v{x},y)\), and the dominated convergence theorem. Hence
\[
\bar{\m{V}}_n\to_p \m{V}_{\v{\theta}^*}.
\]
Moreover,
\[
\mathbb P(\bar{\v{\theta}}_n\neq\hat{\v{\theta}}_n)
\le
\mathbb P(\hat{\v{\theta}}_n\notin\mathcal U)+\mathbb P(\tilde{\v{\theta}}_n\notin\mathcal K)\to0,
\]
so \(\hat{\m{V}}_n-\bar{\m{V}}_n\to_p0\). Therefore
\[
\hat{\m{V}}_n\to_p \m{V}_{\v{\theta}^*}.
\]

By Assumption~\ref{a:3}, the matrix \(\m{V}_{\v{\theta}^*}\) in \eqref{eq:stage1-v-def} is strictly positive definite, so \(\lambda_{\min}(\m{V}_{\v{\theta}^*})>0\). By continuity of the minimum eigenvalue,
\[
\lambda_{\min}(\hat{\m{V}}_n)\to_p \lambda_{\min}(\m{V}_{\v{\theta}^*}).
\]
Therefore
\[
\mathbb P\!\left\{
\lambda_{\min}(\hat{\m{V}}_n)>
\frac12\lambda_{\min}(\m{V}_{\v{\theta}^*})
\right\}\to1,
\]
so \(\hat{\m{V}}_n\) is invertible with probability tending to one. Continuity of matrix inversion on the set of invertible matrices then gives
\[
\hat{\m{V}}_n^{-1}\to_p \m{V}_{\v{\theta}^*}^{-1}.
\]

We now turn to \(\bar{\m{\Sigma}}_n\). By \eqref{eq:f-m} and the derivative notation in \eqref{eq:model-derivatives}, for any \(1\le j,k\le p\), define
\[
\phi_{jk,\v{\theta}}(\v{x},y)
:=
\psi_{\v{\theta},j}(\v{x},y)\psi_{\v{\theta},k}(\v{x},y),
\qquad
\mathcal G_\Sigma
:=
\left\{
\phi_{jk,\v{\theta}}:\v{\theta}\in\mathcal K
\right\}.
\]
Also define
\[
F_\phi(\v{x},y):=4\bigl(|y|+F_m(\v{x})\bigr)^2F_1(\v{x})^2,
\]
where \(F_m\) and \(F_1\) are defined in \eqref{eq:app-fm-envelope} and \eqref{eq:derivative-bounds}, respectively. By the fourth moment condition in Assumption~\ref{a:2} and H\"older's inequality,
\[
F_\phi\in L_1(P),
\qquad
\lvert\phi_{jk,\v{\theta}}(\v{x},y)\rvert\le F_\phi(\v{x},y),
\qquad
(\v{x},y)\in\mathcal X\times\mathbb R,\ \v{\theta}\in\mathcal K.
\]
For each fixed \((\v{x},y)\), the map \(\v{\theta}\mapsto\phi_{jk,\v{\theta}}(\v{x},y)\) is continuous on \(\mathcal K\). Thus \(\mathcal G_\Sigma\) is again pointwise compact with an \(L_1(P)\)-integrable envelope, and \citet[Example~19.8 and Theorem~19.4]{vandervaart1998asymptotic} gives
\[
\sup_{\v{\theta}\in\mathcal K}\bigl|(P_n-P)\phi_{jk,\v{\theta}}\bigr|=o_p(1).
\]
Therefore,
\[
P_n[\phi_{jk,\bar{\v{\theta}}_n}]
-P[\phi_{jk,\v{\theta}^*}]
=
\Bigl\{
P_n[\phi_{jk,\bar{\v{\theta}}_n}]
-P[\phi_{jk,\bar{\v{\theta}}_n}]
\Bigr\}
+
\Bigl\{
P[\phi_{jk,\bar{\v{\theta}}_n}]
-P[\phi_{jk,\v{\theta}^*}]
\Bigr\},
\]
whose first bracketed term is \(o_p(1)\), and whose second bracketed term is also \(o_p(1)\) by \(\bar{\v{\theta}}_n\to_p\v{\theta}^*\), pointwise continuity, and the dominated convergence theorem. Combining the entries yields
\[
\bar{\m{\Sigma}}_n\to_p \m{\Sigma}_{\v{\theta}^*}.
\]
Since \(\mathbb P(\bar{\v{\theta}}_n\neq\hat{\v{\theta}}_n)\to0\), we also have
\[
\hat{\m{\Sigma}}_n-\bar{\m{\Sigma}}_n\to_p0,
\]
and therefore
\[
\hat{\m{\Sigma}}_n\to_p \m{\Sigma}_{\v{\theta}^*}.
\]

Combining \(\hat{\m{V}}_n^{-1}\to_p \m{V}_{\v{\theta}^*}^{-1}\), \(\hat{\m{\Sigma}}_n\to_p \m{\Sigma}_{\v{\theta}^*}\), and the continuous mapping theorem, we obtain
\[
\hat{\m{\Xi}}_n
=
\hat{\m{V}}_n^{-1}\hat{\m{\Sigma}}_n\hat{\m{V}}_n^{-1}
\to_p
\m{V}_{\v{\theta}^*}^{-1}\m{\Sigma}_{\v{\theta}^*}\m{V}_{\v{\theta}^*}^{-1}
=
\m{\Xi}_{\v{\theta}^*}.
\]

If, in addition, \(\m{\Xi}_{\v{\theta}^*}\) is strictly positive definite, then \(\lambda_{\min}(\m{\Xi}_{\v{\theta}^*})>0\). By continuity of the minimum eigenvalue,
\[
\lambda_{\min}(\hat{\m{\Xi}}_n)\to_p \lambda_{\min}(\m{\Xi}_{\v{\theta}^*}).
\]
Hence
\[
\mathbb P\!\left\{
\lambda_{\min}(\hat{\m{\Xi}}_n)>
\frac12\lambda_{\min}(\m{\Xi}_{\v{\theta}^*})
\right\}\to1.
\]
Therefore \(\hat{\m{\Xi}}_n\) is invertible with probability tending to one, and continuity of matrix inversion gives
\[
\hat{\m{\Xi}}_n^{-1}\to_p \m{\Xi}_{\v{\theta}^*}^{-1}.
\]
\end{proof}

\subsection{Proof of Proposition~\ref{prop:uq-theta-wald}}\label{app:proof-prop-uq-theta-wald}

\begin{proposition}[Wald inference for the parametric component]\label{prop:uq-theta-wald}
By Theorem~\ref{thm:stage1-main} and \eqref{eq:stage1-clt}, the estimator \(\hat{\v{\theta}}_n\) defined in \eqref{eq:stage1-theta-hat} already satisfies
\[
\sqrt n(\hat{\v{\theta}}_n-\v{\theta}^*)
\xrightarrow{d}
N(0,\m{\Xi}_{\v{\theta}^*}).
\]
Let \(\hat{\m{\Xi}}_n\) be a matrix estimator of \(\m{\Xi}_{\v{\theta}^*}\) in \eqref{eq:stage1-clt} such that
\[
\hat{\m{\Xi}}_n\to_p \m{\Xi}_{\v{\theta}^*}.
\]
Let \(z_{1-\alpha/2}\) denote the \((1-\alpha/2)\)-quantile of the standard normal distribution. The following conclusions hold.
\begin{enumerate}
\item If \(\m{\Xi}_{\v{\theta}^*}\) defined in \eqref{eq:stage1-clt} is strictly positive definite, then a Wald confidence region may be taken as
\[
\mathcal C_{n,\alpha}^{\theta}
:=
\left\{
\v{\theta}\in\Theta:
n(\hat{\v{\theta}}_n-\v{\theta})^\top\hat{\m{\Xi}}_n^{-1}(\hat{\v{\theta}}_n-\v{\theta})
\le
\chi^2_{p,1-\alpha}
\right\},
\]
and
\[
\mathbb P\!\left\{
\v{\theta}^*\in\mathcal C_{n,\alpha}^{\theta}
\right\}\to 1-\alpha.
\]
\item For any fixed vector \(\v{a}\in\mathbb R^p\), if \(\v{a}^\top\m{\Xi}_{\v{\theta}^*}\v{a}>0\), then an asymptotic \(1-\alpha\) confidence interval for the linear contrast \(\v{a}^\top\v{\theta}^*\) may be taken as
\[
\mathcal I_{n,\alpha}^{a}
:=
\left[
\v{a}^\top\hat{\v{\theta}}_n
-z_{1-\alpha/2}\sqrt{\frac{\v{a}^\top\hat{\m{\Xi}}_n \v{a}}{n}},
\,
\v{a}^\top\hat{\v{\theta}}_n
+z_{1-\alpha/2}\sqrt{\frac{\v{a}^\top\hat{\m{\Xi}}_n \v{a}}{n}}
\right],
\]
and
\[
\mathbb P\!\left\{
\v{a}^\top\v{\theta}^*\in\mathcal I_{n,\alpha}^{a}
\right\}\to 1-\alpha.
\]
\item For any fixed point \(\v{x}_0\in\mathcal X\), if \(\v{\theta}\mapsto m(\v{x}_0,\v{\theta})\) is continuously differentiable on a neighborhood of \(\v{\theta}^*\), where the parametric regression function \(m(\cdot,\v{\theta})\) is given in \eqref{eq:param_model}, then
\[
\sqrt n\bigl\{m(\v{x}_0,\hat{\v{\theta}}_n)-m(\v{x}_0,\v{\theta}^*)\bigr\}
\xrightarrow{d}
N\Bigl(
0,\,
\dot m_{\v{\theta}^*}(\v{x}_0)^\top\m{\Xi}_{\v{\theta}^*}\dot m_{\v{\theta}^*}(\v{x}_0)
\Bigr).
\]
If, in addition,
\[
\dot m_{\v{\theta}^*}(\v{x}_0)^\top\m{\Xi}_{\v{\theta}^*}\dot m_{\v{\theta}^*}(\v{x}_0)>0,
\]
then, with
\[
\hat s_n^2(\v{x}_0)
:=
\dot m_{\hat{\v{\theta}}_n}(\v{x}_0)^\top\hat{\m{\Xi}}_n\dot m_{\hat{\v{\theta}}_n}(\v{x}_0),
\]
an asymptotic \(1-\alpha\) confidence interval for \(m(\v{x}_0,\v{\theta}^*)\) is
\[
\mathcal I_{n,\alpha}^{m}(\v{x}_0)
:=
\left[
m(\v{x}_0,\hat{\v{\theta}}_n)
-z_{1-\alpha/2}\frac{\hat s_n(\v{x}_0)}{\sqrt n},
\,
m(\v{x}_0,\hat{\v{\theta}}_n)
+z_{1-\alpha/2}\frac{\hat s_n(\v{x}_0)}{\sqrt n}
\right],
\]
and
\[
\mathbb P\!\left\{
m(\v{x}_0,\v{\theta}^*)\in\mathcal I_{n,\alpha}^{m}(\v{x}_0)
\right\}\to 1-\alpha.
\]
\end{enumerate}
\end{proposition}

\begin{proof}[Proof of Proposition~\ref{prop:uq-theta-wald}]
By Theorem~\ref{thm:stage1-main} and \eqref{eq:stage1-clt},
\[
\sqrt n(\hat{\v{\theta}}_n-\v{\theta}^*)
\xrightarrow{d}
N(0,\m{\Xi}_{\v{\theta}^*}).
\]
Here \(\hat{\v{\theta}}_n\) and \(\m{\Xi}_{\v{\theta}^*}\) are defined in \eqref{eq:stage1-theta-hat} and \eqref{eq:stage1-clt}, respectively. For the sandwich estimator \(\hat{\m{\Xi}}_n\) defined in \eqref{eq:uq-sandwich-estimator}, Lemma~\ref{lem:uq-theta-plug-in} gives \(\hat{\m{\Xi}}_n\to_p\m{\Xi}_{\v{\theta}^*}\).

If \(\m{\Xi}_{\v{\theta}^*}\) is strictly positive definite, Lemma~\ref{lem:uq-theta-plug-in} further gives \(\hat{\m{\Xi}}_n^{-1}\to_p\m{\Xi}_{\v{\theta}^*}^{-1}\). Slutsky's theorem then yields
\[
n(\hat{\v{\theta}}_n-\v{\theta}^*)^\top\hat{\m{\Xi}}_n^{-1}(\hat{\v{\theta}}_n-\v{\theta}^*)
\xrightarrow{d}
\chi_p^2.
\]
By the definition of \(\mathcal C_{n,\alpha}^{\theta}\), this immediately implies
\[
\mathbb P\!\left\{
\v{\theta}^*\in\mathcal C_{n,\alpha}^{\theta}
\right\}\to 1-\alpha.
\]

For any fixed vector \(\v{a}\in\mathbb R^p\), the continuous mapping theorem gives
\[
\sqrt n\,\v{a}^\top(\hat{\v{\theta}}_n-\v{\theta}^*)
\xrightarrow{d}
N\bigl(0,\v{a}^\top\m{\Xi}_{\v{\theta}^*}\v{a}\bigr).
\]
If \(\v{a}^\top\m{\Xi}_{\v{\theta}^*}\v{a}>0\), then Lemma~\ref{lem:uq-theta-plug-in} implies
\[
\v{a}^\top\hat{\m{\Xi}}_n \v{a}\to_p \v{a}^\top\m{\Xi}_{\v{\theta}^*}\v{a}>0.
\]
Hence, by Slutsky's theorem,
\[
\frac{
\sqrt n\,\v{a}^\top(\hat{\v{\theta}}_n-\v{\theta}^*)
}{
\sqrt{\v{a}^\top\hat{\m{\Xi}}_n \v{a}}
}
\xrightarrow{d}
N(0,1),
\]
and therefore
\[
\mathbb P\!\left\{
\v{a}^\top\v{\theta}^*\in\mathcal I_{n,\alpha}^{a}
\right\}\to 1-\alpha.
\]

Finally, for any fixed point \(\v{x}_0\in\mathcal X\), if \(\v{\theta}\mapsto m(\v{x}_0,\v{\theta})\) is continuously differentiable on a neighborhood of \(\v{\theta}^*\), with the parametric regression function \(m(\cdot,\v{\theta})\) still given by \eqref{eq:param_model}, then the delta method gives
\[
\sqrt n\bigl\{m(\v{x}_0,\hat{\v{\theta}}_n)-m(\v{x}_0,\v{\theta}^*)\bigr\}
\xrightarrow{d}
N\Bigl(
0,\,
\dot m_{\v{\theta}^*}(\v{x}_0)^\top\m{\Xi}_{\v{\theta}^*}\dot m_{\v{\theta}^*}(\v{x}_0)
\Bigr).
\]
If, in addition,
\[
\dot m_{\v{\theta}^*}(\v{x}_0)^\top\m{\Xi}_{\v{\theta}^*}\dot m_{\v{\theta}^*}(\v{x}_0)>0,
\]
then the pointwise continuous differentiability condition and the convergence \(\hat{\v{\theta}}_n\to_p\v{\theta}^*\) from Lemma~\ref{lem:gc-consistency} imply
\[
\dot m_{\hat{\v{\theta}}_n}(\v{x}_0)\to_p \dot m_{\v{\theta}^*}(\v{x}_0).
\]
Combining \(\hat{\m{\Xi}}_n\to_p \m{\Xi}_{\v{\theta}^*}\) from Lemma~\ref{lem:uq-theta-plug-in} with the continuous mapping theorem, we obtain
\[
\hat s_n^2(\v{x}_0)
:=
\dot m_{\hat{\v{\theta}}_n}(\v{x}_0)^\top\hat{\m{\Xi}}_n\dot m_{\hat{\v{\theta}}_n}(\v{x}_0)
\to_p
\dot m_{\v{\theta}^*}(\v{x}_0)^\top\m{\Xi}_{\v{\theta}^*}\dot m_{\v{\theta}^*}(\v{x}_0).
\]
Therefore, another application of Slutsky's theorem yields
\[
\frac{
\sqrt n\bigl\{m(\v{x}_0,\hat{\v{\theta}}_n)-m(\v{x}_0,\v{\theta}^*)\bigr\}
}{
\hat s_n(\v{x}_0)
}
\xrightarrow{d}
N(0,1).
\]
By the definition of \(\mathcal I_{n,\alpha}^{m}(\v{x}_0)\), we conclude that
\[
\mathbb P\!\left\{
m(\v{x}_0,\v{\theta}^*)\in \mathcal I_{n,\alpha}^{m}(\v{x}_0)
\right\}\to 1-\alpha.
\]
\end{proof}

\section{Additional numerical results for Section~\ref{sec:simulation}}\label{app:sim-numerical}

This appendix collects supplementary numerical results for the simulation designs in Section~\ref{sec:simulation}. These tables complement the summaries in the main text while keeping the primary numerical comparisons in the body of the paper.

For the pairs bootstrap, we use 30 resamples per Monte Carlo replication in Configuration B (Table~\ref{tab:sim-b-bootstrap}), 37 in Configuration C (Table~\ref{tab:sim-c-bootstrap}) and 40 in Friedman \#3 (Table~\ref{tab:sim-d-bootstrap}). We assess simultaneous coverage on the nine points in \(\{1/8,1/2,7/8\}^2\) for Configurations B and C and at the centers of the 24 cells of a regular \(2\times2\times2\times3\) partition of the input domain for Friedman \#3.

\subsection{First-stage parameter summaries for Configurations A and B}\label{app:sim-first-stage}

Tables~\ref{tab:sim-a-theta} and~\ref{tab:sim-b-theta} report Monte Carlo means and mean squared errors of the first-stage parameter estimates for the correctly specified model in Configuration A and the smoothly misspecified model in Configuration B, respectively. Results for each sample size are based on $R=200$ independent Monte Carlo replications. Mean squared errors are computed relative to the population calibration targets shown in the column headings.

\begin{table}[H]
\centering
\caption{First-stage parameter estimates in Configuration A.}
\label{tab:sim-a-theta}
\small
\begin{tabular}{lcccccc}
\toprule
\multirow{2}{*}{\(n\)} &
\multicolumn{2}{c}{\(\hat{\theta}_{\mathrm A,1}\) (\(\theta^\ast_{\mathrm A,1}=0.50\))} &
\multicolumn{2}{c}{\(\hat{\theta}_{\mathrm A,2}\) (\(\theta^\ast_{\mathrm A,2}=0.25\))} &
\multicolumn{2}{c}{\(\hat{\theta}_{\mathrm A,3}\) (\(\theta^\ast_{\mathrm A,3}=0.30\))} \\
\cmidrule(lr){2-3}\cmidrule(lr){4-5}\cmidrule(lr){6-7}
& Mean & MSE & Mean & MSE & Mean & MSE \\
\midrule
10  & 0.5040 & \(4.21\times10^{-3}\) & 0.2490 & \(8.16\times10^{-3}\) & 0.2907 & \(1.54\times10^{-2}\) \\
50  & 0.5012 & \(5.35\times10^{-4}\) & 0.2545 & \(1.03\times10^{-3}\) & 0.2999 & \(1.80\times10^{-3}\) \\
100 & 0.5004 & \(3.39\times10^{-4}\) & 0.2495 & \(5.87\times10^{-4}\) & 0.3003 & \(9.25\times10^{-4}\) \\
\bottomrule
\end{tabular}
\end{table}

\begin{table}[H]
\centering
\caption{First-stage parameter estimates in Configuration B.}
\label{tab:sim-b-theta}
\small
\begin{tabular}{lcccc}
\toprule
\multirow{2}{*}{\(n\)} &
\multicolumn{2}{c}{\(\hat{\theta}_{\mathrm B,1}\) (\(\theta^\ast_{\mathrm B,1}=0.50\))} &
\multicolumn{2}{c}{\(\hat{\theta}_{\mathrm B,2}\) (\(\theta^\ast_{\mathrm B,2}=0.35\))} \\
\cmidrule(lr){2-3}\cmidrule(lr){4-5}
& Mean & MSE & Mean & MSE \\
\midrule
10  & 0.5095 & \(1.28\times10^{-2}\) & 0.3598 & \(1.00\times10^{-1}\) \\
50  & 0.4938 & \(2.65\times10^{-3}\) & 0.3538 & \(2.13\times10^{-2}\) \\
100 & 0.4985 & \(1.40\times10^{-3}\) & 0.3570 & \(1.07\times10^{-2}\) \\
\bottomrule
\end{tabular}
\end{table}

\subsection{Prediction errors in Configuration C}\label{app:sim-config-c}

Tables~\ref{tab:sim-c-main-n10}--\ref{tab:sim-c-main-n100} report prediction errors for Configuration C at $n=10,50,100$, respectively, over $\rho\in\{0,0.25,0.5,0.75,1\}$. Each entry is the mean of the numerically approximated $L_2(P_X)$ prediction error over $200$ independent Monte Carlo replications, with its Monte Carlo standard error in parentheses. These results provide the numerical values underlying Figure~\ref{fig:sim-c-boxcox}.

\begin{table}[H]
\centering
\caption{Prediction error in Configuration C at $n=10$. Monte Carlo standard errors are in parentheses.}
\label{tab:sim-c-main-n10}
\small
\resizebox{\linewidth}{!}{%
\begin{tabular}{lccccc}
\toprule
Method & \(\rho=0.00\) & \(\rho=0.25\) & \(\rho=0.50\) & \(\rho=0.75\) & \(\rho=1.00\) \\
\midrule
Parametric & 0.2486 (0.0021) & 0.2367 (0.0018) & 0.2305 (0.0016) & 0.2275 (0.0015) & 0.2267 (0.0012) \\
KRR & 0.2406 (0.0057) & 0.2210 (0.0055) & 0.2137 (0.0054) & 0.2026 (0.0053) & 0.1963 (0.0050) \\
Partially-linear-KRR & 0.2087 (0.0053) & 0.1951 (0.0053) & 0.1879 (0.0050) & 0.1809 (0.0049) & 0.1762 (0.0047) \\
P-spline & 0.2993 (0.0060) & 0.2788 (0.0059) & 0.2659 (0.0058) & 0.2534 (0.0057) & 0.2486 (0.0054) \\
GBM & 0.2380 (0.0038) & 0.2185 (0.0037) & 0.2083 (0.0036) & 0.1996 (0.0034) & 0.1959 (0.0032) \\
Two-stage & 0.2076 (0.0041) & 0.1930 (0.0038) & 0.1883 (0.0037) & 0.1823 (0.0036) & 0.1820 (0.0036) \\
\bottomrule
\end{tabular}
}
\end{table}

\begin{table}[H]
\centering
\caption{Prediction error in Configuration C at $n=50$. Monte Carlo standard errors are in parentheses.}
\label{tab:sim-c-main-n50}
\small
\resizebox{\linewidth}{!}{%
\begin{tabular}{lccccc}
\toprule
Method & \(\rho=0.00\) & \(\rho=0.25\) & \(\rho=0.50\) & \(\rho=0.75\) & \(\rho=1.00\) \\
\midrule
Parametric & 0.2260 (0.0006) & 0.2181 (0.0005) & 0.2134 (0.0004) & 0.2112 (0.0004) & 0.2107 (0.0004) \\
KRR & 0.0951 (0.0020) & 0.0865 (0.0016) & 0.0810 (0.0014) & 0.0756 (0.0013) & 0.0723 (0.0012) \\
Partially-linear-KRR & 0.0756 (0.0014) & 0.0698 (0.0012) & 0.0659 (0.0010) & 0.0633 (0.0010) & 0.0631 (0.0010) \\
P-spline & 0.0729 (0.0009) & 0.0625 (0.0007) & 0.0570 (0.0007) & 0.0546 (0.0007) & 0.0547 (0.0007) \\
GBM & 0.1132 (0.0014) & 0.1037 (0.0012) & 0.0990 (0.0011) & 0.0944 (0.0010) & 0.0913 (0.0009) \\
Two-stage & 0.0772 (0.0015) & 0.0726 (0.0013) & 0.0682 (0.0012) & 0.0653 (0.0011) & 0.0641 (0.0011) \\
\bottomrule
\end{tabular}
}
\end{table}

\begin{table}[H]
\centering
\caption{Prediction error in Configuration C at $n=100$. Monte Carlo standard errors are in parentheses.}
\label{tab:sim-c-main-n100}
\small
\resizebox{\linewidth}{!}{%
\begin{tabular}{lccccc}
\toprule
Method & \(\rho=0.00\) & \(\rho=0.25\) & \(\rho=0.50\) & \(\rho=0.75\) & \(\rho=1.00\) \\
\midrule
Parametric & 0.2216 (0.0003) & 0.2146 (0.0002) & 0.2102 (0.0002) & 0.2081 (0.0002) & 0.2078 (0.0002) \\
KRR & 0.0653 (0.0012) & 0.0587 (0.0010) & 0.0554 (0.0009) & 0.0531 (0.0009) & 0.0519 (0.0009) \\
Partially-linear-KRR & 0.0521 (0.0008) & 0.0482 (0.0007) & 0.0463 (0.0006) & 0.0451 (0.0006) & 0.0447 (0.0006) \\
P-spline & 0.0591 (0.0004) & 0.0508 (0.0004) & 0.0468 (0.0004) & 0.0451 (0.0004) & 0.0452 (0.0004) \\
GBM & 0.0828 (0.0008) & 0.0767 (0.0006) & 0.0729 (0.0006) & 0.0705 (0.0006) & 0.0687 (0.0005) \\
Two-stage & 0.0513 (0.0008) & 0.0478 (0.0007) & 0.0468 (0.0007) & 0.0454 (0.0007) & 0.0453 (0.0007) \\
\bottomrule
\end{tabular}
}
\end{table}

\subsection{Pointwise coverage and interval length in Configuration~B}\label{app:sim-heteroskedastic}

This subsection supplements the paired experiments in Section~\ref{sec:sim-pointwise}. Tables~\ref{tab:sim-heteroskedastic-points-500}--\ref{tab:sim-heteroskedastic-points-3000} give results at all nine evaluation points. Each entry is based on $1{,}000$ replications.

\begin{table}[H]
\centering
\caption{Pointwise results in Configuration B at $n=500$. Monte Carlo standard errors are in parentheses.}
\label{tab:sim-heteroskedastic-points-500}
\small
\begin{tabular}{lccc}
\toprule
Noise & $(x_1,x_2)$ & Coverage & Average length \\
\midrule
Constant variance & $(1/8,1/8)$ & 92.30\% (0.84\%) & 0.07857 (0.00043) \\
 & $(1/8,1/2)$ & 92.40\% (0.84\%) & 0.07715 (0.00040) \\
 & $(1/8,7/8)$ & 92.60\% (0.83\%) & 0.07876 (0.00042) \\
 & $(1/2,1/8)$ & 91.40\% (0.89\%) & 0.07663 (0.00039) \\
 & $(1/2,1/2)$ & 92.70\% (0.82\%) & 0.07469 (0.00036) \\
 & $(1/2,7/8)$ & 93.00\% (0.81\%) & 0.07698 (0.00040) \\
 & $(7/8,1/8)$ & 92.80\% (0.82\%) & 0.07871 (0.00044) \\
 & $(7/8,1/2)$ & 92.00\% (0.86\%) & 0.07697 (0.00039) \\
 & $(7/8,7/8)$ & 91.20\% (0.90\%) & 0.07898 (0.00043) \\
\midrule
Varying variance & $(1/8,1/8)$ & 92.00\% (0.86\%) & 0.05074 (0.00028) \\
 & $(1/8,1/2)$ & 91.60\% (0.88\%) & 0.04937 (0.00025) \\
 & $(1/8,7/8)$ & 92.60\% (0.83\%) & 0.05090 (0.00028) \\
 & $(1/2,1/8)$ & 91.20\% (0.90\%) & 0.07673 (0.00039) \\
 & $(1/2,1/2)$ & 92.70\% (0.82\%) & 0.07478 (0.00037) \\
 & $(1/2,7/8)$ & 93.10\% (0.80\%) & 0.07706 (0.00040) \\
 & $(7/8,1/8)$ & 92.60\% (0.83\%) & 0.09922 (0.00056) \\
 & $(7/8,1/2)$ & 91.60\% (0.88\%) & 0.09715 (0.00050) \\
 & $(7/8,7/8)$ & 91.30\% (0.89\%) & 0.09952 (0.00055) \\
\bottomrule
\end{tabular}
\end{table}

\begin{table}[H]
\centering
\caption{Pointwise results in Configuration B at $n=1{,}500$. Monte Carlo standard errors are in parentheses.}
\label{tab:sim-heteroskedastic-points-1500}
\small
\begin{tabular}{lccc}
\toprule
Noise & $(x_1,x_2)$ & Coverage & Average length \\
\midrule
Constant variance & $(1/8,1/8)$ & 93.20\% (0.80\%) & 0.05984 (0.00023) \\
 & $(1/8,1/2)$ & 93.60\% (0.77\%) & 0.05790 (0.00021) \\
 & $(1/8,7/8)$ & 92.60\% (0.83\%) & 0.06021 (0.00023) \\
 & $(1/2,1/8)$ & 93.50\% (0.78\%) & 0.05824 (0.00021) \\
 & $(1/2,1/2)$ & 94.80\% (0.70\%) & 0.05675 (0.00021) \\
 & $(1/2,7/8)$ & 93.10\% (0.80\%) & 0.05830 (0.00021) \\
 & $(7/8,1/8)$ & 94.50\% (0.72\%) & 0.06058 (0.00024) \\
 & $(7/8,1/2)$ & 92.70\% (0.82\%) & 0.05808 (0.00022) \\
 & $(7/8,7/8)$ & 93.80\% (0.76\%) & 0.06027 (0.00023) \\
\midrule
Varying variance & $(1/8,1/8)$ & 92.80\% (0.82\%) & 0.03808 (0.00014) \\
 & $(1/8,1/2)$ & 93.20\% (0.80\%) & 0.03679 (0.00014) \\
 & $(1/8,7/8)$ & 92.80\% (0.82\%) & 0.03828 (0.00015) \\
 & $(1/2,1/8)$ & 93.40\% (0.79\%) & 0.05823 (0.00021) \\
 & $(1/2,1/2)$ & 94.50\% (0.72\%) & 0.05676 (0.00021) \\
 & $(1/2,7/8)$ & 93.30\% (0.79\%) & 0.05831 (0.00021) \\
 & $(7/8,1/8)$ & 94.40\% (0.73\%) & 0.07653 (0.00031) \\
 & $(7/8,1/2)$ & 92.60\% (0.83\%) & 0.07337 (0.00027) \\
 & $(7/8,7/8)$ & 93.90\% (0.76\%) & 0.07613 (0.00030) \\
\bottomrule
\end{tabular}
\end{table}

\begin{table}[H]
\centering
\caption{Pointwise results in Configuration B at $n=3{,}000$. Monte Carlo standard errors are in parentheses.}
\label{tab:sim-heteroskedastic-points-3000}
\small
\begin{tabular}{lccc}
\toprule
Noise & $(x_1,x_2)$ & Coverage & Average length \\
\midrule
Constant variance & $(1/8,1/8)$ & 95.60\% (0.65\%) & 0.04983 (0.00016) \\
 & $(1/8,1/2)$ & 94.70\% (0.71\%) & 0.04810 (0.00014) \\
 & $(1/8,7/8)$ & 94.20\% (0.74\%) & 0.04959 (0.00015) \\
 & $(1/2,1/8)$ & 94.80\% (0.70\%) & 0.04855 (0.00014) \\
 & $(1/2,1/2)$ & 94.50\% (0.72\%) & 0.04704 (0.00014) \\
 & $(1/2,7/8)$ & 94.20\% (0.74\%) & 0.04807 (0.00014) \\
 & $(7/8,1/8)$ & 94.30\% (0.73\%) & 0.04972 (0.00015) \\
 & $(7/8,1/2)$ & 93.80\% (0.76\%) & 0.04805 (0.00015) \\
 & $(7/8,7/8)$ & 96.20\% (0.60\%) & 0.04975 (0.00015) \\
\midrule
Varying variance & $(1/8,1/8)$ & 95.70\% (0.64\%) & 0.03149 (0.00010) \\
 & $(1/8,1/2)$ & 94.70\% (0.71\%) & 0.03042 (0.00009) \\
 & $(1/8,7/8)$ & 94.40\% (0.73\%) & 0.03134 (0.00009) \\
 & $(1/2,1/8)$ & 94.60\% (0.72\%) & 0.04854 (0.00014) \\
 & $(1/2,1/2)$ & 94.60\% (0.72\%) & 0.04704 (0.00014) \\
 & $(1/2,7/8)$ & 94.20\% (0.74\%) & 0.04808 (0.00014) \\
 & $(7/8,1/8)$ & 94.40\% (0.73\%) & 0.06290 (0.00020) \\
 & $(7/8,1/2)$ & 93.80\% (0.76\%) & 0.06077 (0.00019) \\
 & $(7/8,7/8)$ & 96.10\% (0.61\%) & 0.06294 (0.00019) \\
\bottomrule
\end{tabular}
\end{table}

\end{document}